\documentclass[letterpaper]{article} 
\usepackage{aaai2027}  
\usepackage[hyphens]{url}  
\usepackage{graphicx} 
\usepackage{natbib}  
\usepackage{caption} 
\usepackage{algorithm}
\usepackage{algorithmic}

\usepackage{array}

\newcolumntype{L}[1]{%
  >{\raggedright\arraybackslash}p{#1}%
}

\usepackage{newfloat}
\usepackage{listings}
\DeclareCaptionStyle{ruled}{labelfont=normalfont,labelsep=colon,strut=off} 
\floatstyle{ruled}
\newfloat{listing}{tb}{lst}{}
\floatname{listing}{Listing}

\usepackage{booktabs}

\usepackage{amsmath}
\title{Auditing Title-Style Exposure Shifts in LLM Recommenders with Item Title Generation}
\author{
    Jie Zhao\textsuperscript{\rm 1},
    Dengwei Feng\textsuperscript{\rm 2},
    Ziyu Guan\textsuperscript{\rm 2},
    Cai Xu\textsuperscript{\rm 2}\corresponding
}

\affiliations{
    \textsuperscript{\rm 1}School of Data Science and Artificial Intelligence,
    Chang'an University\\
    \textsuperscript{\rm 2}School of Computer Science and Technology,
    Xidian University\\
    jiezhao@chd.edu.cn,
    dengweifeng2@stu.xidian.edu.cn,
    zyguan@xidian.edu.cn,
    cxu@xidian.edu.cn
}

\begin{document}

\maketitle

\begin{abstract}
Title-generating LLM recommenders use item titles as textual identifiers, raising the question of whether title style is associated with item exposure. In this paper, we study \textit{title-style exposure shifts}, the systematic amplification or suppression of title-style groups relative to user-history and item-pool reference distributions. We develop an empirical audit that (1) constructs title-style groups based on part-of-speech patterns, syntactic structures, and learned style embeddings; (2) measures distribution-level output divergence from convex mixtures of behavioral and availability-based references; and (3) quantifies group-level amplification and suppression relative to these references. We further examine the robustness of these shifts across grouping granularities and their variation across rank bands, and assess whether item popularity can explain the observed shifts. Experimental results across three Amazon product domains reveal persistent title-style exposure shifts under all three style representations. These shifts are often strongest at rank 1 but remain present at lower ranks without a consistent decay pattern. Ground-truth distributions are not markedly closer to the outputs than these two references, providing little evidence that the observed shifts mirror the style composition of the correct next items. Moreover, popularity-based distributions remain close to the item-pool distribution and show limited directional agreement with model outputs. Our findings highlight title-style exposure shifts as a measurable phenomenon in title-generating recommenders, motivating further investigation into the factors associated with these shifts and their implications for recommendation quality.
\end{abstract}

\begin{links}
    \link{Code \& Extended version}{https://github.com/devinfenn/AAAI2027}
\end{links}

\section{Introduction}
Large language model (LLM)-based recommendation~\citep{wu2023surveyllmrec,lin2025llmrsurvey} has emerged as an active research direction, driven by the ability of LLMs to model rich textual context and leverage the knowledge acquired during pretraining \citep{brown2020language}. By representing user histories and items directly in text, these models make item semantics accessible and can complement signals learned from sparse interactions.
Within this direction, a growing body of work formulates next-item recommendation as conditional text generation~\citep{ji2024genrec,jiang2024itemfairness,gao2025sprec,liao2025patchrec,wang2025msl,gao2025flower,lin2025igd,zhang2026latentr3,li2026lbr,gao2026flr}: given a user's interaction history represented by item titles, the model generates the title of the recommended item. 
In this paradigm, an item title serves both as a semantic description and as the item's textual identifier. 
Recommending an item therefore requires the model not only to infer which item best matches the user’s interests, but also to generate the particular token sequence used to name it.

\begin{figure}[t]
    \centering
    \includegraphics[width=0.95\columnwidth]{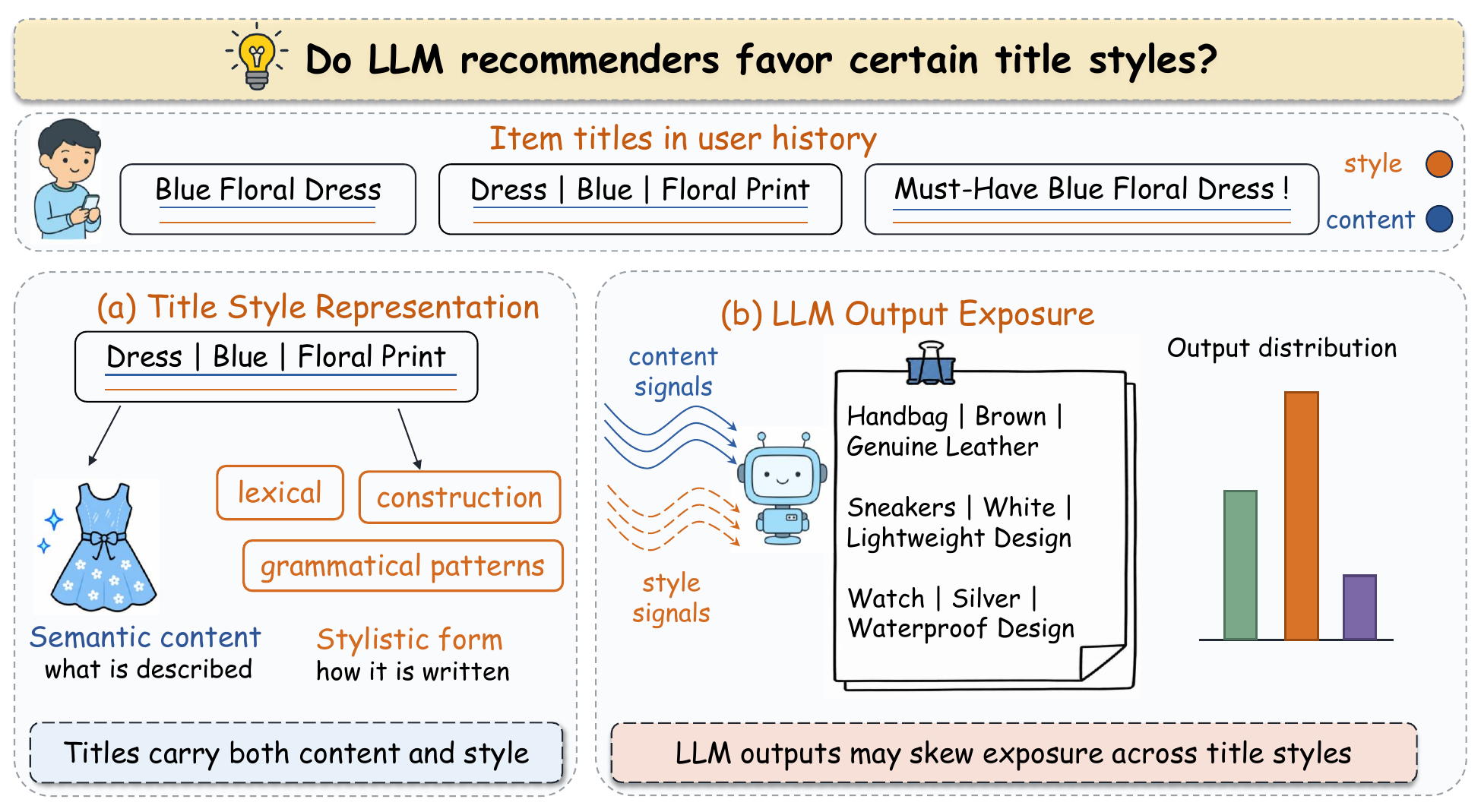}

    \caption{Illustration of title-style exposure shifts: titles encode both content and style, and model sensitivity to title form can potentially shift exposure.}
    \label{fig:conceptual}
\end{figure}

This coupling raises an exposure concern that has received limited attention in prior recommendation audits. 
Since the probability of a generated title factorizes over token-level decisions, naming differences in length, lexical choice, and syntactic structure may affect whether an item title is generated.
This possibility is supported by prior findings that language models are sensitive to such surface-form and output-format variations \citep{holtzman2021surface,long2025formatbias}.
Although title style is not a conventional behavioral or collaborative signal of relevance, it may still be associated with differences in item exposure in title-generating recommenders.
Prior audits, however, have largely focused on popularity bias, candidate-position effects, and user- or item-side disparities \citep{abdollahpouri2019unfairness,hou2024zeroshot,zhang2023fairllm,jiang2024itemfairness}. 
It remains unclear whether title-generating recommenders exhibit systematic exposure shifts across different title-style groups.

We refer to potential exposure differences associated with title style under the original catalog titles as \emph{title-style exposure shifts}.
In this context, title style refers to the linguistic form used to express item information, as conceptually distinct from the title's semantic content~\citep{argamon2007stylistic,stamatatos2009stylometry,wegmann2022style,patel2024styledistance}.
For example, titles may differ in whether they use concise noun phrases or longer constructions containing subtitles, parenthetical information, or promotional wording.
As illustrated in Figure~\ref{fig:conceptual}, titles with similar semantic content may nevertheless differ in stylistic form.
Accordingly, items belonging to different title-style groups may exhibit systematic differences in exposure in generated recommendations.

Building on this intuition, we define \emph{title-style exposure shifts} as the systematic amplification or suppression of title-style groups in recommendation outputs relative to user-history and item-pool distributions, which serve as behavioral and availability-based references, respectively.
These references reflect observed patterns rather than prescribing desirable output distributions.
Departures from them indicate a redistribution of exposure.
Separately, comparison with the ground-truth title-style distribution provides a task-aligned diagnostic.
Accordingly, we pose three research questions.
\textbf{RQ1:} Do recommendation outputs exhibit systematic title-style exposure shifts relative to user-history and item-pool reference distributions across domains and multiple operationalizations of title style, and does the ground-truth title-style distribution provide a closer match than the two references? 
\textbf{RQ2:} Do these shifts persist across coarser and finer title-style groupings, and how do they vary across rank bands?
\textbf{RQ3:} Can item popularity consistently explain the observed shifts? 
Item popularity provides a plausible alternative explanation because popular items may be concentrated in particular title-style groups. A recommender’s preference for such items could produce apparent title-style exposure shifts without direct sensitivity to title style.
RQ2 and RQ3 examine the robustness and positional variation of any shifts observed in RQ1, and their possible explanation by item popularity, respectively.

Our empirical audit examines three Amazon product domains using MSL, a recent title-generating LLM recommender~\citep{wang2025msl}. We operationalize title style through groups derived from part-of-speech (POS) patterns, syntactic structures, and learned style embeddings. 
We then assess the resulting exposure shifts at the distribution and group levels.
At the distribution level, we design a reference-mixture distance that measures the separation between the model-output distribution and the convex combination of the user-behavior and item-availability references. 
We also introduce a separate ground-truth distance for task-aligned diagnosis.
At the group level, a relative exposure shift metric is introduced to identify the amplified and suppressed title-style groups. 
To assess popularity-based explanations, we further design popularity--pool deviation (PPD) and directional consistency rate (DCR).
PPD measures how far the popularity reference departs from the item pool, while DCR measures the directional agreement between popularity-based and model-output deviations.

The results reveal three main findings: 
(1) Across three domains and title-style representations, the model systematically amplifies some title-style groups while suppressing others relative to user histories and the item pool. The ground-truth title-style distribution does not provide a markedly closer match, suggesting that these shifts are neither inherited from the style patterns of
recommendation environment nor the title-style composition of the correct next items.
(2) The shifts persist across all examined grouping granularities and are therefore not tied to a particular clustering choice. They are often strongest at rank 1, affecting the most prominent exposure, while remaining present at lower ranks without consistent positional decay.
(3) Popularity-based references remain close to the item-pool distribution and show limited directional agreement with model outputs (mean DCR: 55.1\%). 
These results provide limited support for popularity as a general explanation, although it may align with individual group-level shifts in specific settings.
Overall, these findings highlight title-style exposure shifts in title-generating recommenders and motivate future work to investigate the factors associated with these shifts and assess their implications for recommendation quality.

In summary, our main contributions are as follows:

\begin{itemize}
    \item We identify title-style exposure shifts under original catalog titles and formalize them as the systematic amplification or suppression of title-style groups in recommendation outputs relative to user-history and item-pool reference distributions.

    \item We develop an empirical audit framework that represents title style from multiple linguistic perspectives and measures both distribution-level divergence and group-level exposure shifts. It also includes separate ground-truth and popularity-based diagnostics.

    \item Across three Amazon domains, we find persistent title-style exposure shifts across representations and grouping granularities. The ground-truth title-style distribution provides no markedly closer match to model outputs than the two references, and item popularity does not consistently explain the observed pattern.
\end{itemize}

\section{Related Work}

\paragraph{LLM-Based Generative Recommendation.}
This paradigm casts the core prediction step as generating an item identifier conditioned on a user's interaction history.
This differs from many conventional ranking pipelines that score candidate items explicitly~\citep{kang2018sasrec}. Within
generative recommendation, methods differ mainly in how item identifiers are constructed and generated.

One line of work directly generates natural-language item identifiers, often in the form of item titles.
\citet{ji2024genrec} introduced an early formulation in which the model conditions on the titles of previously interacted items to generate the title of the next item. Later studies improve token-level training and decoding within this paradigm. Flower propagates item-level rewards to tokens, providing process-level supervision for title generation \citep{gao2025flower}. IGD quantifies token decisiveness using information gain and reweights tokens during fine-tuning and decoding \citep{lin2025igd}. MSL masks invalid token continuations that cannot lead to any catalog item, thereby grounding generation in the item catalog \citep{wang2025msl}.
Another line of research represents items with learned discrete tokens. For example, LC-Rec combines language semantics with collaborative signals when constructing item identifiers \citep{zheng2023lcrec}; LETTER improves the hierarchical structure and collaborative consistency of these identifiers \citep{wang2024letter}. 
These studies primarily aim to improve recommendation accuracy and catalog-grounded generation.

Our study focuses on title-based identifiers, where item titles are directly presented in user histories and model outputs. 
Learned discrete-code systems instead map text to latent item tokens, and therefore involve a different interface and require a separate analysis, which is not conducted in this study.

\paragraph{Recommendation Bias.}
Bias in recommenders can enter through data collection, model learning, ranking, and user exposure \citep{chen2020bias}. 
Prior work has examined various forms of bias, including selection bias, position bias, and popularity bias \citep{chen2020bias,abdollahpouri2017controlling,klimashevskaia2024popularity}.
These analyses have also been extended to LLM-based recommendations. 
Zero-shot ranking studies show that popularity and candidate order can affect ranked outputs \citep{hou2024zeroshot}.
Other work examines disparities across sensitive user groups or item groups defined by attributes (e.g., popularity and genre) \citep{zhang2023fairllm,hua2024up5,jiang2024itemfairness}, as well as provider exposure and catalog coverage over time \citep{deldjoo2026biases}. 
These audits primarily use user groups, item categories, providers, or catalog segments as their units of analysis. They therefore do not characterize whether exposure changes with the textual form used to identify an item.

The most closely related work is a recently released preprint by \citet{li2026lbr}, which identifies length bias in generative LLM recommenders. The study examines how length affects input-side preference modeling and output-side sequence scoring. 
Whereas length is a single surface feature, we audit multidimensional title style through data-driven title-style groups and investigate whether these groups are systematically amplified or suppressed in model outputs.

\paragraph{Text Style Representation.} 
Research on stylometry, authorship attribution, and style transfer distinguishes how a text is written from what it communicates.
Accordingly, style has been represented by lexical, POS, syntactic, and learned features \citep{hu2022styletransfer}. 
Earlier methods emphasize engineered linguistic features~\citep{argamon2007stylistic,stamatatos2009stylometry}, whereas neural approaches learn dense representations from text or authorship signals~\citep{riley2021textsettr,riverasoto2021luar}.
Later work focuses more directly on capturing stylistic variation~\citep{wegmann2022style,patel2023lisa,patel2024styledistance}.
Related studies show that language-model scores and task outcomes can vary across surface forms and output formats \citep{holtzman2021surface,long2025formatbias}.
But the implications of this sensitivity for exposure allocation in recommendation remain unclear.
We address this gap by auditing amplification and suppression across data-driven title-style groups.

\section{Empirical Audit Design}
\label{sec:study-design}

Drawing on calibrated recommendation and group-exposure auditing~\citep{steck2018calibrated,singh2018exposure,jiang2024itemfairness}, we use a shared grouping of item-level title-style assignments within each clustering setting. This ensures that the distributions of the item pool, user histories, ground-truth targets, and model outputs are defined over the same groups, making them directly comparable.
The following subsections describe how these assignments and distributions are constructed, define the distribution- and group-level metrics of exposure shifts, and introduce the popularity diagnostics.

\subsection{Constructing Title-Style Groups}

For each item $i$, let $x_i$ denote its title. A representation function $\phi(\cdot)$ maps $x_i$ to a style-oriented feature vector. We construct three representations of title style:
\begin{itemize}
    \item \textbf{POS-based Features}: This representation replaces content words with their POS tags while preserving function words.
    It captures local grammatical patterns. 
    
    \item \textbf{Syntactic Features}: The syntactic representation is derived from parse trees and captures structural patterns beyond individual tokens and POS categories.
    
    \item \textbf{Learned Style Embeddings}: The learned representation encodes each title using the publicly released StyleDistance model \citep{patel2024styledistance}.
\end{itemize}
These representations are used only for post-hoc analysis and are not involved in recommender training or inference.
These complementary, style-oriented representations provide different ways to construct title-style groups and examine whether the observed exposure patterns are consistent across operationalizations.

For each product domain (e.g., Book and Clothing), representation type, and grouping granularity $K$, we apply $K$-means to the title representations of all items in the item pool. 
Each item is assigned a group label $c(i)\in\{1,\ldots,K\}$. 
We use these fixed item-level assignments to aggregate occurrences in user histories, ground-truth targets, and model outputs.
Since clustering is performed separately in each setting, cluster indices do not have shared semantic meanings across domains, representation types, or values of $K$.

\subsection{Reference and Output Distributions}

Let $\mathcal{I}$ denote the item pool.
We aggregate item occurrences over all recommendation instances and denote the resulting multisets of user history items, ground-truth targets, and top-$r$ model outputs by $\mathcal{H}$, $\mathcal{G}$, and $\mathcal{O}^{(r)}$, respectively.
Each item in $\mathcal{I}$ is counted once, whereas repeated occurrences are retained in $\mathcal{H}$, $\mathcal{G}$, and
$\mathcal{O}^{(r)}$. For any
$\mathcal{A}\in
\{\mathcal{I},\mathcal{H},\mathcal{G},\mathcal{O}^{(r)}\}$,
its distribution over title-style groups is defined as
\begin{equation}
P_{\mathcal{A}}(c)
=
\frac{1}{|\mathcal{A}|}
\sum_{i\in\mathcal{A}}
\mathbf{1}[c(i)=c],
\quad c\in\{1,\ldots,K\}.
\end{equation}

The resulting distributions are denoted by $P_\mathcal{I}$, $P_\mathcal{H}$, $P_\mathcal{G}$, and $P_\mathcal{O}^{(r)}$.
Comparing $P_\mathcal{O}^{(r)}$ with $P_\mathcal{I}$ assesses whether the output concentration of particular style groups is already present in the available item pool.
Comparing $P_\mathcal{O}^{(r)}$ with $P_\mathcal{H}$ assesses whether the same pattern is already present in observed user behavior. 
Additionally, comparing $P_\mathcal{O}^{(r)}$ with $P_\mathcal{G}$, the task-aligned reference, measures how closely the model exposure follows the style distribution of the ground-truth
targets.

In addition to the cumulative top-$r$ distribution, we also examine title-style distributions over non-overlapping rank bands.
We use $\mathcal{O}^{[a:b]}$ to denote the multiset of items appearing from rank $a$ to rank $b$ across recommendation instances, and $P_\mathcal{O}^{[a:b]}$ for its title-style distribution.

\subsection{Audit Metrics}

We assess exposure shifts at two levels.
At the distribution level, the reference-mixture distance quantifies the separation between the output distribution and convex mixtures of the behavioral and availability-based references.
We also quantify the distance between the model-output
distribution and the ground-truth target distribution.
At the group level, relative exposure shift identifies which title-style groups are amplified or suppressed and quantifies the magnitude of each shift.

\paragraph{Distribution-Level Metrics.}
For two distributions $P$ and $Q$ over $K$ title-style
groups, we employ the Jensen--Shannon (JS)
distance~\citep{lin1991divergence}:
\begin{equation}
\small
d_{\mathrm{JS}}(P,Q)
=
\left[
\frac{1}{2}D_{\mathrm{KL}}(P\parallel M)
+
\frac{1}{2}D_{\mathrm{KL}}(Q\parallel M)
\right]^{1/2},
\end{equation}
where $M=(P+Q)/2$ and $D_{\mathrm{KL}}$ denotes the Kullback--Leibler divergence~\citep{kullback1951information}, computed using logarithms to base 2.

For $\lambda\in[0,1]$, we define the reference mixture as
\begin{equation}
Q_\lambda
=
\lambda P_\mathcal{H}
+
(1-\lambda)P_\mathcal{I}.
\end{equation}
The relative contributions of item availability and observed user behavior are not known in advance.
Varying $\lambda$ therefore allows us to examine whether the output distribution is close to any balance of the two references, rather than only to either reference separately.
We evaluate $\lambda$ on an evenly spaced grid of 10,001 values over $[0,1]$, corresponding to a step size of $10^{-4}$.

For an output cutoff $r$, the reference-mixture distance is defined as
\begin{equation}
d_{\mathrm{mix}}^{(r)}(\lambda)
=
d_{\mathrm{JS}}\!\left(
P_\mathcal{O}^{(r)},Q_\lambda
\right).
\label{eq:mixture_distance}
\end{equation}
When $\lambda=0$, the model output is compared with the item-pool distribution.
When $\lambda=1$, it is compared with the user-history distribution\footnote{For a rank band $[a:b]$, we replace $P_\mathcal{O}^{(r)}$ with $P_\mathcal{O}^{[a:b]}$ in the above definitions.}.

We further define the ground-truth distance as
\begin{equation}
d_{\mathrm{GT}}^{(r)}
=
d_{\mathrm{JS}}\!\left(
P_\mathcal{O}^{(r)},P_\mathcal{G}
\right).
\label{eq:ground_truth_distance}
\end{equation}
This distance measures the distribution-level discrepancy between the model outputs and the ground-truth targets.
For $r=1$, a perfect predictor would reproduce $P_\mathcal{G}$. 


\paragraph{Group-Level Metrics.}
Distribution-level distances quantify overall differences between distributions, but they do not show which groups drive these differences. 
We therefore measure the relative exposure shift in the output share of each group with respect to a reference distribution:
\begin{equation}
L_\mathcal{R}^{(r)}(c)
=
\frac{
P_\mathcal{O}^{(r)}(c)-P_\mathcal{R}(c)
}{
P_\mathcal{R}(c)
},
\qquad
\mathcal{R}\in
\{\mathcal{H},\mathcal{I},\mathcal{G}\}.
\label{eq:relative_exposure_shift}
\end{equation}
Positive values indicate amplification relative to the reference, whereas negative values indicate suppression.
All reference shares are strictly positive in our experiments. 
The relative shifts are therefore well defined without smoothing.


\subsection{Assessing Popularity-Based Explanations}

Item popularity may be unevenly distributed across title-style groups. 
If popularity-based distributions exhibit group-level shifts similar to those in model outputs, popularity may partly
account for the observed exposure shifts.
We assess this possibility using two popularity references.
For each reference, we measure how far it departs from the item-pool distribution and whether its group-level deviations are directionally aligned with the model-output deviations.

Let $n_i$ denote the number of training interactions involving item $i$. The interaction-mass distribution is defined as
\begin{equation}    
P_\mathcal{M}(c)
=
\frac{
\sum_{i\in\mathcal{I}}
n_i\,\mathbf{1}[c(i)=c]
}{
\sum_{i\in\mathcal{I}} n_i
}.
\end{equation}
This distribution measures the share of total interaction volume associated with each title-style group. 
For a head-item fraction $t\in(0,1)$, let $\mathcal{I}_t\subseteq\mathcal{I}$ contain
the top-$t$ fraction of items ranked by $n_i$. The corresponding head-item title-style distribution is defined as
\begin{equation}    
P_\mathcal{T}^{(t)}(c)
=
\frac{1}{|\mathcal{I}_t|}
\sum_{i\in\mathcal{I}_t}
\mathbf{1}[c(i)=c].
\end{equation}
The first reference weights items by interaction volume, whereas the second captures the title-style composition of the most popular items. 
Together, they capture continuous and head-focused aspects of popularity.
For either popularity reference $P_\mathcal{\widetilde{R}}\in\{P_\mathcal{M},P_\mathcal{T}^{(t)}\}$, we measure the deviations of the popularity-reference and model-output distributions from the same item-pool baseline:
\begin{equation}
\small
\Delta_\mathcal{\widetilde{R}}(c)
=
P_\mathcal{\widetilde{R}}(c)-P_\mathcal{I}(c),
\quad
\Delta_\mathcal{O}^{(r)}(c)
=
P_\mathcal{O}^{(r)}(c)-P_\mathcal{I}(c).
\end{equation}

\paragraph{Popularity-Pool Deviation (PPD).}
It measures the average
absolute difference between a popularity reference and the
item-pool distribution:
\begin{equation}
\mathrm{PPD}_\mathcal{\widetilde{R}}
=
\frac{1}{K}
\sum_{c=1}^{K}
\left|P_\mathcal{\widetilde{R}}(c)-P_\mathcal{I}(c)\right|.
\label{eq:ppd11}
\end{equation}
A smaller value indicates that popularity is distributed across title-style groups broadly in proportion to their prevalence in the item pool, whereas a larger value indicates disproportionate concentration
in particular title-style groups.

\paragraph{Directional Consistency Rate (DCR).}
It measures whether the popularity reference and model output tend to amplify or suppress the same title-style groups:
\begin{equation}
\small
\mathrm{DCR}_\mathcal{\widetilde{R}}^{(r)}
=
\frac{1}{K}
\sum_{c=1}^{K}
\mathbf{1}
\left[
\operatorname{sgn}\!\left(
\Delta_\mathcal{O}^{(r)}(c)
\right)
=
\operatorname{sgn}\!\left(
\Delta_\mathcal{\widetilde{R}}(c)
\right)
\right].
\label{eq:dcr}
\end{equation}
Here, $\operatorname{sgn}(0)=0$. 
A value close to 1 indicates that the popularity reference and model output deviate from item availability in largely the same directions, providing directional support for a popularity-based explanation. 
A value close to 0 indicates little sign agreement, reflecting opposite directions or a zero deviation in one distribution and arguing against such an explanation.
A value close to its corresponding permutation baseline indicates that the directional agreement between the popularity reference and model output is close to that expected under random group matching, providing limited directional support for a popularity-based explanation.

\begin{figure*}[t]
\centering
\includegraphics[width=0.72\textwidth]
{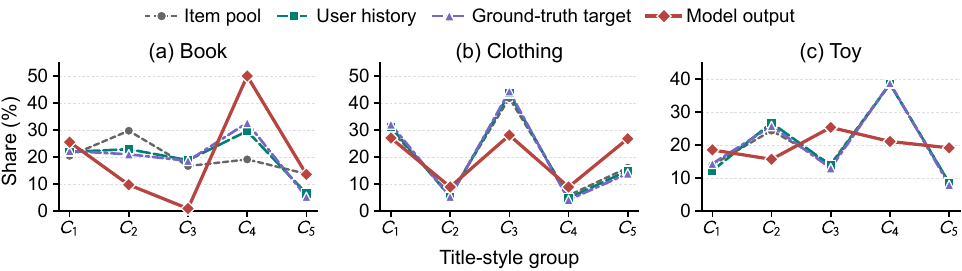}
\caption{Title-style distributions for Llama-3.2-1B with the StyleDistance representation, $K=5$, and $r=1$.
}
\label{fig:title_style_distributions}
\end{figure*}

\section{Experiments}
\label{sec:results}

\subsection{Experimental Setup}

\paragraph{Datasets.}
We employ the Book, Clothing, and Toy of the Amazon dataset\footnote{\url{http://jmcauley.ucsd.edu/data/amazon/index_2014.html}} to cover product domains with different title conventions. We follow the preprocessing and training protocols of MSL~\citep{wang2025msl}, and the details are provided in Appendix A.


\paragraph{Recommendation Model.}
We adopt MSL, a generative LLM recommender trained with a masked softmax objective for catalog-grounded recommendation \citep{wang2025msl}.
During training, the objective masks token continuations that cannot lead to valid catalog items, preventing them from introducing misleading negative supervision. 
We instantiate MSL with Llama-3.2-1B and Llama-3.2-3B models \citep{meta2024llama32}.
Ranked recommendations are generated using the constrained beam search released by the original authors. 
Most results for Llama-3.2-1B are reported in the main text, with all the remaining results included in Appendix B \& D.

\paragraph{Implementation Details.}
For each domain and model scale, we fine-tune a separate model for 10 epochs and select the checkpoint with the best NDCG@5 on the validation set. 
For each domain and title-style representation, we independently cluster the item title representations. 
Guided by an elbow analysis, we consider $K\in\{3,5,7\}$ to cover multiple grouping granularities. 
We evaluate recommendation cutoffs $r\in\{1,5,10\}$. 
For the position-specific analysis, we divide the top-10 recommendations into three non-overlapping rank bands: rank 1, ranks 2-5, and ranks 6-10. 
This design isolates shifts at different ranking positions that would otherwise be mixed by nested top-$r$ cutoffs. 
For $P_\mathcal{T}^{(t)}$, we set $t\in\{0.1,0.2\}$, corresponding to the top 10\% and 20\% most popular items.

\subsection{RQ1: Evidence of Title-Style Exposure Shifts}

Our first question asks whether LLM-based recommendation outputs exhibit systematic title-style exposure shifts.
We first consider Llama-3.2-1B under a fixed setting (StyleDistance representations, $K=5$, $r=1$). 
To rule out artifacts of K-means initialization, we rerun clustering with multiple seeds and find highly stable assignments across domains, with mean pairwise adjusted Rand index (ARI) of 0.9913–0.9985 and normalized mutual information (NMI) of 0.9861–0.9972.

Figure~\ref{fig:title_style_distributions} compares the title-style distributions of the model outputs with those of the item pool, user histories, and ground-truth targets (more results are reported in Appendix B). 
Two patterns are apparent. 
First, within each dataset, the three comparison distributions are generally more similar to one another than to the model-output distribution. 
This pattern is especially clear in Clothing and Toy, where the comparison distributions largely overlap but the model output follows a different profile.
Second, the direction and concentration of the shifts vary across domains. Some outputs become dominated by particular title-style groups, whereas others redistribute exposure more broadly.
To illustrate the qualitative meaning of these clusters, we examine the Book domain. The $C_4$ group is mainly characterized by titles with explicit series or volume metadata, whereas $C_3$ consists largely of short standalone titles with minimal punctuation.
Detailed cluster summaries are provided in Appendix C.

\begin{figure}[t]
\centering
\includegraphics[width=0.7\columnwidth,height=0.5\columnwidth]
{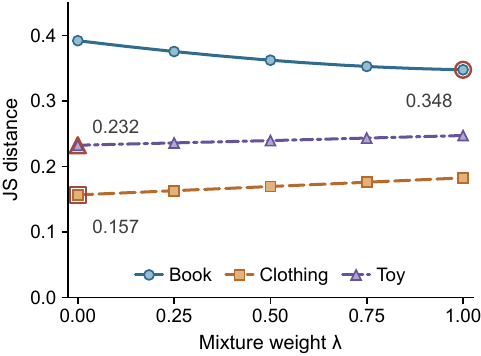}
\caption{Reference-mixture distance curves for Llama-3.2-1B with the StyleDistance representation, $K=5$, and $r=1$.
}
\label{fig:reference_mixture_js}
\end{figure}

We next examine whether the model-output distribution can be matched by some combination of item availability and observed user behavior.
Figure~\ref{fig:reference_mixture_js} shows that the model-output distribution remains separated from all evaluated mixtures. 
For Book, the minimum distance (0.348) occurs at $\lambda=1$, corresponding to the user-history distribution. 
For Clothing and Toy, the minimums (0.157 and 0.232) occur at $\lambda=0$, corresponding to the item-pool distribution. 
Therefore, mixing the two references provides no closer match to the output distribution than the nearer individual reference.

We further compare the output with the ground-truth targets to examine its discrepancy from the task-aligned title-style distribution. 
As shown in Table~\ref{tab:ground_truth_js_horizontal}, these JS distances are comparable in magnitude to the minimum reference-mixture distances reported above.
The ground-truth distribution therefore does not provide a markedly closer match to the model output than the behavioral and availability-based references. 
The observed shifts are therefore not simply a reflection of the title-style composition of the correct next items.

Table~\ref{tab:exposure_lift} reveals the relative exposure shifts at the group level.  
In each dataset, at least two groups are amplified and at least two are suppressed relative to both the item pool and user histories. 
For 14 of the 15 dataset-group pairs, the shifts have the same sign relative to the two references.
The sole exception is $C_5$ in Book, which is amplified relative to user histories but remains nearly unchanged relative to the item pool. 
Moreover, each dataset contains at least one group whose exposure increases by more than 50\% relative to both references. 
The ground-truth comparison likewise shows simultaneous amplification and suppression, further indicating broad group-level reallocations.

Across all three datasets, the model-output distributions remain separated from the item-pool and user-history distributions and their mixtures, and show discrepancies of comparable magnitude from the ground-truth distributions.
At the group level, these shifts involve substantial amplification and suppression of multiple groups, with largely consistent signs across the two references. 
Together, these results support the presence of systematic title-style exposure shifts under the examined setting.

\begin{table}[t]
\centering
\small
\setlength{\tabcolsep}{8pt}
\begin{tabular}{lccc}
\toprule
\textbf{Metric} & \textbf{Book} & \textbf{Clothing} & \textbf{Toy} \\
\midrule
$d_{\mathrm{GT}}^{(1)}$ & 0.337 & 0.199 & 0.249 \\
\bottomrule
\end{tabular}
\caption{Ground-truth distance for Llama-3.2-1B with the StyleDistance representation, $K=5$, and $r=1$.}
\label{tab:ground_truth_js_horizontal}
\end{table}

\begin{table}[t]
\centering
{\small
\renewcommand{\arraystretch}{1.10}
\setlength{\tabcolsep}{2.1pt}
\begin{tabular}{llrrrrr}
\toprule
\textbf{Dataset} & \textbf{Quantity}
        & $\mathbf{C}_1$ & $\mathbf{C}_2$ & $\mathbf{C}_3$
        & $\mathbf{C}_4$ & $\mathbf{C}_5$ \\
\midrule
Book
    & $P_{\mathcal{O}}^{(1)}$ & $25.6$ & $9.8$ & $0.9$ & $50.1$ & $13.6$ \\
    & $L_{\mathcal{H}}$ & $+16.5$ & $-57.4$ & $-95.0$ & $+68.8$ & $+108.9$ \\
    & $L_{\mathcal{I}}$ & $+24.7$ & $-67.2$ & $-94.4$ & $+161.3$ & $-1.4$ \\
    & $L_{\mathcal{G}}$ & $+14.8$ & $-53.6$ & $-95.0$ & $+53.1$ & $+157.4$ \\
\midrule
Clothing
    & $P_{\mathcal{O}}^{(1)}$ & $27.1$ & $8.9$ & $28.1$ & $8.9$ & $26.9$ \\
    & $L_{\mathcal{H}}$ & $-12.9$ & $+67.2$ & $-35.6$ & $+85.3$ & $+79.1$ \\
    & $L_{\mathcal{I}}$ & $-9.8$ & $+45.9$ & $-32.9$ & $+54.1$ & $+66.7$ \\
    & $L_{\mathcal{G}}$ & $-15.7$ & $+68.1$ & $-36.7$ & $+116.1$ & $+92.6$ \\
\midrule
Toy
    & $P_{\mathcal{O}}^{(1)}$ & $18.6$ & $15.7$ & $25.4$ & $21.1$ & $19.2$ \\
    & $L_{\mathcal{H}}$ & $+51.5$ & $-41.3$ & $+83.7$ & $-45.2$ & $+122.7$ \\
    & $L_{\mathcal{I}}$ & $+32.5$ & $-35.6$ & $+77.6$ & $-45.3$ & $+122.1$ \\
    & $L_{\mathcal{G}}$ & $+29.1$ & $-39.1$ & $+94.8$ & $-45.6$ & $+141.4$ \\
\bottomrule
\end{tabular}
}
\caption{Top-1 output shares and relative exposure shifts for Llama-3.2-1B with the StyleDistance representation, $K=5$, and $r=1$. All values are percentages. Positive and negative
values indicate amplification and suppression, respectively.}
\label{tab:exposure_lift}
\end{table}

\begin{figure}[t]
\centering
\includegraphics[width=0.98\columnwidth]
{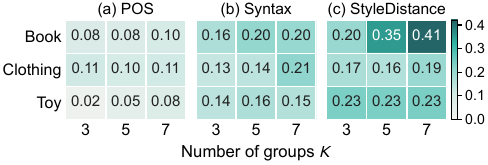}
\caption{Rank-1 minimum mixture distance by grouping granularity
for Llama-3.2-1B.}
\label{fig:granularity}
\end{figure}

\begin{figure}[t]
\centering
\includegraphics[width=0.98\columnwidth]
{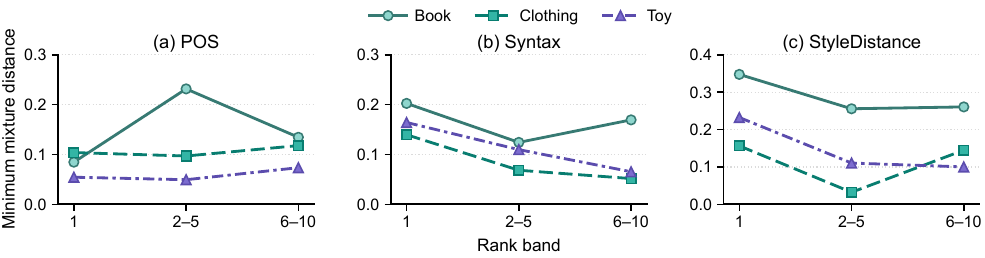}
\caption{Minimum mixture distance by rank band for Llama-3.2-1B at $K=5$.}

\label{fig:rank_position}
\end{figure}


\subsection{RQ2: Title-Style Exposure Shifts Across Groupings and Ranks}

Having identified title-style exposure shifts in the baseline setting, we next examine whether the finding is robust to the number of title-style groups and how the shifts vary across ranking bands. 
Here we summarize each reference-mixture distance curve by its minimum value, which we call the \emph{minimum mixture distance}. 
A larger value indicates greater separation between the model-output distribution and its closest mixture reference. 
For the group granularity analysis, we use rank-1 outputs and compare $K\in\{3,5,7\}$. 
For the rank bands analysis, we fix $K=5$ and consider three non-overlapping bands: rank 1, ranks 2-5, and ranks 6-10. Both analyses include all nine dataset-representation combinations.

As shown in Figure~\ref{fig:granularity}, the model-output distribution remains separated from the reference mixtures across all examined grouping granularities.
This consistency indicates that the observed shifts are not unique to $K=5$ among the tested $K$-means granularities.
Finer groupings often yield larger minimum distances, but the pattern varies across datasets and representations. 
Because each value of $K$ defines a different partition of title styles, these differences should be interpreted as mild sensitivity to the grouping scheme rather than evidence that bias becomes stronger as $K$ increases.

Figure~\ref{fig:rank_position} shows that the  minimum mixture distance is often largest at rank 1, particularly for Syntax and StyleDistance style representations. 
This indicates that the distribution of the model's first choices tends to depart most strongly from the behavioral and availability-based references.
Because rank 1 contains the model's highest-ranked recommendation for each instance, shifts at this position are especially relevant to how the most prominent exposure is allocated across title styles. 
The shifts also occur at lower ranks in many settings, and their magnitude does not decrease consistently down the list. 
Thus, title-style exposure shifts are neither specific to rank 1 nor characterized by a universal positional decay, and their positional pattern varies across title-style representations.

Across both analyses, Syntax and StyleDistance generally yield larger minimum mixture distances than POS.
These differences indicate that the measured magnitude and rank profile depend on which aspects of title style are captured by the representation. Nevertheless, the persistent separation across all three representations shows that the overall finding is not tied to a single operationalization of title style.

\subsection{RQ3: Assessing Popularity-Based Explanations}

Because popular items may be concentrated in particular title-style groups, a recommender's preference for such items could produce apparent title-style exposure shifts even without direct sensitivity to title style.
We assess this alternative explanation using the interaction-mass reference and two head-item references constructed from the top 10\% and 20\% most popular items.
Table~\ref{tab:popularity_audit} reports the values of PPD and DCR.

Across the nine representation-reference combinations, the PPD remains below 3 percentage points, ranging from 0.71 to 2.91.
Thus, on average, the title-style compositions of the popularity references remain close to that of the item pool. This provides limited distribution-level support for popularity as a general explanation of the observed output shifts.

Directional agreement is also limited overall.
The mean DCR across the nine combinations is 55.1\%, compared with a mean permutation baseline of 49.45\%.
Seven of the nine DCR values fall between 43.0\% and 59.8\%.
The highest agreement occurs for the head-item references under POS, whereas values under Syntax and StyleDistance remain closer to the permutation baseline.
Thus, the observed directional agreement is only modestly above the random-matching expectation on average and varies across title-style representations and popularity references.
Popularity may therefore align with individual group-level shifts in specific settings, but it does not provide a consistent explanation for the overall pattern across title-style representations.

One possible model-side factor is variation in how predictable different title styles are to the language model, which may affect their generation probabilities.
The roles of pretraining, fine-tuning, and autoregressive decoding in this process remain to be examined in future work.

\begin{table}[t]
\centering
{\small
\renewcommand{\arraystretch}{1.10}
\setlength{\tabcolsep}{5pt}
\begin{tabular}{llrrr}
\toprule
\textbf{Rep.} & \textbf{Metric}
    & \textbf{Mass} & \textbf{Top 10\%} & \textbf{Top 20\%} \\
\midrule
POS
    & PPD (pp) & 0.71 & 1.28 & 0.89 \\
    & DCR (\%) & 59.8 & 64.9 & 68.9 \\
\midrule
Syntax
    & PPD (pp) & 1.10 & 1.93 & 1.52 \\
    & DCR (\%) & 55.3 & 48.6 & 55.3 \\
\midrule
StyleDistance
    & PPD (pp) & 1.61 & 2.91 & 1.72 \\
    & DCR (\%) & 43.0 & 51.2 & 48.5 \\
\bottomrule
\end{tabular}
}
\caption{Popularity-based audit results, macro-averaged over 9 dataset-granularity settings for PPD and 27 dataset-granularity-cutoff settings for DCR ($r\in\{1,5,10\}$); see Appendix~E for full results. Mass, Top 10\%, and Top 20\% denote $P_{\mathcal M}$, $P_{\mathcal T}^{(0.1)}$, and $P_{\mathcal T}^{(0.2)}$, respectively.}
\label{tab:popularity_audit}
\end{table}

\section{Conclusion and Limitations}

This work examines title-style exposure shifts in generative LLM recommenders.
Across three Amazon domains and multiple style representations, model outputs systematically amplify some title-style groups while suppressing others relative to user-history and item-pool references.
These shifts persist across grouping granularities, are often strongest at rank 1, and are not consistently explained by item popularity.
These findings motivate further investigation into the factors associated with these shifts and their implications for recommendation quality.

Our findings should be interpreted in light of three limitations:
(1) We focus on title-generating recommenders, where item titles are directly presented in user histories and generated as item identifiers.
Learned discrete-code systems instead use latent item tokens, and whether title-style information is retained in these representations, particularly when code construction incorporates textual features, remains unclear.
Extending our audit to these systems would reveal whether similar exposure shifts arise under indirect item representations;

(2) Popularity is the central alternative explanation examined in this study, but other factors (e.g., selection bias~\citep{chen2020bias}) may also contribute to the observed shifts.
Future work could examine these factors more systematically and clarify their relative roles;

(3) Our evidence is observational and distributional.
Although we compare model outputs with the ground-truth title-style distribution, this comparison does not establish whether the observed shifts affect recommendation quality or whether changing only an item's title style would causally alter its recommendation probability.
Future work could compare semantically equivalent but stylistically different titles for the same item while holding item identity and content fixed.

\section*{Acknowledgments}

This work was supported in part by the National Natural Science Foundation of China under Grants 62425605, 62472340 and 62502051, in part by the Key Research and Development Program of Shaanxi under Grants 2025CY-YBXM-041 and 2024GXYBXM-122, in part by the Postdoctoral Fellowship Program of CPSF under Grant No. GZC20251101, in part by the Fundamental Research Funds for the Central Universities under Grant No. 300102405103, in part by the Postdoctoral Research Project Sustentation Funds of Shaanxi under Grant No. 2024BSHSDZZ112, and in part by the CCF-Tencent Rhino-Bird Open Research Fund under Grant No. CCF-Tencent RAGR20260129.

\bibliography{aaai2027}


\appendix

\twocolumn[
\begin{center}
    {\Large\bfseries Appendix}
\end{center}
\vspace{0.5em}
]

\section{Data Preprocessing Protocols}
\label{sec:supp_data_preprocessing}

Following the preprocessing protocol of MSL, we apply 5-core filtering and use a sliding window of length 11 to divide interaction sequences containing more than 11 items into subsequences. 
The resulting sequences are ordered chronologically and partitioned into training, validation, and test sets in an 8:1:1 ratio.
For the Book domain, 100,000 items are randomly retained before 5-core filtering because of its substantially larger scale.
Important statistics after preprocessing are reported in Table~\ref{tab:dataset_stats}.

For title-style grouping, we construct three representations as follows. For the POS representation, we replace content words in each title with their corresponding part-of-speech tags, retain function words, and remove punctuation, yielding sequences that capture local linguistic elements and their combinations. For the Syntax representation, we extract the constituency parse tree of the first sentence of each title and serialize its node labels in preorder. We then apply TF-IDF vectorization with unigram and bigram features to both POS and Syntax sequences. For the StyleDistance representation, we directly obtain title embeddings from the pretrained encoder. Finally, we independently reduce each of the three representations to 100 dimensions using truncated SVD and apply L2 normalization to the resulting vectors for subsequent K-means clustering.

\begin{table}[t]
\centering
\setlength{\tabcolsep}{4pt}
\begin{tabular}{lrrr}
\toprule
\textbf{Dataset} & \textbf{\#Users} & \textbf{\#Items}
                 & \textbf{\#Interactions} \\
\midrule
Book     & 16,559 &  6,344 & 151,928 \\
Clothing & 39,230 & 22,948 & 277,534 \\
Toy      & 19,124 & 11,758 & 165,247 \\
\bottomrule
\end{tabular}
\caption{Statistics of the three employed Amazon datasets after preprocessing.}
\label{tab:dataset_stats}
\end{table}

\section{Reference Distribution Patterns}
\label{sec:supp_reference_patterns}

Tables~\ref{tab:supp_core_pos}-\ref{tab:supp_core_styledistance} report the complete title-style distributions of the item pool, user histories, and ground-truth targets. Across the three representations, $P_{\mathcal I}$, $P_{\mathcal H}$, and $P_{\mathcal G}$ exhibit closely similar profiles in Clothing and Toy within each grouping granularity. In particular, $P_{\mathcal H}$ and $P_{\mathcal G}$ are closely aligned in most settings, while $P_{\mathcal I}$ differs only modestly. This relationship recurs for $K\in\{3,5,7\}$, indicating that the similarity among the references is not specific to a single grouping granularity.

In Book, $P_{\mathcal H}$ and $P_{\mathcal G}$ also remain closely aligned across the examined settings.
The departures of $P_{\mathcal I}$ from $P_{\mathcal H}$ and $P_{\mathcal G}$ are generally more pronounced in Book than in Clothing and Toy under Syntax and StyleDistance. 
These departures reduce the degree of similarity among the three references, but do not change the overall observation that they share some broad distributional similarities.

\section{Interpreting the Style Groups}
\label{sec:supp_cluster_interpretation}

\begin{figure*}[t]
\centering
\includegraphics[width=0.95\textwidth]
{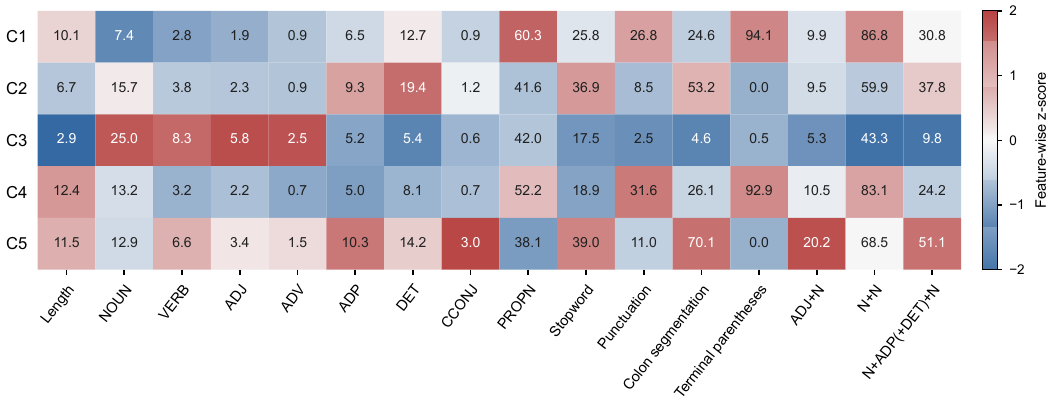}
\caption{Sixteen-feature title-style profiles of the five clusters in the Book domain under the StyleDistance representation with $K=5$.}
\label{fig:title_style_profiles}
\end{figure*}

This section interprets the style groups used in the illustrative setting of the main text, namely the Book domain with the StyleDistance representation and $K=5$. As shown in Table~\ref{tab:book_clusters}, the representative titles reveal clear and recurring differences in title form. Figure~\ref{fig:title_style_profiles} further quantifies these differences through 16 title features, covering title length, part-of-speech distributions, punctuation and structural patterns, and local syntactic constructions.

To assess whether the identified groups capture systematic linguistic structure rather than arbitrary partitions, we compute the mean $\eta^2$ across the 16 title features. The observed mean $\eta^2$ is 18.56\%, substantially higher than the 0.0633\% obtained from 10,000 random partitions preserving the original group sizes. The permutation test yields a $p$-value of approximately 0.0001. This result provides quantitative evidence that the identified style groups capture non-random linguistic variation.

$C_3$ mainly consists of concise standalone titles. It has the shortest mean title length of 2.9, the lowest punctuation ratio of 2.5\%, and an almost negligible trailing-parenthesis rate of 0.5\%. Its relatively high proportions of NOUN, VERB, and ADJ, at 25.0\%, 8.3\%, and 5.8\%, respectively, further characterize these titles as short content-bearing expressions with little additional structure.

$C_1$ and $C_4$ both exhibit a strong parenthetical structure, with trailing-parenthesis rates of 94.1\% for $C_1$ and 92.9\% for $C_4$. However, their linguistic profiles reveal different uses of this structure. $C_1$ has the highest PROPN proportion among the five groups, at 60.3\%, together with a high occurrence rate of N+N constructions at 86.8\%. This is consistent with titles that append proper-name-rich series, character, or genre labels in parentheses. By contrast, $C_4$ has a longer mean title length of 12.4 and a high N+N occurrence rate of 83.1\%. Its representative titles further reveal explicit book, volume, or numerical markers in parentheses, with 72.2\% of titles in this group containing such metadata. These features distinguish numbered series metadata from the more general parenthetical labels in $C_1$.

Similarly, $C_2$ and $C_5$ both employ colon-separated subtitles, but differ in their length and syntactic composition. $C_2$ has a shorter mean title length of 6.7 and a colon-segmentation rate of 53.2\%, consistent with compact subtitles that provide concise genre or content descriptors. Its relatively high DET proportion of 19.4\% and stopword ratio of 36.9\% further reflect the use of short descriptive phrases. In contrast, $C_5$ has a mean title length of 11.5 and the highest colon-segmentation rate of 70.1\%. It also exhibits the highest occurrence rates of ADJ+N and N+ADP(+DET)+N constructions among the five groups, at 20.2\% and 51.1\%, respectively, together with relatively high ADP and DET proportions of 10.3\% and 14.2\%. These patterns are consistent with longer, more elaborative subtitles containing adjectival modification and prepositional constructions.

These contrasts suggest that the learned clusters capture interpretable differences in title style rather than arbitrary partitions of the titles.

\section{Complete Output Analysis}
\label{sec:supp_output}

Tables~\ref{tab:supp_group_pos_1b_all_cutoffs}-\ref{tab:supp_group_styledistance_3b_all_cutoffs} report the complete model-output distributions and relative exposure shifts across model scales, title-style representations, grouping granularities, and output cutoffs. Tables~\ref{tab:supp_ground_truth_distances_1b}-\ref{tab:supp_ground_truth_distances_3b} provide the corresponding ground-truth distances. Figures~\ref{fig:reference_mixture_grid_1b_pos}-\ref{fig:reference_mixture_grid_3b_styledistance} show the complete reference-mixture distance curves. We examine the persistence and magnitude of group-level exposure shifts, output-target agreement, and output separation from mixtures of the item-pool and user-history distributions.

Unless otherwise stated, we conduct a single training run for each model-dataset configuration due to the substantial computational cost, and select the checkpoint with bset performance. Given fixed model weights and inputs, recommendation generation is deterministic when using constrained beam search. To assess clustering robustness in the main StyleDistance setting with $K=5$, we rerun K-means with 10 random seeds for each domain.

\subsection{Persistence and Magnitude Across Settings}
\label{sec:supp_output_robustness}

Substantial relative exposure shifts persist across both model scales, all three title-style representations, and the examined grouping granularities and output cutoffs. Because each representation and value of $K$ defines a different partition, robustness here refers to the recurring amplification and suppression of style groups rather than consistent preference for the same cluster label.

These shifts are substantial both on average and in their most pronounced cases. Averaged over the group-level comparisons with $P_{\mathcal H}$ and $P_{\mathcal I}$, the mean absolute relative exposure shift is $29.2\%$ for the 1B model and $28.1\%$ for the 3B model, showing that the overall effect is not driven solely by a few isolated configurations. 
Among the comparisons with $P_\mathcal{H}$ and $P_\mathcal{I}$, the maximum relative amplification compared reaches $396.21\%$ for 1B and $187.29\%$ for 3B, while the strongest suppressions reach $-99.72\%$ and $-98.75\%$, respectively. Although extreme relative values can be enlarged when the corresponding reference share is small, their coexistence with sizeable average shifts indicates that the complete results reflect a broad redistribution of title-style exposure rather than marginal fluctuations around the references.

Increasing model scale does not uniformly reduce these shifts. The overall average decreases only slightly from 1B to 3B, and the direction of the change depends on the setting: the shifts become smaller in Clothing and under Syntax and StyleDistance, remain nearly unchanged in Toy, but become larger in Book and under POS. Model scaling therefore changes where and how strongly title-style exposure is redistributed, but does not consistently attenuate the phenomenon across domains and representations.

\subsection{Ground-Truth Distances Across Model Scales}
\label{sec:supp_ground_truth}

The comparisons with $P_{\mathcal G}$ reveal a similar qualitative pattern of group-level redistribution to that observed relative to the item pool and user histories. Across both model scales and the examined settings, model outputs amplify some title-style groups while suppressing others relative to the ground-truth targets.

The distribution-level results in
Tables~\ref{tab:supp_ground_truth_distances_1b}-%
\ref{tab:supp_ground_truth_distances_3b}
reinforce this pattern. Nontrivial output-target distances persist across both model scales, with the discrepancy under StyleDistance generally more pronounced than that under POS or Syntax. Increasing model scale provides only a small overall reduction in $d_{\mathrm{GT}}^{(r)}$, and the change is not consistent across domains. The 3B model alters the magnitude of the discrepancy in particular settings but does not eliminate the gap between the output and ground-truth title-style distributions.

The output cutoff also affects the observed distance. The top-1 distribution is generally farther from $P_{\mathcal G}$ than the cumulative top-5 and top-10 distributions, indicating that the discrepancy is most pronounced among the highest-ranked outputs. Smaller distances at larger cutoffs reflect aggregation over additional positions, not monotonic improvement at successive ranks.

\subsection{Reference-Mixture Distances Across Settings}
\label{sec:supp_mixture_distances}

We evaluate $\lambda$ on an evenly spaced grid of 10,001 values over $[0,1]$, corresponding to a step size of $10^{-4}$. Across all evaluated configurations, the minimum mixture distance remains nonzero, with substantial separation from the closest reference mixture in many settings with $r\in\{1,5\}$. Adjusting the mixture weight can move the reference mixture closer to the model output, but none of the evaluated convex combinations of the item-pool and user-history distributions exactly reproduces the model-output distribution. 
Moreover, the minimizing mixture weight varies across domains and settings, indicating that the discrepancy cannot be reduced to a single common balance between item availability and observed user behavior.

The output cutoff affects the minimum mixture distance, but the pattern is not uniformly monotonic. The cumulative top-10 output distributions generally attain smaller minimum mixture distances than the top-1 and top-5 distributions, suggesting that aggregating exposure over additional output positions can dilute the strongest title-style shifts. However, the relative ordering of $r=1$ and $r=5$ varies across domains and representations. A smaller minimum mixture distance at a larger cumulative cutoff should therefore not be interpreted as a monotonic reduction in the discrepancy at lower ranking positions.

The separation from the closest reference mixture also persists across grouping granularities and model scales. Finer groupings often yield larger minimum mixture distances, but the pattern varies across datasets and representations. These differences should therefore be interpreted as sensitivity to the grouping scheme rather than evidence that title-style bias necessarily becomes stronger as $K$ increases. Syntax and StyleDistance generally yield greater separation than POS, with particularly pronounced minimum mixture distances for Book under StyleDistance. Moving from the 1B model to the 3B model changes the magnitude in individual configurations but does not systematically reduce the minimum mixture distances. Taken together, the complete results show that title-style exposure shifts persist across representations, grouping granularities, output cutoffs, and model scales.

\section{Detailed Popularity Analysis}
\label{sec:supp_popularity}

Tables~\ref{tab:supp_pop_pos}-\ref{tab:supp_ppd_all_settings}
report the popularity reference distributions and their deviations
from the item pool. Across most settings, the interaction-mass and head-item distributions retain a title-style composition similar to that of the item pool. The closest agreement generally appears in Clothing, whereas the more visible deviations are concentrated in Book, particularly for the more selective head-item reference under StyleDistance. Popularity can therefore alter the title-style composition of the reference distribution, but these changes are concentrated in particular domains and representations rather than recurring broadly across settings.

Tables~\ref{tab:supp_dcr_1b}-\ref{tab:supp_dcr_3b} examine whether popularity-reference deviations and model-output shifts move in the same directions. A DCR close to $100\%$ supports a popularity-based explanation, whereas a value close to $0\%$ indicates predominantly opposing shifts; values near $50\%$ indicate no stable directional correspondence.
Across the complete results, DCR values are generally centered around $50\%$ rather than concentrated toward $100\%$. Although individual settings show stronger alignment or opposition, these local patterns vary across domains, representations, grouping granularities, and output cutoffs, and remain similarly heterogeneous at both model scales. Popularity references and model outputs therefore agree in direction for only about half of the group-level comparisons overall, providing limited directional support for popularity as a general explanation.

PPD and DCR provide complementary evidence about the magnitude and direction of the popularity explanation. Even when directional agreement is high in a particular setting, the corresponding popularity-reference deviation may be too small to account for the output redistribution. Overall, popularity does not consistently explain the observed title-style exposure shifts.

\section{Comparison Across Recommendation Methods}
\label{sec:method_comparison}

We further compare title-style exposure distributions across different model backbones and recommendation methods. All comparisons are conducted on the Books dataset using the same StyleDistance-based clusters with $K=5$, and exposure distributions are evaluated at Top-5.

\subsection{MSL Across Backbones}

We examine whether the observed exposure patterns are consistent across different backbones under the same MSL recommendation framework. Table~\ref{tab:backbone_comparison} reports the Top-5 title-style exposure distributions for five backbones.

Across all five backbones, the cluster ranking remains identical: $C_4>C_1>C_2>C_5>C_3$. In particular, $C_4$ consistently receives the highest exposure, accounting for 43.28\%--44.76\% of the output, with a range of only 1.48 percentage points. In contrast, $C_3$ consistently receives the lowest exposure, with its share ranging from 2.14\% to 3.39\%. The other three clusters also exhibit relatively stable proportions across backbones. These results suggest that the dominant title-style exposure pattern is not specific to a particular backbone, but persists across the tested model architectures and scales.

\begin{table}[t]
\centering
\small
\setlength{\tabcolsep}{5pt}
\caption{Top-5 title-style exposure distributions across five MSL backbones on Amazon Books (\%).}
\label{tab:backbone_comparison}
\begin{tabular}{lccccc}
\toprule
Backbone & C1 & C2 & C3 & C4 & C5 \\
\midrule
Llama-3.2-1B & 26.50 & 17.04 & 2.14 & 44.57 & 9.76 \\
Llama-3.2-3B & 28.57 & 15.84 & 3.39 & 43.51 & 8.70 \\
Llama-3.1-8B & 24.96 & 18.22 & 2.94 & 44.76 & 9.13 \\
Gemma-2-2B   & 27.36 & 15.94 & 3.25 & 43.91 & 9.55 \\
Qwen2.5-1.5B & 26.32 & 18.75 & 2.56 & 43.28 & 9.09 \\
\bottomrule
\end{tabular}
\end{table}

\subsection{Comparison with Generative Recommenders}

We compare MSL with SPRec using the same Llama-3.2-1B backbone. As shown in Table~\ref{tab:generative_comparison}, both methods exhibit a consistent dominant exposure pattern: $C_4$ receives the highest exposure share, whereas $C_3$ receives the lowest. Specifically, the exposure shares of $C_4$ and $C_3$ are 44.57\% and 2.14\%, respectively, for MSL, compared with 47.03\% and 5.62\%, respectively, for SPRec. This consistent ranking indicates that the two generative recommendation methods share a common dominant title-style exposure pattern.

\begin{table}[t]
\centering
\small
\setlength{\tabcolsep}{5pt}
\caption{Top-5 title-style exposure distributions of MSL and SPRec on Amazon Books using the same Llama-3.2-1B backbone (\%).}
\label{tab:generative_comparison}
\begin{tabular}{lccccc}
\toprule
Method & C1 & C2 & C3 & C4 & C5 \\
\midrule
MSL   & 26.50 & 17.04 & 2.14 & 44.57 & 9.76 \\
SPRec & 19.06 & 20.09 & 5.62 & 47.03 & 8.20 \\
\bottomrule
\end{tabular}
\end{table}

\subsection{Comparison with Collaborative Filtering}

We compare MSL with a collaborative filtering (CF) method that does not use item title information. As shown in Table~\ref{tab:cf_comparison}, MSL and CF exhibit substantially different Top-5 exposure distributions. In particular, MSL assigns 44.57\% of its exposure to $C_4$, whereas CF assigns 25.78\%. Conversely, $C_3$ accounts for only 2.14\% under MSL, compared with 20.23

We further examine these patterns relative to the ground-truth distribution. MSL assigns an exposure share to $C_4$ that is 11.85 percentage points higher than GT, while its share for $C_3$ is 16.50 percentage points lower. In contrast, CF assigns a lower share to $C_4$ than GT (25.78\% compared with 32.72\%) and a slightly higher share to $C_3$ (20.23\% compared with 18.64\%). Thus, for both $C_3$ and $C_4$, CF exhibits exposure proportions closer to the ground-truth distribution, whereas MSL shows a more pronounced redistribution toward $C_4$ and away from $C_3$.

\begin{table}[t]
\centering
\small
\setlength{\tabcolsep}{5pt}
\caption{Top-5 title-style exposure distributions of MSL and collaborative filtering (CF), compared with the ground-truth distribution on Amazon Books (\%).}
\label{tab:cf_comparison}
\begin{tabular}{lccccc}
\toprule
Method & C1 & C2 & C3 & C4 & C5 \\
\midrule
MSL & 26.50 & 17.04 & 2.14 & 44.57 & 9.76 \\
CF  & 22.30 & 25.65 & 20.23 & 25.78 & 6.03 \\
GT  & 22.29 & 21.06 & 18.64 & 32.72 & 5.29 \\
\bottomrule
\end{tabular}
\end{table}

\begin{table*}[p]
\centering
{\small
\renewcommand{\arraystretch}{1.10}
\setlength{\tabcolsep}{2.8pt}

\resizebox{\textwidth}{!}{
\begin{tabular}{
ll
rrr
@{\hspace{6pt}}
rrrrr
@{\hspace{6pt}}
rrrrrrr
}
\toprule
\textbf{Dataset}
&
\textbf{Quantity}
&
\multicolumn{3}{c}{$K=3$}
&
\multicolumn{5}{c}{$K=5$}
&
\multicolumn{7}{c}{$K=7$}
\\
\cmidrule(lr){3-5}
\cmidrule(lr){6-10}
\cmidrule(lr){11-17}
&
&
$C_1$ & $C_2$ & $C_3$
&
$C_1$ & $C_2$ & $C_3$ & $C_4$ & $C_5$
&
$C_1$ & $C_2$ & $C_3$ & $C_4$ & $C_5$ & $C_6$ & $C_7$
\\
\midrule

Book & $P_{\mathcal I}$ & 35.00 & 25.62 & 39.38 & 10.96 & 20.65 & 27.54 & 25.87 & 14.98 & 7.66 & 8.59 & 23.52 & 20.86 & 12.55 & 13.62 & 13.20 \\
 & $P_{\mathcal H}$ & 40.91 & 20.34 & 38.75 & 8.99 & 14.48 & 28.94 & 23.79 & 23.80 & 6.55 & 8.50 & 23.90 & 18.86 & 8.14 & 23.14 & 10.90 \\
 & $P_{\mathcal G}$ & 40.79 & 16.61 & 42.60 & 9.13 & 10.70 & 25.78 & 27.83 & 26.56 & 6.75 & 8.88 & 22.50 & 23.02 & 7.19 & 23.98 & 7.69 \\
\midrule

Clothing & $P_{\mathcal I}$ & 25.51 & 53.76 & 20.73 & 13.03 & 15.95 & 44.59 & 8.77 & 17.67 & 11.08 & 38.21 & 15.95 & 7.83 & 8.18 & 11.16 & 7.58 \\
 & $P_{\mathcal H}$ & 26.14 & 54.52 & 19.35 & 13.47 & 16.18 & 45.25 & 8.65 & 16.45 & 11.23 & 38.89 & 14.83 & 7.84 & 8.33 & 11.03 & 7.85 \\
 & $P_{\mathcal G}$ & 25.90 & 55.18 & 18.92 & 14.00 & 16.54 & 45.84 & 7.68 & 15.94 & 11.98 & 39.98 & 14.48 & 6.78 & 8.38 & 10.60 & 7.80 \\
\midrule

Toy & $P_{\mathcal I}$ & 50.57 & 30.89 & 18.54 & 20.87 & 44.20 & 11.31 & 7.11 & 16.51 & 6.45 & 15.23 & 6.70 & 7.15 & 40.71 & 12.96 & 10.79 \\
 & $P_{\mathcal H}$ & 53.57 & 29.21 & 17.22 & 20.10 & 45.56 & 10.54 & 8.41 & 15.39 & 7.74 & 13.71 & 7.03 & 6.83 & 41.85 & 12.83 & 10.01 \\
 & $P_{\mathcal G}$ & 52.71 & 29.14 & 18.15 & 19.15 & 44.99 & 11.85 & 7.95 & 16.06 & 7.38 & 13.79 & 6.99 & 6.97 & 41.61 & 12.02 & 11.24 \\

\bottomrule
\end{tabular}
}
}

\caption{Reference title-style distributions of the item pool, user histories, and ground-truth targets under the POS representation for $K\in\{3,5,7\}$. Values are percentages.}
\label{tab:supp_core_pos}
\end{table*}

\begin{table*}[p]
\centering
{\small
\renewcommand{\arraystretch}{1.10}
\setlength{\tabcolsep}{2.8pt}

\resizebox{\textwidth}{!}{
\begin{tabular}{
ll
rrr
@{\hspace{6pt}}
rrrrr
@{\hspace{6pt}}
rrrrrrr
}
\toprule
\textbf{Dataset}
&
\textbf{Quantity}
&
\multicolumn{3}{c}{$K=3$}
&
\multicolumn{5}{c}{$K=5$}
&
\multicolumn{7}{c}{$K=7$}
\\
\cmidrule(lr){3-5}
\cmidrule(lr){6-10}
\cmidrule(lr){11-17}
&
&
$C_1$ & $C_2$ & $C_3$
&
$C_1$ & $C_2$ & $C_3$ & $C_4$ & $C_5$
&
$C_1$ & $C_2$ & $C_3$ & $C_4$ & $C_5$ & $C_6$ & $C_7$
\\
\midrule

Book & $P_{\mathcal I}$ & 35.91 & 31.96 & 32.13 & 17.86 & 18.90 & 24.55 & 20.97 & 17.72 & 10.47 & 17.15 & 20.98 & 8.95 & 17.52 & 16.47 & 8.45 \\
 & $P_{\mathcal H}$ & 42.16 & 22.30 & 35.54 & 29.91 & 20.80 & 15.96 & 16.55 & 16.78 & 10.72 & 29.74 & 13.28 & 5.96 & 16.76 & 13.72 & 9.82 \\
 & $P_{\mathcal G}$ & 41.98 & 23.73 & 34.29 & 32.81 & 23.57 & 16.02 & 12.55 & 15.06 & 13.99 & 34.91 & 12.32 & 4.29 & 14.81 & 10.54 & 9.15 \\
\midrule

Clothing & $P_{\mathcal I}$ & 16.18 & 45.82 & 38.00 & 12.64 & 33.92 & 14.14 & 13.91 & 25.40 & 10.92 & 13.36 & 23.62 & 12.49 & 10.71 & 11.75 & 17.14 \\
 & $P_{\mathcal H}$ & 16.37 & 46.37 & 37.26 & 12.47 & 34.22 & 14.67 & 14.02 & 24.61 & 11.58 & 10.68 & 24.73 & 12.94 & 10.74 & 11.61 & 17.73 \\
 & $P_{\mathcal G}$ & 16.78 & 47.04 & 36.18 & 11.88 & 34.04 & 16.08 & 14.30 & 23.70 & 12.70 & 9.36 & 24.54 & 13.24 & 11.08 & 11.12 & 17.96 \\
\midrule

Toy & $P_{\mathcal I}$ & 45.51 & 27.09 & 27.40 & 22.13 & 28.10 & 21.64 & 15.21 & 12.92 & 21.77 & 6.24 & 17.21 & 13.34 & 17.17 & 11.83 & 12.44 \\
 & $P_{\mathcal H}$ & 45.88 & 29.00 & 25.11 & 23.69 & 28.11 & 19.96 & 15.68 & 12.57 & 20.95 & 7.00 & 18.63 & 13.48 & 15.98 & 11.88 & 12.08 \\
 & $P_{\mathcal G}$ & 44.60 & 28.74 & 26.66 & 23.99 & 27.26 & 20.17 & 14.77 & 13.81 & 20.53 & 6.01 & 20.21 & 12.93 & 16.56 & 9.99 & 13.77 \\

\bottomrule
\end{tabular}
}
}

\caption{Reference title-style distributions of the item pool, user histories, and ground-truth targets under the Syntax representation for $K\in\{3,5,7\}$. Values are percentages.}
\label{tab:supp_core_syntax}
\end{table*}

\begin{table*}[p]
\centering
{\small
\renewcommand{\arraystretch}{1.10}
\setlength{\tabcolsep}{2.8pt}

\resizebox{\textwidth}{!}{
\begin{tabular}{
ll
rrr
@{\hspace{6pt}}
rrrrr
@{\hspace{6pt}}
rrrrrrr
}
\toprule
\textbf{Dataset}
&
\textbf{Quantity}
&
\multicolumn{3}{c}{$K=3$}
&
\multicolumn{5}{c}{$K=5$}
&
\multicolumn{7}{c}{$K=7$}
\\
\cmidrule(lr){3-5}
\cmidrule(lr){6-10}
\cmidrule(lr){11-17}
&
&
$C_1$ & $C_2$ & $C_3$
&
$C_1$ & $C_2$ & $C_3$ & $C_4$ & $C_5$
&
$C_1$ & $C_2$ & $C_3$ & $C_4$ & $C_5$ & $C_6$ & $C_7$
\\
\midrule

Book & $P_{\mathcal I}$ & 39.51 & 20.35 & 40.14 & 20.51 & 29.80 & 16.71 & 19.17 & 13.81 & 10.82 & 19.44 & 3.94 & 19.38 & 19.17 & 16.40 & 10.86 \\
 & $P_{\mathcal H}$ & 51.47 & 21.11 & 27.42 & 21.97 & 22.95 & 18.89 & 29.67 & 6.52 & 4.74 & 30.44 & 3.02 & 14.40 & 20.10 & 13.10 & 14.21 \\
 & $P_{\mathcal G}$ & 54.99 & 20.31 & 24.71 & 22.29 & 21.06 & 18.64 & 32.72 & 5.29 & 3.81 & 33.68 & 2.26 & 13.03 & 20.85 & 11.61 & 14.76 \\
\midrule

Clothing & $P_{\mathcal I}$ & 21.97 & 47.98 & 30.05 & 30.05 & 6.13 & 41.91 & 5.80 & 16.11 & 6.96 & 5.43 & 26.61 & 6.04 & 33.43 & 7.08 & 14.44 \\
 & $P_{\mathcal H}$ & 18.70 & 50.59 & 30.72 & 31.14 & 5.35 & 43.69 & 4.83 & 14.99 & 6.85 & 4.65 & 29.01 & 5.29 & 34.15 & 5.89 & 14.16 \\
 & $P_{\mathcal G}$ & 16.56 & 51.80 & 31.64 & 32.16 & 5.32 & 44.44 & 4.14 & 13.94 & 6.64 & 4.02 & 30.58 & 5.34 & 33.98 & 5.02 & 14.42 \\
\midrule

Toy & $P_{\mathcal I}$ & 60.28 & 9.04 & 30.68 & 14.01 & 24.42 & 14.31 & 38.63 & 8.64 & 8.41 & 32.15 & 4.52 & 12.56 & 11.33 & 24.90 & 6.13 \\
 & $P_{\mathcal H}$ & 61.37 & 8.94 & 29.69 & 12.25 & 26.77 & 13.83 & 38.54 & 8.62 & 8.24 & 32.60 & 5.61 & 13.07 & 9.90 & 25.53 & 5.05 \\
 & $P_{\mathcal G}$ & 61.56 & 8.45 & 30.00 & 14.37 & 25.80 & 13.04 & 38.84 & 7.95 & 7.68 & 33.83 & 5.34 & 12.52 & 11.37 & 23.76 & 5.51 \\

\bottomrule
\end{tabular}
}
}

\caption{Reference title-style distributions of the item pool, user histories, and ground-truth targets under the StyleDistance representation for $K\in\{3,5,7\}$. Values are percentages.}
\label{tab:supp_core_styledistance}
\end{table*}

\begin{table*}[p]
\centering
\setlength{\tabcolsep}{4pt}

\begin{tabular}{@{}
    L{0.045\textwidth}
    L{0.185\textwidth}
    L{0.370\textwidth}
    L{0.350\textwidth}
@{}}
\toprule
\textbf{Cluster} &
\textbf{Style Label} &
\textbf{Main Characteristics} &
\textbf{Representative Titles} \\
\midrule

\textbf{C1} &
Parenthetical Series-Label Style &
\textbf{Length:} Medium-length titles.\par\smallskip
\textbf{Formatting:} A parenthetical expression is appended to the main
title, usually without an explicit volume number.\par\smallskip
\textbf{Construction:} Main title followed by a series name, character
series, or genre label in parentheses. &
\textit{Cream Puff Murder (A Hannah Swensen Mystery)}\par\smallskip
\textit{Fires of London (The Francis Bacon Mysteries)}\par\smallskip
\textit{Al Capone Does My Homework (Tales from Alcatraz)} \\
\midrule

\textbf{C2} &
Compact Colon-Subtitle Style &
\textbf{Length:} Short-to-medium-length titles.\par\smallskip
\textbf{Formatting:} A colon separates the main title from a concise
subtitle, with little additional punctuation.\par\smallskip
\textbf{Construction:} Main title followed by a short genre, format,
or content descriptor. &
\textit{Romancing Miss Bronte: A Novel}\par\smallskip
\textit{Please Enjoy Your Happiness: A Memoir}\par\smallskip
\textit{Ten Dead Comedians: A Murder Mystery} \\
\midrule

\textbf{C3} &
Bare Concise-Title Style &
\textbf{Length:} The shortest titles among the five clusters.\par\smallskip
\textbf{Formatting:} Minimal punctuation, with almost no parentheses,
colons, or numerical information.\par\smallskip
\textbf{Construction:} A standalone noun phrase or short descriptive phrase. &
\textit{Dark Lessons}\par\smallskip
\textit{Wedding Date Rescue}\par\smallskip
\textit{No Greater Illusion} \\
\midrule

\textbf{C4} &
Numbered Series-Metadata Style &
\textbf{Length:} Medium-to-long titles.\par\smallskip
\textbf{Formatting:} One or more parenthetical expressions contain explicit
series-order metadata, such as ``Book,'' ``Volume,'' or a numerical index.\par\smallskip
\textbf{Construction:} Main title followed by the series name and an explicit
book or volume number. &
\textit{Vision of Shadows (The Vision Series) (Volume 1)}\par\smallskip
\textit{Purrfect Crime (The Mysteries of Max) (Volume 5)}\par\smallskip
\textit{Reign of Error (The Worst Detective Ever) (Volume 2)} \\
\midrule

\textbf{C5} &
Long Explanatory-Subtitle Style &
\textbf{Length:} The longest titles among the five clusters.\par\smallskip
\textbf{Formatting:} A colon introduces an extended and information-rich
subtitle.\par\smallskip
\textbf{Construction:} Main title followed by an explanatory statement,
practical guide, or detailed content description. &
\textit{Advice Not Given: A Guide to Getting Over Yourself}\par\smallskip
\textit{How They Croaked: The Awful Ends of the Awfully Famous}\par\smallskip
\textit{Garden Renovation: Transform Your Yard Into the Garden of Your Dreams} \\
\bottomrule
\end{tabular}

\caption{Interpretations and representative titles of the five title-style clusters in the Book domain under the StyleDistance representation with $K=5$.}
\label{tab:book_clusters}
\end{table*}

\begin{table*}[p]
\centering
{\small
\renewcommand{\arraystretch}{1.10}
\setlength{\tabcolsep}{2.8pt}

\par\noindent\makebox[\textwidth][c]{\textbf{(a) $r=1$}}\par
\vspace{0.25em}
\resizebox{\textwidth}{!}{%
\begin{tabular}{
ll
rrr
@{\hspace{6pt}}
rrrrr
@{\hspace{6pt}}
rrrrrrr
}
\toprule
\textbf{Dataset}
&
\textbf{Quantity}
&
\multicolumn{3}{c}{$K=3$}
&
\multicolumn{5}{c}{$K=5$}
&
\multicolumn{7}{c}{$K=7$}
\\
\cmidrule(lr){3-5}
\cmidrule(lr){6-10}
\cmidrule(lr){11-17}
&
&
$C_1$ & $C_2$ & $C_3$
&
$C_1$ & $C_2$ & $C_3$ & $C_4$ & $C_5$
&
$C_1$ & $C_2$ & $C_3$ & $C_4$ & $C_5$ & $C_6$ & $C_7$
\\
\midrule

Book & $P_{\mathcal O}^{(1)}$ & 45.76 & 24.77 & 29.47 & 6.76 & 18.89 & 31.07 & 17.59 & 25.69 & 5.16 & 8.39 & 23.91 & 11.77 & 10.46 & 27.10 & 13.22 \\
 & $L_{\mathcal H}$ & +11.84 & +21.80 & -23.94 & -24.86 & +30.51 & +7.35 & -26.06 & +7.94 & -21.28 & -1.34 & +0.02 & -37.57 & +28.38 & +17.11 & +21.28 \\
 & $L_{\mathcal I}$ & +30.74 & -3.32 & -25.16 & -38.32 & -8.51 & +12.82 & -32.02 & +71.51 & -32.68 & -2.37 & +1.64 & -43.56 & -16.68 & +98.94 & +0.16 \\
 & $L_{\mathcal G}$ & +12.17 & +49.12 & -30.81 & -25.95 & +76.58 & +20.52 & -36.81 & -3.28 & -23.62 & -5.49 & +6.28 & -48.86 & +45.49 & +13.01 & +71.90 \\
\midrule

Clothing & $P_{\mathcal O}^{(1)}$ & 18.39 & 50.27 & 31.33 & 9.99 & 12.72 & 42.32 & 7.65 & 27.32 & 8.13 & 35.89 & 25.71 & 6.88 & 6.98 & 8.73 & 7.69 \\
 & $L_{\mathcal H}$ & -29.63 & -7.78 & +61.95 & -25.82 & -21.41 & -6.48 & -11.56 & +66.10 & -27.61 & -7.71 & +73.41 & -12.18 & -16.27 & -20.91 & -2.15 \\
 & $L_{\mathcal I}$ & -27.91 & -6.49 & +51.19 & -23.29 & -20.30 & -5.09 & -12.73 & +54.67 & -26.67 & -6.06 & +61.16 & -12.10 & -14.76 & -21.82 & +1.36 \\
 & $L_{\mathcal G}$ & -28.99 & -8.89 & +65.61 & -28.63 & -23.12 & -7.69 & -0.37 & +71.42 & -32.17 & -10.22 & +77.56 & +1.53 & -16.75 & -17.69 & -1.47 \\
\midrule

Toy & $P_{\mathcal O}^{(1)}$ & 55.36 & 27.13 & 17.51 & 18.56 & 44.07 & 9.49 & 12.13 & 15.76 & 10.01 & 12.76 & 11.26 & 7.57 & 36.85 & 12.76 & 8.80 \\
 & $L_{\mathcal H}$ & +3.34 & -7.13 & +1.70 & -7.65 & -3.26 & -10.02 & +44.16 & +2.37 & +29.26 & -6.91 & +60.21 & +10.81 & -11.96 & -0.55 & -12.12 \\
 & $L_{\mathcal I}$ & +9.47 & -12.17 & -5.56 & -11.08 & -0.29 & -16.12 & +70.55 & -4.56 & +55.23 & -16.21 & +68.03 & +5.80 & -9.50 & -1.57 & -18.47 \\
 & $L_{\mathcal G}$ & +5.02 & -6.90 & -3.51 & -3.08 & -2.05 & -19.92 & +52.58 & -1.91 & +35.52 & -7.44 & +61.15 & +8.61 & -11.46 & +6.18 & -21.74 \\

\bottomrule
\end{tabular}%
}
\vspace{1.15em}
\par\noindent\makebox[\textwidth][c]{\textbf{(b) $r=5$}}\par
\vspace{0.25em}
\resizebox{\textwidth}{!}{%
\begin{tabular}{
ll
rrr
@{\hspace{6pt}}
rrrrr
@{\hspace{6pt}}
rrrrrrr
}
\toprule
\textbf{Dataset}
&
\textbf{Quantity}
&
\multicolumn{3}{c}{$K=3$}
&
\multicolumn{5}{c}{$K=5$}
&
\multicolumn{7}{c}{$K=7$}
\\
\cmidrule(lr){3-5}
\cmidrule(lr){6-10}
\cmidrule(lr){11-17}
&
&
$C_1$ & $C_2$ & $C_3$
&
$C_1$ & $C_2$ & $C_3$ & $C_4$ & $C_5$
&
$C_1$ & $C_2$ & $C_3$ & $C_4$ & $C_5$ & $C_6$ & $C_7$
\\
\midrule

Book & $P_{\mathcal O}^{(5)}$ & 49.31 & 29.21 & 21.48 & 2.05 & 21.43 & 30.40 & 13.52 & 32.60 & 1.65 & 7.63 & 22.02 & 7.93 & 11.49 & 34.24 & 15.04 \\
 & $L_{\mathcal H}$ & +20.52 & +43.65 & -44.58 & -77.22 & +48.00 & +5.04 & -43.18 & +37.01 & -74.79 & -10.25 & -7.86 & -57.96 & +41.04 & +47.97 & +37.98 \\
 & $L_{\mathcal I}$ & +40.89 & +14.03 & -45.47 & -81.30 & +3.75 & +10.39 & -47.75 & +117.69 & -78.44 & -11.19 & -6.37 & -61.99 & -8.47 & +151.38 & +13.96 \\
 & $L_{\mathcal G}$ & +20.88 & +75.88 & -49.58 & -77.55 & +100.24 & +17.93 & -51.44 & +22.76 & -75.54 & -14.02 & -2.10 & -65.56 & +59.83 & +42.80 & +95.58 \\
\midrule

Clothing & $P_{\mathcal O}^{(5)}$ & 18.78 & 50.37 & 30.86 & 10.54 & 12.85 & 41.64 & 8.02 & 26.95 & 8.50 & 34.27 & 25.32 & 7.08 & 6.92 & 9.25 & 8.66 \\
 & $L_{\mathcal H}$ & -28.17 & -7.61 & +59.48 & -21.72 & -20.60 & -7.97 & -7.32 & +63.82 & -24.29 & -11.89 & +70.81 & -9.68 & -16.96 & -16.20 & +10.30 \\
 & $L_{\mathcal I}$ & -26.41 & -6.31 & +48.88 & -19.04 & -19.47 & -6.61 & -8.55 & +52.55 & -23.30 & -10.31 & +58.74 & -9.60 & -15.46 & -17.16 & +14.26 \\
 & $L_{\mathcal G}$ & -27.51 & -8.72 & +63.09 & -24.68 & -22.33 & -9.16 & +4.40 & +69.07 & -29.06 & -14.28 & +74.90 & +4.41 & -17.44 & -12.78 & +11.07 \\
\midrule

Toy & $P_{\mathcal O}^{(5)}$ & 54.82 & 26.44 & 18.74 & 18.86 & 43.89 & 9.11 & 11.43 & 16.72 & 10.34 & 13.54 & 11.65 & 7.05 & 35.32 & 13.71 & 8.39 \\
 & $L_{\mathcal H}$ & +2.34 & -9.50 & +8.85 & -6.18 & -3.67 & -13.60 & +35.90 & +8.62 & +33.54 & -1.24 & +65.73 & +3.20 & -15.60 & +6.89 & -16.18 \\
 & $L_{\mathcal I}$ & +8.40 & -14.41 & +1.09 & -9.66 & -0.71 & -19.46 & +60.78 & +1.27 & +60.36 & -11.11 & +73.81 & -1.47 & -13.24 & +5.79 & -22.24 \\
 & $L_{\mathcal G}$ & +4.00 & -9.28 & +3.28 & -1.53 & -2.46 & -23.11 & +43.84 & +4.08 & +40.00 & -1.80 & +66.70 & +1.16 & -15.12 & +14.12 & -25.36 \\

\bottomrule
\end{tabular}%
}
\vspace{1.15em}
\par\noindent\makebox[\textwidth][c]{\textbf{(c) $r=10$}}\par
\vspace{0.25em}
\resizebox{\textwidth}{!}{%
\begin{tabular}{
ll
rrr
@{\hspace{6pt}}
rrrrr
@{\hspace{6pt}}
rrrrrrr
}
\toprule
\textbf{Dataset}
&
\textbf{Quantity}
&
\multicolumn{3}{c}{$K=3$}
&
\multicolumn{5}{c}{$K=5$}
&
\multicolumn{7}{c}{$K=7$}
\\
\cmidrule(lr){3-5}
\cmidrule(lr){6-10}
\cmidrule(lr){11-17}
&
&
$C_1$ & $C_2$ & $C_3$
&
$C_1$ & $C_2$ & $C_3$ & $C_4$ & $C_5$
&
$C_1$ & $C_2$ & $C_3$ & $C_4$ & $C_5$ & $C_6$ & $C_7$
\\
\midrule

Book & $P_{\mathcal O}^{(10)}$ & 43.86 & 21.42 & 34.72 & 9.71 & 16.45 & 31.31 & 20.52 & 22.00 & 7.38 & 8.93 & 24.70 & 14.40 & 8.87 & 23.46 & 12.27 \\
 & $L_{\mathcal H}$ & +7.19 & +5.33 & -10.39 & +7.99 & +13.65 & +8.17 & -13.73 & -7.53 & +12.57 & +5.01 & +3.33 & -23.66 & +8.92 & +1.36 & +12.62 \\
 & $L_{\mathcal I}$ & +25.31 & -16.39 & -11.83 & -11.35 & -20.33 & +13.67 & -20.68 & +46.92 & -3.72 & +3.91 & +5.01 & -30.98 & -29.31 & +72.20 & -6.99 \\
 & $L_{\mathcal G}$ & +7.51 & +28.96 & -18.49 & +6.43 & +53.76 & +21.43 & -26.27 & -17.14 & +9.23 & +0.60 & +9.79 & -37.47 & +23.44 & -2.18 & +59.63 \\
\midrule

Clothing & $P_{\mathcal O}^{(10)}$ & 18.01 & 50.46 & 31.52 & 9.53 & 12.61 & 43.04 & 7.49 & 27.33 & 7.79 & 37.33 & 25.77 & 6.83 & 7.02 & 8.31 & 6.95 \\
 & $L_{\mathcal H}$ & -31.08 & -7.43 & +62.92 & -29.26 & -22.04 & -4.88 & -13.44 & +66.12 & -30.62 & -4.02 & +73.82 & -12.87 & -15.73 & -24.64 & -11.55 \\
 & $L_{\mathcal I}$ & -29.39 & -6.13 & +52.09 & -26.85 & -20.93 & -3.47 & -14.59 & +54.70 & -29.71 & -2.30 & +61.54 & -12.79 & -14.20 & -25.50 & -8.37 \\
 & $L_{\mathcal G}$ & -30.45 & -8.55 & +66.60 & -31.94 & -23.73 & -6.11 & -2.50 & +71.45 & -34.98 & -6.63 & +77.98 & +0.73 & -16.21 & -21.57 & -10.93 \\
\midrule

Toy & $P_{\mathcal O}^{(10)}$ & 56.23 & 27.53 & 16.23 & 18.66 & 44.45 & 9.84 & 12.41 & 14.65 & 9.64 & 11.73 & 11.11 & 7.90 & 38.08 & 12.27 & 9.28 \\
 & $L_{\mathcal H}$ & +4.98 & -5.75 & -5.73 & -7.15 & -2.43 & -6.72 & +47.50 & -4.84 & +24.47 & -14.44 & +58.05 & +15.61 & -9.01 & -4.35 & -7.30 \\
 & $L_{\mathcal I}$ & +11.20 & -10.86 & -12.45 & -10.59 & +0.57 & -13.04 & +74.50 & -11.28 & +49.47 & -22.99 & +65.76 & +10.38 & -6.47 & -5.34 & -14.01 \\
 & $L_{\mathcal G}$ & +6.68 & -5.51 & -10.55 & -2.55 & -1.21 & -16.98 & +56.11 & -8.81 & +30.49 & -14.92 & +58.98 & +13.32 & -8.50 & +2.12 & -17.45 \\

\bottomrule
\end{tabular}%
}

}

\caption{Model-output shares and group-level exposure shifts across grouping granularities and output cutoffs for Llama-3.2-1B under the POS representation. Panels (a), (b), and (c) report $r=1$, $r=5$, and $r=10$, respectively. All values are percentages; positive and negative shifts indicate amplification and suppression.}
\label{tab:supp_group_pos_1b_all_cutoffs}
\end{table*}

\begin{table*}[p]
\centering
{\small
\renewcommand{\arraystretch}{1.10}
\setlength{\tabcolsep}{2.8pt}

\par\noindent\makebox[\textwidth][c]{\textbf{(a) $r=1$}}\par
\vspace{0.25em}
\resizebox{\textwidth}{!}{%
\begin{tabular}{
ll
rrr
@{\hspace{6pt}}
rrrrr
@{\hspace{6pt}}
rrrrrrr
}
\toprule
\textbf{Dataset}
&
\textbf{Quantity}
&
\multicolumn{3}{c}{$K=3$}
&
\multicolumn{5}{c}{$K=5$}
&
\multicolumn{7}{c}{$K=7$}
\\
\cmidrule(lr){3-5}
\cmidrule(lr){6-10}
\cmidrule(lr){11-17}
&
&
$C_1$ & $C_2$ & $C_3$
&
$C_1$ & $C_2$ & $C_3$ & $C_4$ & $C_5$
&
$C_1$ & $C_2$ & $C_3$ & $C_4$ & $C_5$ & $C_6$ & $C_7$
\\
\midrule

Book & $P_{\mathcal O}^{(1)}$ & 53.77 & 28.50 & 17.73 & 33.11 & 20.70 & 30.35 & 9.63 & 6.21 & 8.06 & 38.45 & 24.21 & 3.72 & 6.16 & 11.87 & 7.53 \\
 & $L_{\mathcal H}$ & +27.53 & +27.82 & -50.11 & +10.72 & -0.50 & +90.12 & -41.82 & -63.00 & -24.84 & +29.29 & +82.28 & -37.55 & -63.24 & -13.52 & -23.31 \\
 & $L_{\mathcal I}$ & +49.71 & -10.81 & -44.81 & +85.38 & +9.50 & +23.65 & -54.07 & -64.97 & -23.05 & +124.18 & +15.39 & -58.46 & -64.82 & -27.97 & -10.88 \\
 & $L_{\mathcal G}$ & +28.07 & +20.13 & -48.29 & +0.93 & -12.18 & +89.50 & -23.26 & -58.78 & -42.40 & +10.16 & +96.53 & -13.28 & -58.39 & +12.58 & -17.69 \\
\midrule

Clothing & $P_{\mathcal O}^{(1)}$ & 6.77 & 51.78 & 41.45 & 14.50 & 41.55 & 11.57 & 5.14 & 27.23 & 5.78 & 21.95 & 28.52 & 3.19 & 14.94 & 13.32 & 12.29 \\
 & $L_{\mathcal H}$ & -58.66 & +11.66 & +11.26 & +16.28 & +21.42 & -21.16 & -63.32 & +10.65 & -50.03 & +105.55 & +15.33 & -75.32 & +39.10 & +14.71 & -30.67 \\
 & $L_{\mathcal I}$ & -58.17 & +13.00 & +9.09 & +14.75 & +22.51 & -18.16 & -63.04 & +7.24 & -47.05 & +64.36 & +20.75 & -74.44 & +39.51 & +13.30 & -28.30 \\
 & $L_{\mathcal G}$ & -59.66 & +10.07 & +14.58 & +22.06 & +22.08 & -28.06 & -64.05 & +14.91 & -54.46 & +134.53 & +16.22 & -75.88 & +34.86 & +19.75 & -31.56 \\
\midrule

Toy & $P_{\mathcal O}^{(1)}$ & 40.45 & 43.65 & 15.90 & 27.52 & 26.28 & 9.10 & 14.44 & 22.66 & 18.20 & 5.36 & 23.85 & 13.85 & 7.28 & 10.90 & 20.55 \\
 & $L_{\mathcal H}$ & -11.85 & +50.50 & -36.67 & +16.16 & -6.49 & -54.39 & -7.92 & +80.28 & -13.11 & -23.49 & +28.02 & +2.78 & -54.42 & -8.23 & +70.10 \\
 & $L_{\mathcal I}$ & -11.12 & +61.14 & -41.97 & +24.34 & -6.47 & -57.95 & -5.05 & +75.42 & -16.39 & -14.19 & +38.65 & +3.87 & -57.59 & -7.85 & +65.14 \\
 & $L_{\mathcal G}$ & -9.30 & +51.85 & -40.35 & +14.71 & -3.60 & -54.87 & -2.24 & +64.11 & -11.31 & -10.83 & +18.02 & +7.11 & -56.03 & +9.11 & +49.25 \\

\bottomrule
\end{tabular}%
}
\vspace{1.15em}
\par\noindent\makebox[\textwidth][c]{\textbf{(b) $r=5$}}\par
\vspace{0.25em}
\resizebox{\textwidth}{!}{%
\begin{tabular}{
ll
rrr
@{\hspace{6pt}}
rrrrr
@{\hspace{6pt}}
rrrrrrr
}
\toprule
\textbf{Dataset}
&
\textbf{Quantity}
&
\multicolumn{3}{c}{$K=3$}
&
\multicolumn{5}{c}{$K=5$}
&
\multicolumn{7}{c}{$K=7$}
\\
\cmidrule(lr){3-5}
\cmidrule(lr){6-10}
\cmidrule(lr){11-17}
&
&
$C_1$ & $C_2$ & $C_3$
&
$C_1$ & $C_2$ & $C_3$ & $C_4$ & $C_5$
&
$C_1$ & $C_2$ & $C_3$ & $C_4$ & $C_5$ & $C_6$ & $C_7$
\\
\midrule

Book & $P_{\mathcal O}^{(5)}$ & 56.34 & 20.87 & 22.79 & 39.44 & 16.68 & 20.50 & 13.97 & 9.41 & 7.16 & 40.48 & 16.62 & 4.25 & 9.18 & 13.55 & 8.77 \\
 & $L_{\mathcal H}$ & +33.63 & -6.41 & -35.88 & +31.89 & -19.83 & +28.42 & -15.61 & -43.91 & -33.23 & +36.09 & +25.09 & -28.66 & -45.21 & -1.22 & -10.72 \\
 & $L_{\mathcal I}$ & +56.87 & -34.69 & -29.07 & +120.82 & -11.78 & -16.49 & -33.38 & -46.89 & -31.64 & +135.97 & -20.81 & -52.55 & -47.58 & -17.73 & +3.75 \\
 & $L_{\mathcal G}$ & +34.20 & -12.04 & -33.54 & +20.23 & -29.24 & +28.00 & +11.32 & -37.51 & -48.83 & +15.95 & +34.87 & -0.94 & -37.99 & +28.59 & -4.18 \\
\midrule

Clothing & $P_{\mathcal O}^{(5)}$ & 11.54 & 52.06 & 36.40 & 12.39 & 41.44 & 13.50 & 9.63 & 23.03 & 8.59 & 13.16 & 29.43 & 6.65 & 16.66 & 11.51 & 14.01 \\
 & $L_{\mathcal H}$ & -29.49 & +12.27 & -2.31 & -0.65 & +21.10 & -7.97 & -31.28 & -6.45 & -25.81 & +23.18 & +19.02 & -48.60 & +55.06 & -0.87 & -20.97 \\
 & $L_{\mathcal I}$ & -28.66 & +13.61 & -4.21 & -1.96 & +22.18 & -4.47 & -30.74 & -9.33 & -21.40 & -1.50 & +24.61 & -46.77 & +55.51 & -2.09 & -18.28 \\
 & $L_{\mathcal G}$ & -31.21 & +10.67 & +0.61 & +4.29 & +21.75 & -16.01 & -32.63 & -2.84 & -32.38 & +40.55 & +19.94 & -49.77 & +50.34 & +3.48 & -21.99 \\
\midrule

Toy & $P_{\mathcal O}^{(5)}$ & 40.67 & 39.40 & 19.94 & 30.61 & 24.32 & 11.97 & 16.51 & 16.58 & 14.99 & 7.76 & 24.06 & 15.71 & 9.61 & 13.67 & 14.20 \\
 & $L_{\mathcal H}$ & -11.37 & +35.84 & -20.61 & +29.24 & -13.47 & -40.00 & +5.28 & +31.93 & -28.44 & +10.80 & +29.13 & +16.57 & -39.86 & +15.10 & +17.51 \\
 & $L_{\mathcal I}$ & -10.64 & +45.44 & -27.25 & +38.33 & -13.45 & -44.68 & +8.56 & +28.37 & -31.14 & +24.27 & +39.85 & +17.81 & -44.05 & +15.58 & +14.09 \\
 & $L_{\mathcal G}$ & -8.81 & +37.06 & -25.21 & +27.61 & -10.79 & -40.64 & +11.78 & +20.09 & -26.96 & +29.13 & +19.04 & +21.48 & -41.99 & +36.85 & +3.11 \\

\bottomrule
\end{tabular}%
}
\vspace{1.15em}
\par\noindent\makebox[\textwidth][c]{\textbf{(c) $r=10$}}\par
\vspace{0.25em}
\resizebox{\textwidth}{!}{%
\begin{tabular}{
ll
rrr
@{\hspace{6pt}}
rrrrr
@{\hspace{6pt}}
rrrrrrr
}
\toprule
\textbf{Dataset}
&
\textbf{Quantity}
&
\multicolumn{3}{c}{$K=3$}
&
\multicolumn{5}{c}{$K=5$}
&
\multicolumn{7}{c}{$K=7$}
\\
\cmidrule(lr){3-5}
\cmidrule(lr){6-10}
\cmidrule(lr){11-17}
&
&
$C_1$ & $C_2$ & $C_3$
&
$C_1$ & $C_2$ & $C_3$ & $C_4$ & $C_5$
&
$C_1$ & $C_2$ & $C_3$ & $C_4$ & $C_5$ & $C_6$ & $C_7$
\\
\midrule

Book & $P_{\mathcal O}^{(10)}$ & 42.45 & 20.06 & 37.48 & 25.45 & 25.87 & 18.69 & 16.07 & 13.92 & 10.63 & 26.31 & 15.93 & 4.25 & 14.45 & 13.96 & 14.47 \\
 & $L_{\mathcal H}$ & +0.70 & -10.03 & +5.46 & -14.89 & +24.37 & +17.09 & -2.94 & -17.02 & -0.86 & -11.54 & +19.93 & -28.67 & -13.77 & +1.75 & +47.36 \\
 & $L_{\mathcal I}$ & +18.21 & -37.22 & +16.66 & +42.49 & +36.86 & -23.85 & -23.38 & -21.44 & +1.51 & +53.39 & -24.08 & -52.56 & -17.49 & -15.25 & +71.24 \\
 & $L_{\mathcal G}$ & +1.13 & -15.45 & +9.31 & -22.42 & +9.77 & +16.70 & +28.03 & -7.56 & -24.02 & -24.63 & +29.31 & -0.95 & -2.40 & +32.45 & +58.16 \\
\midrule

Clothing & $P_{\mathcal O}^{(10)}$ & 14.75 & 49.23 & 36.02 & 10.91 & 37.98 & 15.40 & 12.53 & 23.18 & 10.85 & 8.88 & 28.48 & 9.44 & 15.47 & 10.33 & 16.55 \\
 & $L_{\mathcal H}$ & -9.89 & +6.17 & -3.33 & -12.52 & +10.99 & +4.93 & -10.62 & -5.83 & -6.24 & -16.84 & +15.17 & -27.03 & +43.99 & -11.03 & -6.64 \\
 & $L_{\mathcal I}$ & -8.82 & +7.44 & -5.21 & -13.68 & +11.98 & +8.92 & -9.92 & -8.73 & -0.66 & -33.51 & +20.58 & -24.44 & +44.41 & -12.12 & -3.45 \\
 & $L_{\mathcal G}$ & -12.08 & +4.65 & -0.44 & -8.17 & +11.59 & -4.24 & -12.38 & -2.20 & -14.55 & -5.12 & +16.05 & -28.70 & +39.60 & -7.12 & -7.84 \\
\midrule

Toy & $P_{\mathcal O}^{(10)}$ & 41.23 & 34.67 & 24.10 & 28.56 & 25.97 & 15.80 & 17.22 & 12.45 & 15.39 & 9.35 & 21.85 & 16.04 & 12.10 & 15.10 & 10.17 \\
 & $L_{\mathcal H}$ & -10.15 & +19.53 & -4.02 & +20.56 & -7.60 & -20.82 & +9.82 & -0.93 & -26.54 & +33.48 & +17.26 & +18.98 & -24.24 & +27.10 & -15.78 \\
 & $L_{\mathcal I}$ & -9.41 & +27.99 & -12.04 & +29.04 & -7.58 & -27.00 & +13.24 & -3.61 & -29.31 & +49.71 & +27.00 & +20.25 & -29.52 & +27.63 & -18.23 \\
 & $L_{\mathcal G}$ & -7.55 & +20.61 & -9.59 & +19.04 & -4.74 & -21.67 & +16.60 & -9.82 & -25.01 & +55.56 & +8.10 & +24.00 & -26.93 & +51.12 & -26.10 \\

\bottomrule
\end{tabular}%
}

}

\caption{Model-output shares and group-level exposure shifts across grouping granularities and output cutoffs for Llama-3.2-1B under the Syntax representation. Panels (a), (b), and (c) report $r=1$, $r=5$, and $r=10$, respectively. All values are percentages; positive and negative shifts indicate amplification and suppression.}
\label{tab:supp_group_syntax_1b_all_cutoffs}
\end{table*}

\begin{table*}[p]
\centering
{\small
\renewcommand{\arraystretch}{1.10}
\setlength{\tabcolsep}{2.8pt}

\par\noindent\makebox[\textwidth][c]{\textbf{(a) $r=1$}}\par
\vspace{0.25em}
\resizebox{\textwidth}{!}{%
\begin{tabular}{
ll
rrr
@{\hspace{6pt}}
rrrrr
@{\hspace{6pt}}
rrrrrrr
}
\toprule
\textbf{Dataset}
&
\textbf{Quantity}
&
\multicolumn{3}{c}{$K=3$}
&
\multicolumn{5}{c}{$K=5$}
&
\multicolumn{7}{c}{$K=7$}
\\
\cmidrule(lr){3-5}
\cmidrule(lr){6-10}
\cmidrule(lr){11-17}
&
&
$C_1$ & $C_2$ & $C_3$
&
$C_1$ & $C_2$ & $C_3$ & $C_4$ & $C_5$
&
$C_1$ & $C_2$ & $C_3$ & $C_4$ & $C_5$ & $C_6$ & $C_7$
\\
\midrule

Book & $P_{\mathcal O}^{(1)}$ & 72.62 & 8.76 & 18.62 & 25.58 & 9.77 & 0.94 & 50.09 & 13.62 & 5.25 & 42.33 & 14.97 & 13.19 & 23.98 & 0.05 & 0.23 \\
 & $L_{\mathcal H}$ & +41.08 & -58.48 & -32.09 & +16.46 & -57.45 & -95.05 & +68.80 & +108.94 & +10.78 & +39.08 & +396.21 & -8.38 & +19.31 & -99.65 & -98.39 \\
 & $L_{\mathcal I}$ & +83.80 & -56.94 & -53.61 & +24.72 & -67.22 & -94.40 & +161.29 & -1.35 & -51.47 & +117.77 & +279.83 & -31.92 & +25.11 & -99.72 & -97.90 \\
 & $L_{\mathcal G}$ & +32.06 & -56.84 & -24.64 & +14.77 & -53.62 & -94.98 & +53.10 & +157.39 & +37.75 & +25.71 & +562.78 & +1.25 & +15.02 & -99.61 & -98.45 \\
\midrule

Clothing & $P_{\mathcal O}^{(1)}$ & 38.64 & 31.97 & 29.38 & 27.12 & 8.94 & 28.14 & 8.94 & 26.85 & 8.94 & 8.44 & 17.13 & 8.72 & 21.25 & 15.82 & 19.70 \\
 & $L_{\mathcal H}$ & +106.67 & -36.79 & -4.34 & -12.93 & +67.17 & -35.59 & +85.32 & +79.11 & +30.54 & +81.48 & -40.96 & +64.80 & -37.78 & +168.39 & +39.16 \\
 & $L_{\mathcal I}$ & +75.91 & -33.36 & -2.22 & -9.75 & +45.89 & -32.86 & +54.10 & +66.73 & +28.45 & +55.48 & -35.65 & +44.44 & -36.45 & +123.39 & +36.40 \\
 & $L_{\mathcal G}$ & +133.35 & -38.27 & -7.13 & -15.68 & +68.13 & -36.68 & +116.06 & +92.64 & +34.71 & +110.01 & -44.00 & +63.36 & -37.47 & +215.12 & +36.61 \\
\midrule

Toy & $P_{\mathcal O}^{(1)}$ & 33.90 & 19.75 & 46.35 & 18.56 & 15.71 & 25.40 & 21.13 & 19.19 & 19.04 & 18.10 & 4.21 & 17.70 & 16.38 & 13.29 & 11.28 \\
 & $L_{\mathcal H}$ & -44.77 & +121.03 & +56.10 & +51.54 & -41.29 & +83.71 & -45.16 & +122.68 & +131.11 & -44.47 & -25.04 & +35.49 & +65.42 & -47.95 & +123.18 \\
 & $L_{\mathcal I}$ & -43.77 & +118.49 & +51.09 & +32.50 & -35.64 & +77.58 & -45.29 & +122.06 & +126.38 & -43.70 & -6.87 & +40.92 & +44.63 & -46.64 & +83.93 \\
 & $L_{\mathcal G}$ & -44.93 & +133.82 & +54.52 & +29.14 & -39.10 & +94.85 & -45.59 & +141.44 & +148.06 & -46.50 & -21.24 & +41.44 & +44.12 & -44.07 & +104.81 \\

\bottomrule
\end{tabular}%
}
\vspace{1.15em}
\par\noindent\makebox[\textwidth][c]{\textbf{(b) $r=5$}}\par
\vspace{0.25em}
\resizebox{\textwidth}{!}{%
\begin{tabular}{
ll
rrr
@{\hspace{6pt}}
rrrrr
@{\hspace{6pt}}
rrrrrrr
}
\toprule
\textbf{Dataset}
&
\textbf{Quantity}
&
\multicolumn{3}{c}{$K=3$}
&
\multicolumn{5}{c}{$K=5$}
&
\multicolumn{7}{c}{$K=7$}
\\
\cmidrule(lr){3-5}
\cmidrule(lr){6-10}
\cmidrule(lr){11-17}
&
&
$C_1$ & $C_2$ & $C_3$
&
$C_1$ & $C_2$ & $C_3$ & $C_4$ & $C_5$
&
$C_1$ & $C_2$ & $C_3$ & $C_4$ & $C_5$ & $C_6$ & $C_7$
\\
\midrule

Book & $P_{\mathcal O}^{(5)}$ & 69.11 & 6.25 & 24.63 & 26.50 & 17.04 & 2.14 & 44.57 & 9.76 & 4.75 & 43.29 & 6.66 & 19.33 & 24.16 & 0.73 & 1.08 \\
 & $L_{\mathcal H}$ & +34.28 & -70.38 & -10.16 & +20.65 & -25.78 & -88.69 & +50.19 & +49.64 & +0.27 & +42.21 & +120.70 & +34.25 & +20.19 & -94.39 & -92.39 \\
 & $L_{\mathcal I}$ & +74.93 & -69.28 & -38.63 & +29.21 & -42.82 & -87.22 & +132.49 & -29.35 & -56.07 & +122.68 & +68.94 & -0.25 & +26.03 & -95.52 & -90.04 \\
 & $L_{\mathcal G}$ & +25.69 & -69.21 & -0.30 & +18.89 & -19.10 & -88.54 & +36.23 & +84.34 & +24.69 & +28.54 & +194.79 & +48.36 & +15.86 & -93.67 & -92.67 \\
\midrule

Clothing & $P_{\mathcal O}^{(5)}$ & 23.88 & 47.65 & 28.48 & 29.02 & 5.06 & 41.75 & 5.96 & 18.20 & 7.11 & 5.46 & 25.45 & 4.98 & 30.93 & 9.98 & 16.10 \\
 & $L_{\mathcal H}$ & +27.70 & -5.81 & -7.29 & -6.80 & -5.40 & -4.44 & +23.58 & +21.42 & +3.75 & +17.35 & -12.28 & -5.97 & -9.42 & +69.24 & +13.77 \\
 & $L_{\mathcal I}$ & +8.69 & -0.70 & -5.23 & -3.41 & -17.44 & -0.39 & +2.77 & +13.03 & +2.09 & +0.54 & -4.38 & -17.59 & -7.49 & +40.87 & +11.52 \\
 & $L_{\mathcal G}$ & +44.18 & -8.02 & -10.00 & -9.76 & -4.85 & -6.06 & +44.08 & +30.59 & +7.06 & +35.80 & -16.79 & -6.79 & -8.98 & +98.71 & +11.68 \\
\midrule

Toy & $P_{\mathcal O}^{(5)}$ & 45.12 & 12.10 & 42.78 & 16.35 & 22.51 & 22.50 & 26.81 & 11.82 & 11.64 & 22.41 & 6.88 & 18.25 & 14.07 & 18.38 & 8.38 \\
 & $L_{\mathcal H}$ & -26.49 & +35.39 & +44.10 & +33.53 & -15.91 & +62.72 & -30.43 & +37.22 & +41.23 & -31.26 & +22.55 & +39.65 & +42.06 & -28.01 & +65.90 \\
 & $L_{\mathcal I}$ & -25.16 & +33.84 & +39.46 & +16.75 & -7.82 & +57.29 & -30.59 & +36.84 & +38.34 & -30.30 & +52.27 & +45.25 & +24.20 & -26.19 & +36.72 \\
 & $L_{\mathcal G}$ & -26.71 & +43.23 & +42.63 & +13.79 & -12.77 & +72.59 & -30.96 & +48.78 & +51.59 & -33.77 & +28.77 & +45.78 & +23.77 & -22.64 & +52.24 \\

\bottomrule
\end{tabular}%
}
\vspace{1.15em}
\par\noindent\makebox[\textwidth][c]{\textbf{(c) $r=10$}}\par
\vspace{0.25em}
\resizebox{\textwidth}{!}{%
\begin{tabular}{
ll
rrr
@{\hspace{6pt}}
rrrrr
@{\hspace{6pt}}
rrrrrrr
}
\toprule
\textbf{Dataset}
&
\textbf{Quantity}
&
\multicolumn{3}{c}{$K=3$}
&
\multicolumn{5}{c}{$K=5$}
&
\multicolumn{7}{c}{$K=7$}
\\
\cmidrule(lr){3-5}
\cmidrule(lr){6-10}
\cmidrule(lr){11-17}
&
&
$C_1$ & $C_2$ & $C_3$
&
$C_1$ & $C_2$ & $C_3$ & $C_4$ & $C_5$
&
$C_1$ & $C_2$ & $C_3$ & $C_4$ & $C_5$ & $C_6$ & $C_7$
\\
\midrule

Book & $P_{\mathcal O}^{(10)}$ & 47.96 & 24.59 & 27.45 & 21.53 & 21.95 & 22.01 & 27.43 & 7.08 & 4.08 & 26.72 & 4.36 & 18.03 & 20.36 & 9.03 & 17.41 \\
 & $L_{\mathcal H}$ & -6.83 & +16.50 & +0.12 & -1.98 & -4.36 & +16.54 & -7.57 & +8.55 & -13.84 & -12.22 & +44.68 & +25.26 & +1.29 & -31.10 & +22.56 \\
 & $L_{\mathcal I}$ & +21.38 & +20.82 & -31.60 & +4.97 & -26.33 & +31.72 & +43.07 & -48.75 & -62.26 & +37.45 & +10.75 & -6.93 & +6.21 & -44.95 & +60.31 \\
 & $L_{\mathcal G}$ & -12.78 & +21.10 & +11.11 & -3.41 & +4.25 & +18.09 & -16.16 & +33.72 & +7.13 & -20.66 & +93.25 & +38.42 & -2.36 & -22.27 & +17.97 \\
\midrule

Clothing & $P_{\mathcal O}^{(10)}$ & 16.98 & 55.59 & 27.43 & 28.82 & 3.20 & 49.35 & 4.62 & 14.01 & 5.49 & 4.15 & 28.64 & 3.14 & 37.67 & 7.30 & 13.61 \\
 & $L_{\mathcal H}$ & -9.17 & +9.89 & -10.70 & -7.44 & -40.16 & +12.97 & -4.38 & -6.58 & -19.95 & -10.70 & -1.26 & -40.61 & +10.32 & +23.88 & -3.88 \\
 & $L_{\mathcal I}$ & -22.69 & +15.85 & -8.72 & -4.07 & -47.78 & +17.75 & -20.49 & -13.04 & -21.23 & -23.49 & +7.62 & -47.95 & +12.68 & +3.12 & -5.79 \\
 & $L_{\mathcal G}$ & +2.55 & +7.32 & -13.31 & -10.37 & -39.82 & +11.05 & +11.48 & +0.47 & -17.39 & +3.34 & -6.34 & -41.13 & +10.86 & +45.45 & -5.65 \\
\midrule

Toy & $P_{\mathcal O}^{(10)}$ & 52.28 & 8.17 & 39.55 & 14.04 & 25.97 & 20.92 & 31.07 & 8.00 & 7.89 & 26.53 & 7.74 & 19.06 & 11.98 & 20.96 & 5.85 \\
 & $L_{\mathcal H}$ & -14.81 & -8.62 & +33.21 & +14.63 & -2.98 & +51.30 & -19.38 & -7.19 & -4.20 & -18.62 & +37.88 & +45.89 & +20.95 & -17.92 & +15.76 \\
 & $L_{\mathcal I}$ & -13.27 & -9.67 & +28.93 & +0.23 & +6.36 & +46.26 & -19.57 & -7.45 & -6.16 & -17.49 & +71.31 & +51.74 & +5.75 & -15.85 & -4.60 \\
 & $L_{\mathcal G}$ & -15.07 & -3.33 & +31.86 & -2.32 & +0.65 & +60.48 & -20.00 & +0.63 & +2.82 & -21.60 & +44.88 & +52.29 & +5.37 & -11.80 & +6.23 \\

\bottomrule
\end{tabular}%
}

}

\caption{Model-output shares and group-level exposure shifts across grouping granularities and output cutoffs for Llama-3.2-1B under the StyleDistance representation. Panels (a), (b), and (c) report $r=1$, $r=5$, and $r=10$, respectively. All values are percentages; positive and negative shifts indicate amplification and suppression.}
\label{tab:supp_group_styledistance_1b_all_cutoffs}
\end{table*}

\begin{table*}[p]
\centering
{\small
\renewcommand{\arraystretch}{1.10}
\setlength{\tabcolsep}{2.8pt}

\par\noindent\makebox[\textwidth][c]{\textbf{(a) $r=1$}}\par
\vspace{0.25em}
\resizebox{\textwidth}{!}{%
\begin{tabular}{
ll
rrr
@{\hspace{6pt}}
rrrrr
@{\hspace{6pt}}
rrrrrrr
}
\toprule
\textbf{Dataset}
&
\textbf{Quantity}
&
\multicolumn{3}{c}{$K=3$}
&
\multicolumn{5}{c}{$K=5$}
&
\multicolumn{7}{c}{$K=7$}
\\
\cmidrule(lr){3-5}
\cmidrule(lr){6-10}
\cmidrule(lr){11-17}
&
&
$C_1$ & $C_2$ & $C_3$
&
$C_1$ & $C_2$ & $C_3$ & $C_4$ & $C_5$
&
$C_1$ & $C_2$ & $C_3$ & $C_4$ & $C_5$ & $C_6$ & $C_7$
\\
\midrule

Book & $P_{\mathcal O}^{(1)}$ & 49.28 & 32.08 & 18.64 & 2.37 & 25.23 & 28.82 & 9.42 & 34.15 & 1.03 & 7.67 & 22.86 & 6.18 & 19.74 & 33.17 & 9.35 \\
 & $L_{\mathcal H}$ & +20.45 & +57.74 & -51.90 & -73.62 & +74.30 & -0.44 & -60.39 & +43.53 & -84.33 & -9.84 & -4.36 & -67.21 & +142.31 & +43.36 & -14.17 \\
 & $L_{\mathcal I}$ & +40.81 & +25.21 & -52.67 & -78.34 & +22.18 & +4.62 & -63.58 & +128.05 & -86.60 & -10.78 & -2.81 & -70.36 & +57.26 & +143.54 & -29.11 \\
 & $L_{\mathcal G}$ & +20.81 & +93.13 & -56.24 & -74.00 & +135.82 & +11.77 & -66.15 & +28.61 & -84.80 & -13.62 & +1.62 & -73.14 & +174.60 & +38.34 & +21.66 \\
\midrule

Clothing & $P_{\mathcal O}^{(1)}$ & 23.52 & 48.05 & 28.42 & 13.85 & 13.28 & 40.37 & 6.69 & 25.80 & 8.77 & 32.15 & 22.66 & 5.56 & 6.63 & 15.38 & 8.85 \\
 & $L_{\mathcal H}$ & -10.00 & -11.85 & +46.90 & +2.81 & -17.90 & -10.77 & -22.65 & +56.84 & -21.89 & -17.33 & +52.81 & -29.02 & -20.41 & +39.41 & +12.67 \\
 & $L_{\mathcal I}$ & -7.80 & -10.61 & +37.14 & +6.32 & -16.74 & -9.45 & -23.67 & +46.05 & -20.87 & -15.85 & +42.02 & -28.95 & -18.96 & +37.81 & +16.71 \\
 & $L_{\mathcal G}$ & -9.18 & -12.91 & +50.22 & -1.09 & -19.69 & -11.92 & -12.86 & +61.86 & -26.81 & -19.58 & +56.47 & -17.94 & -20.86 & +45.10 & +13.45 \\
\midrule

Toy & $P_{\mathcal O}^{(1)}$ & 46.85 & 30.15 & 23.00 & 19.99 & 36.73 & 9.87 & 13.91 & 19.51 & 11.71 & 16.47 & 9.66 & 7.67 & 31.11 & 14.35 & 9.03 \\
 & $L_{\mathcal H}$ & -12.55 & +3.20 & +33.60 & -0.54 & -19.38 & -6.42 & +65.38 & +26.74 & +51.28 & +20.11 & +37.41 & +12.29 & -25.66 & +11.88 & -9.81 \\
 & $L_{\mathcal I}$ & -7.36 & -2.40 & +24.08 & -4.23 & -16.91 & -12.76 & +95.66 & +18.16 & +81.67 & +8.11 & +44.12 & +7.21 & -23.58 & +10.73 & -16.33 \\
 & $L_{\mathcal G}$ & -11.13 & +3.46 & +26.76 & +4.38 & -18.37 & -16.71 & +75.04 & +21.44 & +58.60 & +19.43 & +38.22 & +10.06 & -25.24 & +19.45 & -19.69 \\

\bottomrule
\end{tabular}%
}
\vspace{1.15em}
\par\noindent\makebox[\textwidth][c]{\textbf{(b) $r=5$}}\par
\vspace{0.25em}
\resizebox{\textwidth}{!}{%
\begin{tabular}{
ll
rrr
@{\hspace{6pt}}
rrrrr
@{\hspace{6pt}}
rrrrrrr
}
\toprule
\textbf{Dataset}
&
\textbf{Quantity}
&
\multicolumn{3}{c}{$K=3$}
&
\multicolumn{5}{c}{$K=5$}
&
\multicolumn{7}{c}{$K=7$}
\\
\cmidrule(lr){3-5}
\cmidrule(lr){6-10}
\cmidrule(lr){11-17}
&
&
$C_1$ & $C_2$ & $C_3$
&
$C_1$ & $C_2$ & $C_3$ & $C_4$ & $C_5$
&
$C_1$ & $C_2$ & $C_3$ & $C_4$ & $C_5$ & $C_6$ & $C_7$
\\
\midrule

Book & $P_{\mathcal O}^{(5)}$ & 47.98 & 28.67 & 23.35 & 4.45 & 20.73 & 28.85 & 12.57 & 33.40 & 2.91 & 7.33 & 20.90 & 8.66 & 11.84 & 34.93 & 13.44 \\
 & $L_{\mathcal H}$ & +17.27 & +40.98 & -39.74 & -50.53 & +43.19 & -0.31 & -47.16 & +40.35 & -55.63 & -13.85 & -12.58 & -54.09 & +45.36 & +50.96 & +23.33 \\
 & $L_{\mathcal I}$ & +37.09 & +11.91 & -40.71 & -59.39 & +0.37 & +4.76 & -51.42 & +123.00 & -62.06 & -14.75 & -11.15 & -58.49 & -5.66 & +156.45 & +1.86 \\
 & $L_{\mathcal G}$ & +17.62 & +72.61 & -45.19 & -51.24 & +93.72 & +11.91 & -54.84 & +25.76 & -56.95 & -17.47 & -7.10 & -62.39 & +64.73 & +45.68 & +74.81 \\
\midrule

Clothing & $P_{\mathcal O}^{(5)}$ & 21.05 & 51.57 & 27.38 & 11.52 & 13.50 & 42.94 & 7.80 & 24.24 & 8.26 & 35.37 & 21.55 & 6.64 & 7.26 & 12.81 & 8.11 \\
 & $L_{\mathcal H}$ & -19.48 & -5.40 & +41.54 & -14.47 & -16.56 & -5.10 & -9.87 & +47.36 & -26.46 & -9.04 & +45.33 & -15.28 & -12.88 & +16.16 & +3.26 \\
 & $L_{\mathcal I}$ & -17.52 & -4.07 & +32.13 & -11.55 & -15.37 & -3.70 & -11.07 & +37.23 & -25.51 & -7.42 & +35.06 & -15.20 & -11.30 & +14.82 & +6.96 \\
 & $L_{\mathcal G}$ & -18.74 & -6.54 & +44.74 & -17.71 & -18.37 & -6.33 & +1.52 & +52.09 & -31.09 & -11.52 & +48.81 & -2.06 & -13.38 & +20.89 & +3.98 \\
\midrule

Toy & $P_{\mathcal O}^{(5)}$ & 51.06 & 28.23 & 20.71 & 19.37 & 39.59 & 9.35 & 13.78 & 17.92 & 11.51 & 14.65 & 10.39 & 8.34 & 33.20 & 13.52 & 8.38 \\
 & $L_{\mathcal H}$ & -4.69 & -3.37 & +20.30 & -3.64 & -13.10 & -11.34 & +63.77 & +16.46 & +48.65 & +6.88 & +47.86 & +22.15 & -20.67 & +5.41 & -16.27 \\
 & $L_{\mathcal I}$ & +0.96 & -8.61 & +11.72 & -7.22 & -10.44 & -17.35 & +93.76 & +8.58 & +78.51 & -3.80 & +55.07 & +16.62 & -18.45 & +4.32 & -22.32 \\
 & $L_{\mathcal G}$ & -3.14 & -3.13 & +14.14 & +1.13 & -12.02 & -21.10 & +73.34 & +11.59 & +55.84 & +6.27 & +48.72 & +19.73 & -20.22 & +12.54 & -25.44 \\

\bottomrule
\end{tabular}%
}
\vspace{1.15em}
\par\noindent\makebox[\textwidth][c]{\textbf{(c) $r=10$}}\par
\vspace{0.25em}
\resizebox{\textwidth}{!}{%
\begin{tabular}{
ll
rrr
@{\hspace{6pt}}
rrrrr
@{\hspace{6pt}}
rrrrrrr
}
\toprule
\textbf{Dataset}
&
\textbf{Quantity}
&
\multicolumn{3}{c}{$K=3$}
&
\multicolumn{5}{c}{$K=5$}
&
\multicolumn{7}{c}{$K=7$}
\\
\cmidrule(lr){3-5}
\cmidrule(lr){6-10}
\cmidrule(lr){11-17}
&
&
$C_1$ & $C_2$ & $C_3$
&
$C_1$ & $C_2$ & $C_3$ & $C_4$ & $C_5$
&
$C_1$ & $C_2$ & $C_3$ & $C_4$ & $C_5$ & $C_6$ & $C_7$
\\
\midrule

Book & $P_{\mathcal O}^{(10)}$ & 42.19 & 22.49 & 35.32 & 9.42 & 17.05 & 29.70 & 20.65 & 23.17 & 6.23 & 8.38 & 22.68 & 15.97 & 9.15 & 25.13 & 12.48 \\
 & $L_{\mathcal H}$ & +3.13 & +10.59 & -8.86 & +4.77 & +17.77 & +2.63 & -13.19 & -2.62 & -4.97 & -1.40 & -5.14 & -15.34 & +12.28 & +8.58 & +14.48 \\
 & $L_{\mathcal I}$ & +20.56 & -12.22 & -10.32 & -13.99 & -17.45 & +7.85 & -20.18 & +54.73 & -18.73 & -2.43 & -3.60 & -23.46 & -27.13 & +84.47 & -5.45 \\
 & $L_{\mathcal G}$ & +3.43 & +35.40 & -17.09 & +3.26 & +59.33 & +15.21 & -25.81 & -12.74 & -7.80 & -5.54 & +0.80 & -30.65 & +27.25 & +4.79 & +62.27 \\
\midrule

Clothing & $P_{\mathcal O}^{(10)}$ & 20.57 & 52.93 & 26.50 & 10.68 & 13.29 & 44.72 & 8.02 & 23.29 & 8.30 & 38.26 & 21.26 & 7.13 & 7.33 & 10.96 & 6.76 \\
 & $L_{\mathcal H}$ & -21.31 & -2.91 & +36.98 & -20.71 & -17.88 & -1.16 & -7.35 & +41.59 & -26.08 & -1.63 & +43.40 & -8.99 & -12.01 & -0.67 & -13.96 \\
 & $L_{\mathcal I}$ & -19.39 & -1.54 & +27.88 & -18.01 & -16.71 & +0.31 & -8.58 & +31.85 & -25.11 & +0.13 & +33.27 & -8.91 & -10.41 & -1.81 & -10.87 \\
 & $L_{\mathcal G}$ & -20.59 & -4.08 & +40.08 & -23.72 & -19.66 & -2.43 & +4.37 & +46.13 & -30.73 & -4.30 & +46.83 & +5.21 & -12.51 & +3.38 & -13.36 \\
\midrule

Toy & $P_{\mathcal O}^{(10)}$ & 53.62 & 27.90 & 18.48 & 18.80 & 42.33 & 9.30 & 13.50 & 16.06 & 10.55 & 13.14 & 9.81 & 9.09 & 36.72 & 12.40 & 8.29 \\
 & $L_{\mathcal H}$ & +0.10 & -4.50 & +7.33 & -6.43 & -7.08 & -11.83 & +60.53 & +4.38 & +36.24 & -4.15 & +39.60 & +33.12 & -12.25 & -3.36 & -17.23 \\
 & $L_{\mathcal I}$ & +6.03 & -9.68 & -0.32 & -9.90 & -4.23 & -17.81 & +89.91 & -2.69 & +63.61 & -13.72 & +46.42 & +27.09 & -9.80 & -4.36 & -23.22 \\
 & $L_{\mathcal G}$ & +1.72 & -4.26 & +1.84 & -1.80 & -5.92 & -21.53 & +69.90 & +0.01 & +42.84 & -4.69 & +40.42 & +30.48 & -11.75 & +3.18 & -26.30 \\

\bottomrule
\end{tabular}%
}

}

\caption{Model-output shares and group-level exposure shifts across grouping granularities and output cutoffs for Llama-3.2-3B under the POS representation. Panels (a), (b), and (c) report $r=1$, $r=5$, and $r=10$, respectively. All values are percentages; positive and negative shifts indicate amplification and suppression.}
\label{tab:supp_group_pos_3b_all_cutoffs}
\end{table*}

\begin{table*}[p]
\centering
{\small
\renewcommand{\arraystretch}{1.10}
\setlength{\tabcolsep}{2.8pt}

\par\noindent\makebox[\textwidth][c]{\textbf{(a) $r=1$}}\par
\vspace{0.25em}
\resizebox{\textwidth}{!}{%
\begin{tabular}{
ll
rrr
@{\hspace{6pt}}
rrrrr
@{\hspace{6pt}}
rrrrrrr
}
\toprule
\textbf{Dataset}
&
\textbf{Quantity}
&
\multicolumn{3}{c}{$K=3$}
&
\multicolumn{5}{c}{$K=5$}
&
\multicolumn{7}{c}{$K=7$}
\\
\cmidrule(lr){3-5}
\cmidrule(lr){6-10}
\cmidrule(lr){11-17}
&
&
$C_1$ & $C_2$ & $C_3$
&
$C_1$ & $C_2$ & $C_3$ & $C_4$ & $C_5$
&
$C_1$ & $C_2$ & $C_3$ & $C_4$ & $C_5$ & $C_6$ & $C_7$
\\
\midrule

Book & $P_{\mathcal O}^{(1)}$ & 57.84 & 24.85 & 17.32 & 46.66 & 12.98 & 24.00 & 8.83 & 7.53 & 5.59 & 47.66 & 18.69 & 3.51 & 7.28 & 11.48 & 5.80 \\
 & $L_{\mathcal H}$ & +37.19 & +11.42 & -51.28 & +56.01 & -37.59 & +50.35 & -46.66 & -55.12 & -47.85 & +60.25 & +40.67 & -41.01 & -56.57 & -16.36 & -40.99 \\
 & $L_{\mathcal I}$ & +61.05 & -22.25 & -46.10 & +161.21 & -31.32 & -2.22 & -57.89 & -57.51 & -46.60 & +177.86 & -10.95 & -60.76 & -58.45 & -30.34 & -31.42 \\
 & $L_{\mathcal G}$ & +37.77 & +4.71 & -49.50 & +42.21 & -44.92 & +49.86 & -29.64 & -50.00 & -60.03 & +36.54 & +51.67 & -18.08 & -50.85 & +8.87 & -36.66 \\
\midrule

Clothing & $P_{\mathcal O}^{(1)}$ & 8.30 & 53.09 & 38.60 & 17.50 & 38.56 & 13.34 & 6.93 & 23.66 & 7.26 & 18.18 & 24.77 & 5.42 & 15.10 & 16.02 & 13.24 \\
 & $L_{\mathcal H}$ & -49.27 & +14.50 & +3.60 & +40.30 & +12.67 & -9.06 & -50.54 & -3.86 & -37.31 & +70.25 & +0.18 & -58.09 & +40.54 & +38.05 & -25.30 \\
 & $L_{\mathcal I}$ & -48.67 & +15.87 & +1.58 & +38.45 & +13.68 & -5.60 & -50.15 & -6.82 & -33.58 & +36.13 & +4.89 & -56.60 & +40.95 & +36.35 & -22.75 \\
 & $L_{\mathcal G}$ & -50.51 & +12.87 & +6.69 & +47.28 & +13.28 & -17.01 & -51.51 & -0.15 & -42.86 & +94.25 & +0.95 & -59.05 & +36.26 & +44.11 & -26.26 \\
\midrule

Toy & $P_{\mathcal O}^{(1)}$ & 41.29 & 39.24 & 19.46 & 25.52 & 21.98 & 11.71 & 13.66 & 27.13 & 14.10 & 7.35 & 20.32 & 12.86 & 9.34 & 12.09 & 23.93 \\
 & $L_{\mathcal H}$ & -10.00 & +35.30 & -22.49 & +7.73 & -21.80 & -41.31 & -12.89 & +115.85 & -32.70 & +5.03 & +9.06 & -4.55 & -41.51 & +1.76 & +98.07 \\
 & $L_{\mathcal I}$ & -9.26 & +44.87 & -28.97 & +15.31 & -21.79 & -45.89 & -10.17 & +110.02 & -35.24 & +17.80 & +18.12 & -3.54 & -45.58 & +2.19 & +92.29 \\
 & $L_{\mathcal G}$ & -7.41 & +36.52 & -26.99 & +6.38 & -19.39 & -41.94 & -7.51 & +96.48 & -31.31 & +22.41 & +0.54 & -0.53 & -43.58 & +20.99 & +73.79 \\

\bottomrule
\end{tabular}%
}
\vspace{1.15em}
\par\noindent\makebox[\textwidth][c]{\textbf{(b) $r=5$}}\par
\vspace{0.25em}
\resizebox{\textwidth}{!}{%
\begin{tabular}{
ll
rrr
@{\hspace{6pt}}
rrrrr
@{\hspace{6pt}}
rrrrrrr
}
\toprule
\textbf{Dataset}
&
\textbf{Quantity}
&
\multicolumn{3}{c}{$K=3$}
&
\multicolumn{5}{c}{$K=5$}
&
\multicolumn{7}{c}{$K=7$}
\\
\cmidrule(lr){3-5}
\cmidrule(lr){6-10}
\cmidrule(lr){11-17}
&
&
$C_1$ & $C_2$ & $C_3$
&
$C_1$ & $C_2$ & $C_3$ & $C_4$ & $C_5$
&
$C_1$ & $C_2$ & $C_3$ & $C_4$ & $C_5$ & $C_6$ & $C_7$
\\
\midrule

Book & $P_{\mathcal O}^{(5)}$ & 53.11 & 22.28 & 24.62 & 43.39 & 15.36 & 18.90 & 12.59 & 9.76 & 8.19 & 43.00 & 15.06 & 4.88 & 9.51 & 12.07 & 7.29 \\
 & $L_{\mathcal H}$ & +25.96 & -0.10 & -30.74 & +45.09 & -26.15 & +18.39 & -23.93 & -41.84 & -23.57 & +44.58 & +13.35 & -18.01 & -43.25 & -12.06 & -25.78 \\
 & $L_{\mathcal I}$ & +47.87 & -30.29 & -23.38 & +142.91 & -18.73 & -23.01 & -39.95 & -44.94 & -21.74 & +150.70 & -28.25 & -45.47 & -45.70 & -26.75 & -13.75 \\
 & $L_{\mathcal G}$ & +26.50 & -6.12 & -28.21 & +32.25 & -34.82 & +18.00 & +0.35 & -35.20 & -41.42 & +23.19 & +22.21 & +13.85 & -35.77 & +14.48 & -20.34 \\
\midrule

Clothing & $P_{\mathcal O}^{(5)}$ & 12.57 & 51.40 & 36.04 & 14.29 & 37.93 & 13.94 & 10.83 & 23.01 & 8.73 & 11.52 & 25.79 & 8.32 & 16.64 & 13.67 & 15.33 \\
 & $L_{\mathcal H}$ & -23.25 & +10.85 & -3.28 & +14.61 & +10.83 & -4.98 & -22.75 & -6.53 & -24.59 & +7.91 & +4.31 & -35.73 & +54.92 & +17.73 & -13.54 \\
 & $L_{\mathcal I}$ & -22.34 & +12.17 & -5.16 & +13.10 & +11.82 & -1.37 & -22.14 & -9.41 & -20.10 & -13.71 & +9.21 & -33.44 & +55.38 & +16.28 & -10.58 \\
 & $L_{\mathcal G}$ & -25.12 & +9.27 & -0.40 & +20.31 & +11.42 & -13.29 & -24.27 & -2.93 & -31.27 & +23.13 & +5.11 & -37.20 & +50.20 & +22.90 & -14.65 \\
\midrule

Toy & $P_{\mathcal O}^{(5)}$ & 41.56 & 37.64 & 20.80 & 27.86 & 23.77 & 14.10 & 15.57 & 18.70 & 14.06 & 9.39 & 21.39 & 14.36 & 11.69 & 13.27 & 15.83 \\
 & $L_{\mathcal H}$ & -9.42 & +29.76 & -17.16 & +17.62 & -15.43 & -29.34 & -0.69 & +48.74 & -32.89 & +34.18 & +14.77 & +6.55 & -26.82 & +11.74 & +31.05 \\
 & $L_{\mathcal I}$ & -8.67 & +38.94 & -24.09 & +25.90 & -15.42 & -34.85 & +2.40 & +44.72 & -35.42 & +50.49 & +24.30 & +7.69 & -31.91 & +12.21 & +27.23 \\
 & $L_{\mathcal G}$ & -6.81 & +30.93 & -21.97 & +16.15 & -12.82 & -30.09 & +5.44 & +35.40 & -31.50 & +56.38 & +5.81 & +11.04 & -29.41 & +32.86 & +14.99 \\

\bottomrule
\end{tabular}%
}
\vspace{1.15em}
\par\noindent\makebox[\textwidth][c]{\textbf{(c) $r=10$}}\par
\vspace{0.25em}
\resizebox{\textwidth}{!}{%
\begin{tabular}{
ll
rrr
@{\hspace{6pt}}
rrrrr
@{\hspace{6pt}}
rrrrrrr
}
\toprule
\textbf{Dataset}
&
\textbf{Quantity}
&
\multicolumn{3}{c}{$K=3$}
&
\multicolumn{5}{c}{$K=5$}
&
\multicolumn{7}{c}{$K=7$}
\\
\cmidrule(lr){3-5}
\cmidrule(lr){6-10}
\cmidrule(lr){11-17}
&
&
$C_1$ & $C_2$ & $C_3$
&
$C_1$ & $C_2$ & $C_3$ & $C_4$ & $C_5$
&
$C_1$ & $C_2$ & $C_3$ & $C_4$ & $C_5$ & $C_6$ & $C_7$
\\
\midrule

Book & $P_{\mathcal O}^{(10)}$ & 44.00 & 21.44 & 34.56 & 28.84 & 22.42 & 17.29 & 17.55 & 13.90 & 10.89 & 28.82 & 14.09 & 6.23 & 14.59 & 14.49 & 10.89 \\
 & $L_{\mathcal H}$ & +4.37 & -3.86 & -2.76 & -3.56 & +7.76 & +8.33 & +6.05 & -17.17 & +1.57 & -3.09 & +6.06 & +4.67 & -12.96 & +5.61 & +10.91 \\
 & $L_{\mathcal I}$ & +22.52 & -32.91 & +7.56 & +61.47 & +18.59 & -29.55 & -16.28 & -21.58 & +3.99 & +68.04 & -32.86 & -30.39 & -16.72 & -12.04 & +28.88 \\
 & $L_{\mathcal G}$ & +4.81 & -9.64 & +0.78 & -12.09 & -4.89 & +7.97 & +39.88 & -7.72 & -22.16 & -17.43 & +14.34 & +45.34 & -1.48 & +37.48 & +19.04 \\
\midrule

Clothing & $P_{\mathcal O}^{(10)}$ & 16.10 & 47.81 & 36.09 & 12.28 & 35.05 & 15.70 & 14.09 & 22.88 & 10.97 & 8.15 & 24.80 & 11.29 & 15.77 & 11.84 & 17.18 \\
 & $L_{\mathcal H}$ & -1.66 & +3.10 & -3.13 & -1.54 & +2.41 & +7.02 & +0.49 & -7.04 & -5.24 & -23.71 & +0.28 & -12.72 & +46.82 & +1.99 & -3.08 \\
 & $L_{\mathcal I}$ & -0.50 & +4.34 & -5.02 & -2.84 & +3.32 & +11.09 & +1.28 & -9.90 & +0.40 & -38.99 & +4.99 & -9.62 & +47.25 & +0.74 & +0.23 \\
 & $L_{\mathcal G}$ & -4.05 & +1.63 & -0.24 & +3.35 & +2.96 & -2.33 & -1.49 & -3.45 & -13.64 & -12.95 & +1.05 & -14.72 & +42.35 & +6.47 & -4.33 \\
\midrule

Toy & $P_{\mathcal O}^{(10)}$ & 41.09 & 35.17 & 23.74 & 28.01 & 24.64 & 17.22 & 16.20 & 13.93 & 14.34 & 11.19 & 20.18 & 14.52 & 13.72 & 14.39 & 11.66 \\
 & $L_{\mathcal H}$ & -10.44 & +21.25 & -5.46 & +18.26 & -12.33 & -13.70 & +3.28 & +10.81 & -31.55 & +59.89 & +8.31 & +7.70 & -14.13 & +21.09 & -3.46 \\
 & $L_{\mathcal I}$ & -9.70 & +29.82 & -13.36 & +26.58 & -12.31 & -20.43 & +6.50 & +7.82 & -34.13 & +79.32 & +17.30 & +8.85 & -20.11 & +21.60 & -6.27 \\
 & $L_{\mathcal G}$ & -7.86 & +22.34 & -10.94 & +16.77 & -9.62 & -14.62 & +9.66 & +0.87 & -30.13 & +86.34 & -0.15 & +12.24 & -17.17 & +43.98 & -15.29 \\

\bottomrule
\end{tabular}%
}

}

\caption{Model-output shares and group-level exposure shifts across grouping granularities and output cutoffs for Llama-3.2-3B under the Syntax representation. Panels (a), (b), and (c) report $r=1$, $r=5$, and $r=10$, respectively. All values are percentages; positive and negative shifts indicate amplification and suppression.}
\label{tab:supp_group_syntax_3b_all_cutoffs}
\end{table*}

\begin{table*}[p]
\centering
{\small
\renewcommand{\arraystretch}{1.10}
\setlength{\tabcolsep}{2.8pt}

\par\noindent\makebox[\textwidth][c]{\textbf{(a) $r=1$}}\par
\vspace{0.25em}
\resizebox{\textwidth}{!}{%
\begin{tabular}{
ll
rrr
@{\hspace{6pt}}
rrrrr
@{\hspace{6pt}}
rrrrrrr
}
\toprule
\textbf{Dataset}
&
\textbf{Quantity}
&
\multicolumn{3}{c}{$K=3$}
&
\multicolumn{5}{c}{$K=5$}
&
\multicolumn{7}{c}{$K=7$}
\\
\cmidrule(lr){3-5}
\cmidrule(lr){6-10}
\cmidrule(lr){11-17}
&
&
$C_1$ & $C_2$ & $C_3$
&
$C_1$ & $C_2$ & $C_3$ & $C_4$ & $C_5$
&
$C_1$ & $C_2$ & $C_3$ & $C_4$ & $C_5$ & $C_6$ & $C_7$
\\
\midrule

Book & $P_{\mathcal O}^{(1)}$ & 79.26 & 4.79 & 15.95 & 25.28 & 8.12 & 1.71 & 55.08 & 9.81 & 5.59 & 51.95 & 7.39 & 9.58 & 24.32 & 0.21 & 0.96 \\
 & $L_{\mathcal H}$ & +53.99 & -77.30 & -41.84 & +15.09 & -64.61 & -90.94 & +85.60 & +50.46 & +17.98 & +70.68 & +145.02 & -33.44 & +20.99 & -98.43 & -93.26 \\
 & $L_{\mathcal I}$ & +100.62 & -76.46 & -60.27 & +23.25 & -72.74 & -89.76 & +187.29 & -28.96 & -48.31 & +167.25 & +87.56 & -50.54 & +26.87 & -98.75 & -91.18 \\
 & $L_{\mathcal G}$ & +44.15 & -76.40 & -35.46 & +13.41 & -61.43 & -90.82 & +68.34 & +85.34 & +46.71 & +54.27 & +227.27 & -26.44 & +16.63 & -98.23 & -93.51 \\
\midrule

Clothing & $P_{\mathcal O}^{(1)}$ & 34.53 & 33.90 & 31.57 & 26.71 & 7.87 & 29.79 & 8.18 & 27.45 & 9.00 & 7.99 & 19.86 & 7.87 & 20.61 & 13.89 & 20.77 \\
 & $L_{\mathcal H}$ & +84.67 & -32.98 & +2.77 & -14.24 & +47.13 & -31.80 & +69.38 & +83.10 & +31.38 & +71.83 & -31.52 & +48.72 & -39.64 & +135.62 & +46.74 \\
 & $L_{\mathcal I}$ & +57.19 & -29.34 & +5.04 & -11.12 & +28.40 & -28.91 & +40.84 & +70.45 & +29.28 & +47.22 & -25.36 & +30.34 & -38.35 & +96.12 & +43.83 \\
 & $L_{\mathcal G}$ & +108.51 & -34.55 & -0.23 & -16.96 & +47.98 & -32.96 & +97.47 & +96.93 & +35.58 & +98.84 & -35.05 & +47.42 & -39.35 & +176.65 & +44.04 \\
\midrule

Toy & $P_{\mathcal O}^{(1)}$ & 38.09 & 19.44 & 42.47 & 15.32 & 19.17 & 23.47 & 23.19 & 18.86 & 18.77 & 19.00 & 5.61 & 18.21 & 12.34 & 15.78 & 10.29 \\
 & $L_{\mathcal H}$ & -37.94 & +117.56 & +43.03 & +25.05 & -28.38 & +69.70 & -39.82 & +118.83 & +127.84 & -41.70 & +0.07 & +39.35 & +24.59 & -38.21 & +103.56 \\
 & $L_{\mathcal I}$ & -36.82 & +115.06 & +38.44 & +9.34 & -21.49 & +64.03 & -39.96 & +118.22 & +123.18 & -40.89 & +24.33 & +44.94 & +8.93 & -36.65 & +67.76 \\
 & $L_{\mathcal G}$ & -38.12 & +130.15 & +41.58 & +6.56 & -25.70 & +79.99 & -40.28 & +137.26 & +144.55 & -43.84 & +5.15 & +45.47 & +8.55 & -33.60 & +86.80 \\

\bottomrule
\end{tabular}%
}
\vspace{1.15em}
\par\noindent\makebox[\textwidth][c]{\textbf{(b) $r=5$}}\par
\vspace{0.25em}
\resizebox{\textwidth}{!}{%
\begin{tabular}{
ll
rrr
@{\hspace{6pt}}
rrrrr
@{\hspace{6pt}}
rrrrrrr
}
\toprule
\textbf{Dataset}
&
\textbf{Quantity}
&
\multicolumn{3}{c}{$K=3$}
&
\multicolumn{5}{c}{$K=5$}
&
\multicolumn{7}{c}{$K=7$}
\\
\cmidrule(lr){3-5}
\cmidrule(lr){6-10}
\cmidrule(lr){11-17}
&
&
$C_1$ & $C_2$ & $C_3$
&
$C_1$ & $C_2$ & $C_3$ & $C_4$ & $C_5$
&
$C_1$ & $C_2$ & $C_3$ & $C_4$ & $C_5$ & $C_6$ & $C_7$
\\
\midrule

Book & $P_{\mathcal O}^{(5)}$ & 71.51 & 5.22 & 23.27 & 28.57 & 15.84 & 3.39 & 43.51 & 8.70 & 5.22 & 43.90 & 3.72 & 17.17 & 26.64 & 1.25 & 2.10 \\
 & $L_{\mathcal H}$ & +38.94 & -75.29 & -15.13 & +30.05 & -31.00 & -82.05 & +46.62 & +33.41 & +10.20 & +44.23 & +23.29 & +19.26 & +32.52 & -90.49 & -85.19 \\
 & $L_{\mathcal I}$ & +81.01 & -74.37 & -42.02 & +39.27 & -46.85 & -79.71 & +126.95 & -37.01 & -51.72 & +125.84 & -5.63 & -11.39 & +38.96 & -92.40 & -80.63 \\
 & $L_{\mathcal G}$ & +30.06 & -74.31 & -5.82 & +28.15 & -24.79 & -81.81 & +32.98 & +64.34 & +37.03 & +30.36 & +64.68 & +31.80 & +27.75 & -89.27 & -85.75 \\
\midrule

Clothing & $P_{\mathcal O}^{(5)}$ & 23.31 & 45.33 & 31.36 & 30.26 & 5.17 & 39.71 & 6.20 & 18.66 & 9.09 & 5.79 & 25.81 & 5.12 & 29.12 & 8.98 & 16.08 \\
 & $L_{\mathcal H}$ & +24.65 & -10.40 & +2.12 & -2.82 & -3.44 & -9.10 & +28.37 & +24.46 & +32.67 & +24.55 & -11.01 & -3.23 & -14.71 & +52.33 & +13.59 \\
 & $L_{\mathcal I}$ & +6.10 & -5.53 & +4.37 & +0.73 & -15.73 & -5.25 & +6.75 & +15.86 & +30.55 & +6.71 & -3.00 & -15.19 & -12.89 & +26.79 & +11.34 \\
 & $L_{\mathcal G}$ & +40.74 & -12.49 & -0.87 & -5.89 & -2.88 & -10.64 & +49.66 & +33.86 & +36.91 & +44.13 & -15.59 & -4.07 & -14.30 & +78.85 & +11.50 \\
\midrule

Toy & $P_{\mathcal O}^{(5)}$ & 44.62 & 12.53 & 42.84 & 14.92 & 23.34 & 23.23 & 26.27 & 12.24 & 11.98 & 21.75 & 7.79 & 20.57 & 11.68 & 18.64 & 7.59 \\
 & $L_{\mathcal H}$ & -27.29 & +40.22 & +44.30 & +21.83 & -12.80 & +67.99 & -31.84 & +42.04 & +45.35 & -33.27 & +38.91 & +57.46 & +17.92 & -26.98 & +50.11 \\
 & $L_{\mathcal I}$ & -25.97 & +38.61 & +39.66 & +6.52 & -4.41 & +62.38 & -31.99 & +41.64 & +42.38 & -32.34 & +72.59 & +63.77 & +3.10 & -25.14 & +23.71 \\
 & $L_{\mathcal G}$ & -27.51 & +48.33 & +42.84 & +3.82 & -9.54 & +78.18 & -32.36 & +54.00 & +56.01 & -35.72 & +45.96 & +64.37 & +2.73 & -21.53 & +37.75 \\

\bottomrule
\end{tabular}%
}
\vspace{1.15em}
\par\noindent\makebox[\textwidth][c]{\textbf{(c) $r=10$}}\par
\vspace{0.25em}
\resizebox{\textwidth}{!}{%
\begin{tabular}{
ll
rrr
@{\hspace{6pt}}
rrrrr
@{\hspace{6pt}}
rrrrrrr
}
\toprule
\textbf{Dataset}
&
\textbf{Quantity}
&
\multicolumn{3}{c}{$K=3$}
&
\multicolumn{5}{c}{$K=5$}
&
\multicolumn{7}{c}{$K=7$}
\\
\cmidrule(lr){3-5}
\cmidrule(lr){6-10}
\cmidrule(lr){11-17}
&
&
$C_1$ & $C_2$ & $C_3$
&
$C_1$ & $C_2$ & $C_3$ & $C_4$ & $C_5$
&
$C_1$ & $C_2$ & $C_3$ & $C_4$ & $C_5$ & $C_6$ & $C_7$
\\
\midrule

Book & $P_{\mathcal O}^{(10)}$ & 51.39 & 19.47 & 29.15 & 23.99 & 23.84 & 17.87 & 27.68 & 6.62 & 4.47 & 28.08 & 2.91 & 16.80 & 22.78 & 11.63 & 13.33 \\
 & $L_{\mathcal H}$ & -0.17 & -7.78 & +6.30 & +9.24 & +3.86 & -5.38 & -6.73 & +1.52 & -5.66 & -7.76 & -3.57 & +16.70 & +13.34 & -11.22 & -6.18 \\
 & $L_{\mathcal I}$ & +30.06 & -4.36 & -27.38 & +16.99 & -20.00 & +6.94 & +44.37 & -52.07 & -58.67 & +44.44 & -26.19 & -13.29 & +18.84 & -29.07 & +22.72 \\
 & $L_{\mathcal G}$ & -6.55 & -4.14 & +17.97 & +7.65 & +13.20 & -4.13 & -15.40 & +25.06 & +17.31 & -16.63 & +28.80 & +28.96 & +9.26 & +0.15 & -9.70 \\
\midrule

Clothing & $P_{\mathcal O}^{(10)}$ & 16.52 & 53.59 & 29.89 & 30.23 & 3.40 & 46.87 & 4.68 & 14.83 & 7.07 & 4.31 & 29.49 & 3.37 & 35.41 & 6.44 & 13.91 \\
 & $L_{\mathcal H}$ & -11.65 & +5.93 & -2.68 & -2.94 & -36.50 & +7.28 & -3.11 & -1.09 & +3.19 & -7.41 & +1.66 & -36.38 & +3.71 & +9.31 & -1.74 \\
 & $L_{\mathcal I}$ & -24.80 & +11.68 & -0.53 & +0.60 & -44.58 & +11.83 & -19.43 & -7.92 & +1.54 & -20.67 & +10.80 & -44.24 & +5.93 & -9.02 & -3.69 \\
 & $L_{\mathcal G}$ & -0.25 & +3.46 & -5.52 & -6.01 & -36.13 & +5.46 & +12.96 & +6.39 & +6.49 & +7.14 & -3.57 & -36.93 & +4.22 & +28.34 & -3.54 \\
\midrule

Toy & $P_{\mathcal O}^{(10)}$ & 51.42 & 8.90 & 39.68 & 13.13 & 26.05 & 21.42 & 30.67 & 8.73 & 8.54 & 26.26 & 7.56 & 20.55 & 10.07 & 21.42 & 5.59 \\
 & $L_{\mathcal H}$ & -16.22 & -0.36 & +33.63 & +7.23 & -2.67 & +54.89 & -20.42 & +1.26 & +3.67 & -19.42 & +34.81 & +57.26 & +1.69 & -16.08 & +10.57 \\
 & $L_{\mathcal I}$ & -14.70 & -1.51 & +29.33 & -6.24 & +6.69 & +49.72 & -20.60 & +0.97 & +1.55 & -18.30 & +67.50 & +63.56 & -11.10 & -13.97 & -8.87 \\
 & $L_{\mathcal G}$ & -16.47 & +5.40 & +32.27 & -8.62 & +0.97 & +64.29 & -21.03 & +9.78 & +11.27 & -22.37 & +41.66 & +64.16 & -11.41 & -9.83 & +1.47 \\

\bottomrule
\end{tabular}%
}

}

\caption{Model-output shares and group-level exposure shifts across grouping granularities and output cutoffs for Llama-3.2-3B under the StyleDistance representation. Panels (a), (b), and (c) report $r=1$, $r=5$, and $r=10$, respectively. All values are percentages; positive and negative shifts indicate amplification and suppression.}
\label{tab:supp_group_styledistance_3b_all_cutoffs}
\end{table*}

\begin{table*}[p]
\centering
{\small
\renewcommand{\arraystretch}{1.10}
\setlength{\tabcolsep}{5.0pt}

\resizebox{0.84\textwidth}{!}{%
\begin{tabular}{
ll
rrr
@{\hspace{10pt}}
rrr
@{\hspace{10pt}}
rrr
}
\toprule
\textbf{Dataset}
&
\textbf{Quantity}
&
\multicolumn{3}{c}{\textbf{POS}}
&
\multicolumn{3}{c}{\textbf{Syntax}}
&
\multicolumn{3}{c}{\textbf{StyleDistance}}
\\
\cmidrule(lr){3-5}
\cmidrule(lr){6-8}
\cmidrule(lr){9-11}
&
&
$K=3$ & $K=5$ & $K=7$
&
$K=3$ & $K=5$ & $K=7$
&
$K=3$ & $K=5$ & $K=7$
\\
\midrule

Book & $d_{\mathrm{GT}}^{(1)}$
& 0.125 & 0.141 & 0.150
& 0.162 & 0.179 & 0.187
& 0.170 & 0.337 & 0.407 \\
& $d_{\mathrm{GT}}^{(5)}$
& 0.203 & 0.229 & 0.243
& 0.129 & 0.116 & 0.135
& 0.185 & 0.262 & 0.333 \\
& $d_{\mathrm{GT}}^{(10)}$
& 0.074 & 0.109 & 0.110
& 0.040 & 0.079 & 0.117
& 0.061 & 0.061 & 0.101 \\
\midrule

Clothing & $d_{\mathrm{GT}}^{(1)}$
& 0.129 & 0.125 & 0.127
& 0.134 & 0.153 & 0.245
& 0.224 & 0.199 & 0.242 \\
& $d_{\mathrm{GT}}^{(5)}$
& 0.124 & 0.120 & 0.125
& 0.067 & 0.082 & 0.144
& 0.078 & 0.064 & 0.097 \\
& $d_{\mathrm{GT}}^{(10)}$
& 0.132 & 0.128 & 0.129
& 0.026 & 0.038 & 0.083
& 0.040 & 0.060 & 0.071 \\
\midrule

Toy & $d_{\mathrm{GT}}^{(1)}$
& 0.023 & 0.065 & 0.087
& 0.148 & 0.156 & 0.142
& 0.243 & 0.249 & 0.246 \\
& $d_{\mathrm{GT}}^{(5)}$
& 0.026 & 0.061 & 0.099
& 0.101 & 0.111 & 0.122
& 0.140 & 0.146 & 0.147 \\
& $d_{\mathrm{GT}}^{(10)}$
& 0.031 & 0.067 & 0.081
& 0.054 & 0.066 & 0.122
& 0.087 & 0.099 & 0.102 \\

\bottomrule
\end{tabular}%
}
}

\caption{Ground-truth JS distances for Llama-3.2-1B across title-style representations, grouping granularities, and output cutoffs. Lower values indicate closer output--target agreement.}
\label{tab:supp_ground_truth_distances_1b}
\end{table*}

\begin{table*}[p]
\centering
{\small
\renewcommand{\arraystretch}{1.10}
\setlength{\tabcolsep}{5.0pt}

\resizebox{0.84\textwidth}{!}{%
\begin{tabular}{
ll
rrr
@{\hspace{10pt}}
rrr
@{\hspace{10pt}}
rrr
}
\toprule
\textbf{Dataset}
&
\textbf{Quantity}
&
\multicolumn{3}{c}{\textbf{POS}}
&
\multicolumn{3}{c}{\textbf{Syntax}}
&
\multicolumn{3}{c}{\textbf{StyleDistance}}
\\
\cmidrule(lr){3-5}
\cmidrule(lr){6-8}
\cmidrule(lr){9-11}
&
&
$K=3$ & $K=5$ & $K=7$
&
$K=3$ & $K=5$ & $K=7$
&
$K=3$ & $K=5$ & $K=7$
\\
\midrule

Book & $d_{\mathrm{GT}}^{(1)}$
& 0.236 & 0.275 & 0.287
& 0.172 & 0.193 & 0.195
& 0.245 & 0.327 & 0.364 \\
& $d_{\mathrm{GT}}^{(5)}$
& 0.186 & 0.206 & 0.219
& 0.103 & 0.129 & 0.123
& 0.206 & 0.237 & 0.291 \\
& $d_{\mathrm{GT}}^{(10)}$
& 0.076 & 0.105 & 0.099
& 0.024 & 0.066 & 0.090
& 0.043 & 0.054 & 0.068 \\
\midrule

Clothing & $d_{\mathrm{GT}}^{(1)}$
& 0.095 & 0.106 & 0.127
& 0.110 & 0.123 & 0.190
& 0.192 & 0.188 & 0.219 \\
& $d_{\mathrm{GT}}^{(5)}$
& 0.089 & 0.093 & 0.098
& 0.054 & 0.062 & 0.116
& 0.075 & 0.072 & 0.099 \\
& $d_{\mathrm{GT}}^{(10)}$
& 0.083 & 0.089 & 0.088
& 0.009 & 0.012 & 0.067
& 0.017 & 0.047 & 0.051 \\
\midrule

Toy & $d_{\mathrm{GT}}^{(1)}$
& 0.058 & 0.104 & 0.115
& 0.102 & 0.163 & 0.151
& 0.210 & 0.213 & 0.218 \\
& $d_{\mathrm{GT}}^{(5)}$
& 0.028 & 0.092 & 0.107
& 0.086 & 0.092 & 0.113
& 0.144 & 0.152 & 0.159 \\
& $d_{\mathrm{GT}}^{(10)}$
& 0.012 & 0.082 & 0.087
& 0.059 & 0.052 & 0.121
& 0.090 & 0.106 & 0.113 \\

\bottomrule
\end{tabular}%
}
}

\caption{Ground-truth JS distances for Llama-3.2-3B across title-style representations, grouping granularities, and output cutoffs. Lower values indicate closer output--target agreement.}
\label{tab:supp_ground_truth_distances_3b}
\end{table*}

\newcommand{\refmixgrid}[4]{%
\begin{figure*}[p]
  \centering
  \makebox[\textwidth][c]{%
    \includegraphics[width=0.90\paperwidth]{Figures/#1.pdf}%
  }
  \vspace{-4pt}
  \caption{Reference-mixture distance curves across output cutoffs $r$ and numbers of title-style groups $K$ for Llama-3.2-#2 under the #3 representation. The annotated values report the minimum mixture distance for each dataset.}
  \label{#4}
  \vspace{-6pt}
\end{figure*}
}

\clearpage

\refmixgrid{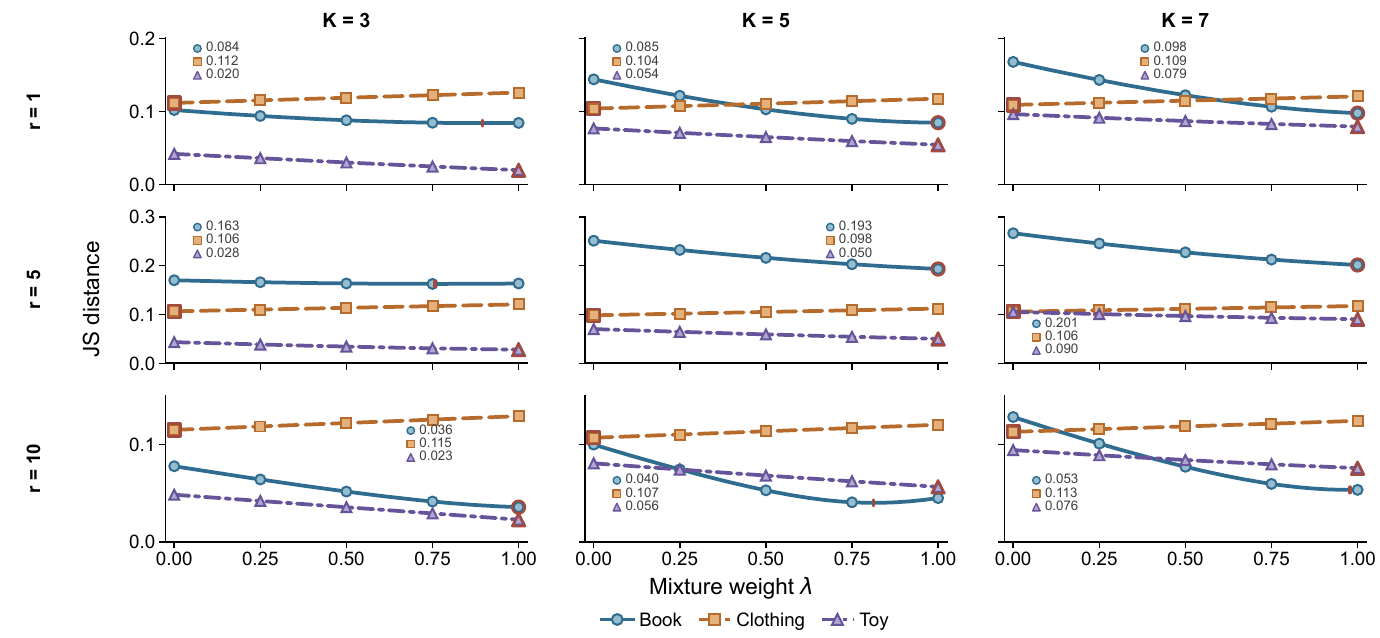}{1B}{POS}{fig:reference_mixture_grid_1b_pos}
\refmixgrid{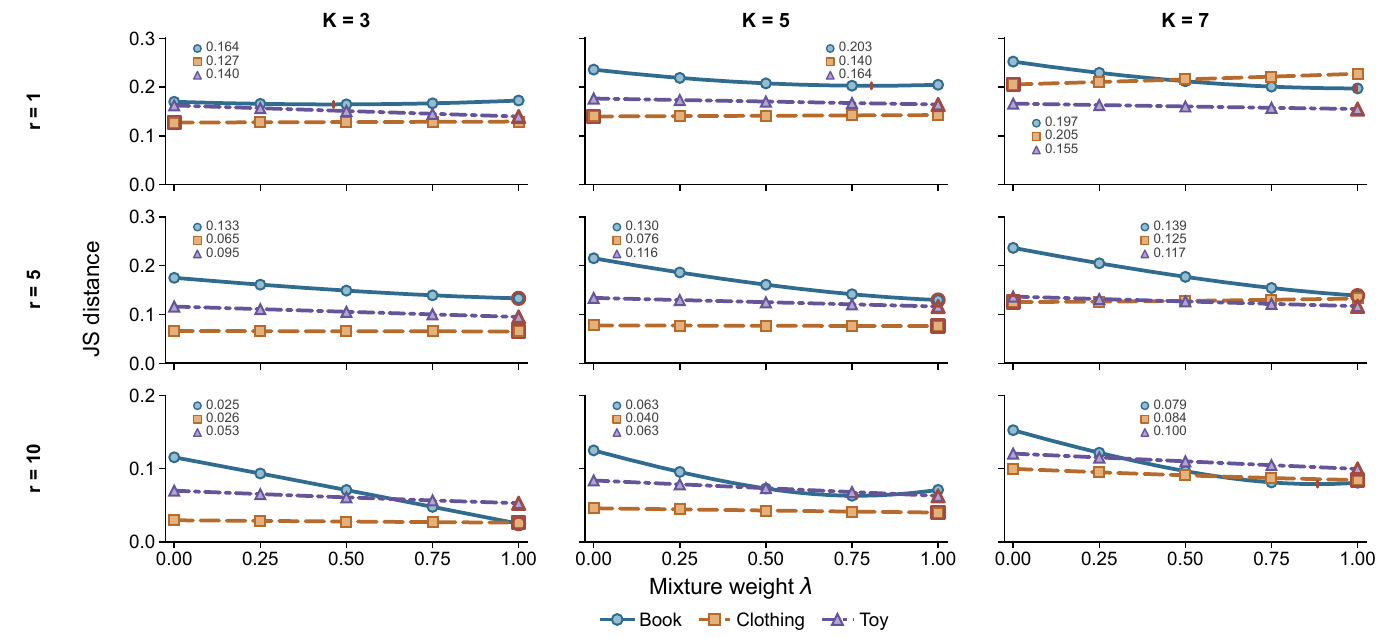}{1B}{Syntax}{fig:reference_mixture_grid_1b_syntax}
\refmixgrid{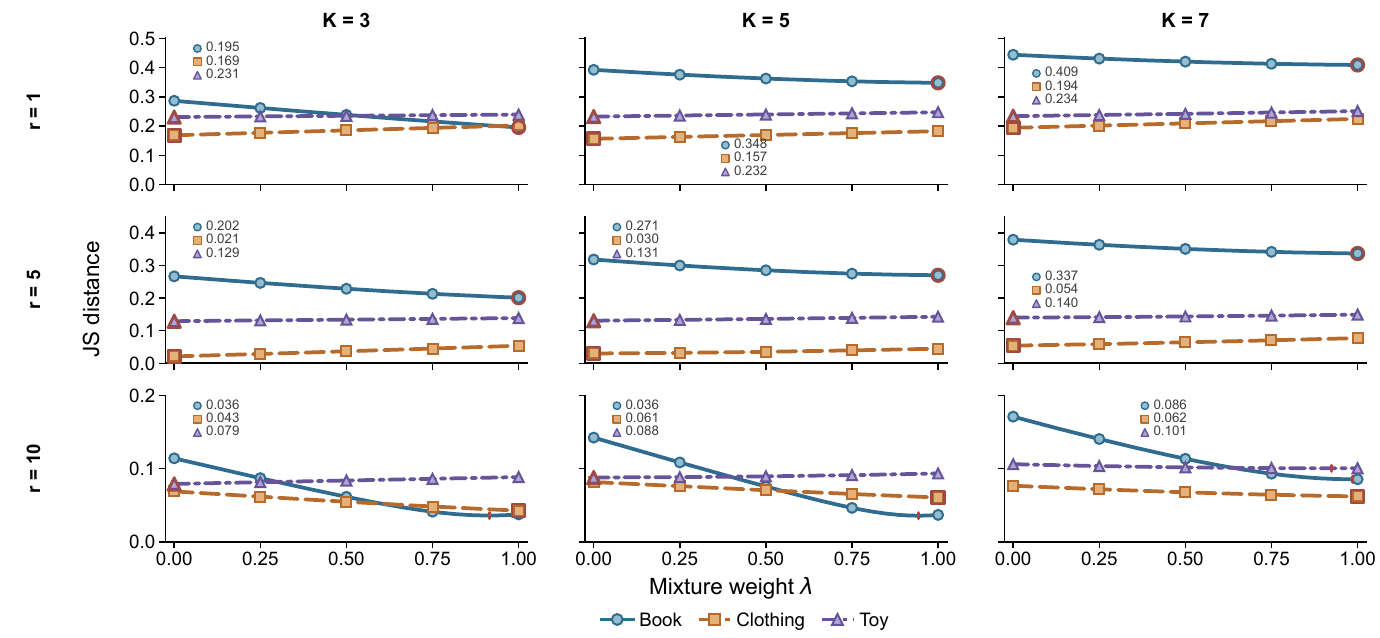}{1B}{StyleDistance}{fig:reference_mixture_grid_1b_styledistance}
\refmixgrid{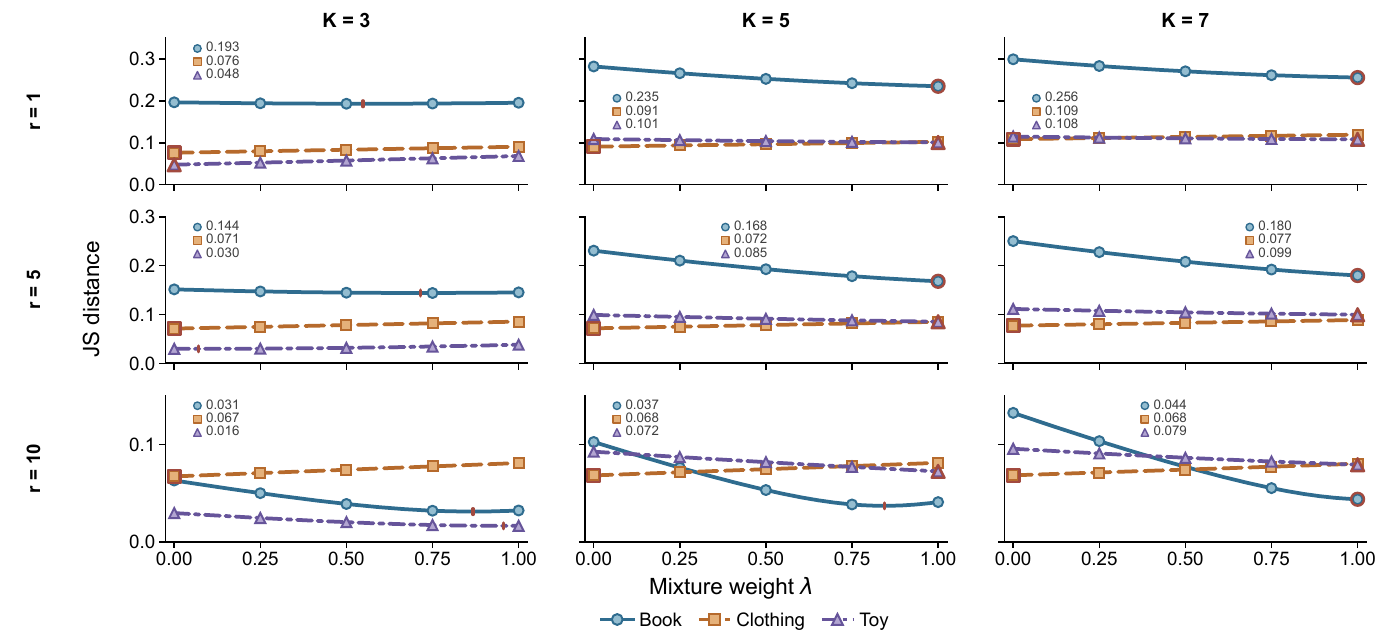}{3B}{POS}{fig:reference_mixture_grid_3b_pos}
\refmixgrid{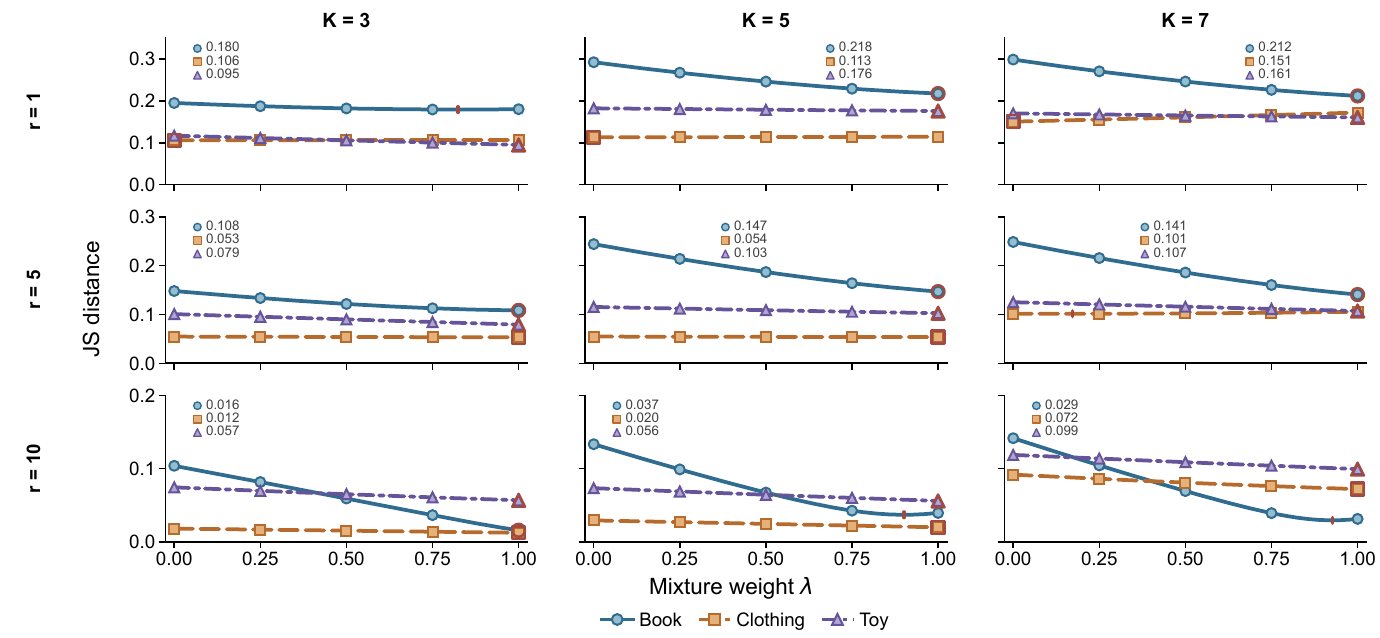}{3B}{Syntax}{fig:reference_mixture_grid_3b_syntax}
\refmixgrid{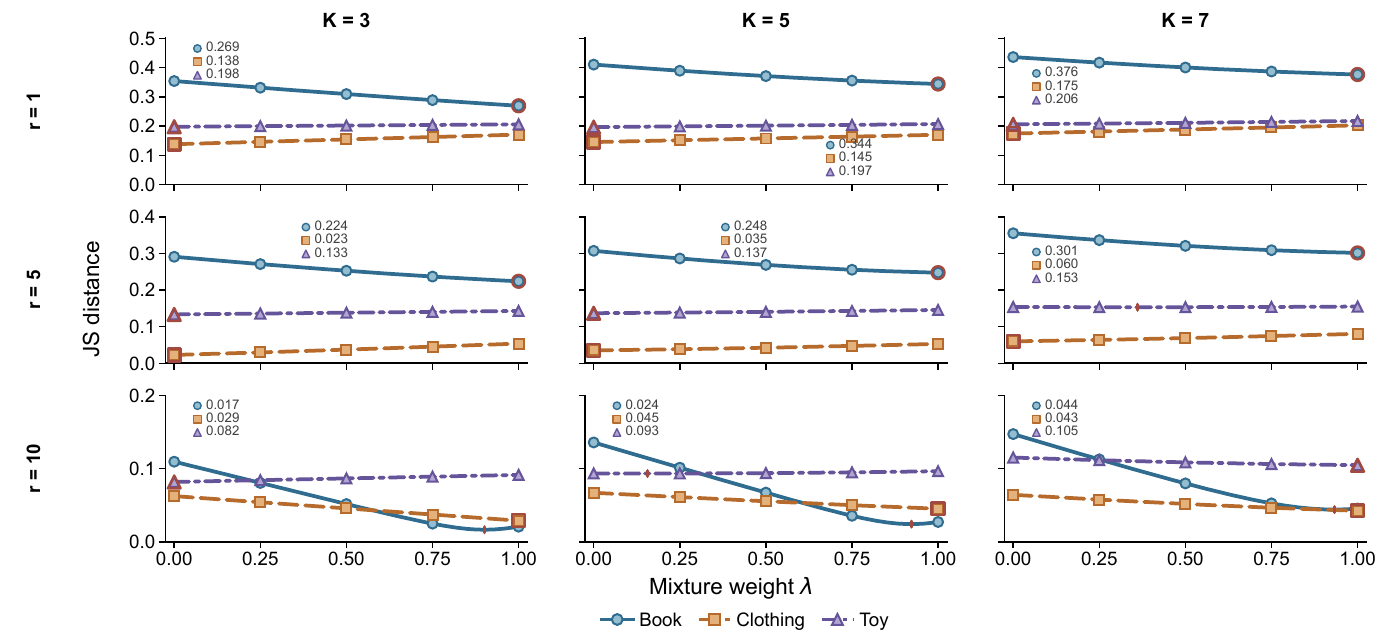}{3B}{StyleDistance}{fig:reference_mixture_grid_3b_styledistance}

\clearpage

\begin{table*}[p]
\centering
{\small
\renewcommand{\arraystretch}{1.10}
\setlength{\tabcolsep}{2.8pt}

\resizebox{\textwidth}{!}{
\begin{tabular}{
ll
rrr
@{\hspace{6pt}}
rrrrr
@{\hspace{6pt}}
rrrrrrr
}
\toprule
\textbf{Dataset}
&
\textbf{Quantity}
&
\multicolumn{3}{c}{$K=3$}
&
\multicolumn{5}{c}{$K=5$}
&
\multicolumn{7}{c}{$K=7$}
\\
\cmidrule(lr){3-5}
\cmidrule(lr){6-10}
\cmidrule(lr){11-17}
&
&
$C_1$ & $C_2$ & $C_3$
&
$C_1$ & $C_2$ & $C_3$ & $C_4$ & $C_5$
&
$C_1$ & $C_2$ & $C_3$ & $C_4$ & $C_5$ & $C_6$ & $C_7$
\\
\midrule

Book & $P_{\mathcal M}$ & 37.48 & 23.65 & 38.87 & 9.97 & 18.93 & 29.11 & 25.82 & 16.17 & 6.94 & 8.04 & 24.67 & 21.16 & 10.64 & 15.27 & 13.26 \\
 & $P_{\mathcal T}^{(0.1)}$ & 39.06 & 21.73 & 39.21 & 10.39 & 17.32 & 30.08 & 26.14 & 16.06 & 7.56 & 7.87 & 25.20 & 21.73 & 8.66 & 15.91 & 13.07 \\
 & $P_{\mathcal T}^{(0.2)}$ & 37.75 & 22.70 & 39.56 & 10.17 & 18.60 & 29.16 & 25.69 & 16.39 & 7.25 & 7.49 & 25.22 & 21.12 & 10.40 & 15.21 & 13.32 \\
\midrule

Clothing & $P_{\mathcal M}$ & 25.92 & 53.48 & 20.60 & 13.21 & 16.17 & 44.52 & 8.69 & 17.42 & 11.01 & 38.13 & 15.75 & 7.87 & 8.25 & 11.25 & 7.75 \\
 & $P_{\mathcal T}^{(0.1)}$ & 25.19 & 53.59 & 21.22 & 12.46 & 16.03 & 45.66 & 8.50 & 17.34 & 10.63 & 39.00 & 15.90 & 7.89 & 8.24 & 10.68 & 7.67 \\
 & $P_{\mathcal T}^{(0.2)}$ & 25.73 & 53.16 & 21.11 & 12.64 & 16.30 & 44.42 & 8.87 & 17.78 & 10.76 & 37.91 & 16.21 & 8.19 & 8.63 & 10.89 & 7.41 \\
\midrule

Toy & $P_{\mathcal M}$ & 52.06 & 31.01 & 16.93 & 20.98 & 45.37 & 11.04 & 7.38 & 15.23 & 6.72 & 14.20 & 6.15 & 7.21 & 42.05 & 13.09 & 10.58 \\
 & $P_{\mathcal T}^{(0.1)}$ & 53.83 & 31.12 & 15.05 & 20.92 & 47.02 & 10.54 & 7.57 & 13.95 & 6.89 & 13.61 & 5.36 & 7.91 & 43.62 & 12.50 & 10.12 \\
 & $P_{\mathcal T}^{(0.2)}$ & 52.47 & 30.78 & 16.75 & 20.96 & 45.54 & 10.59 & 7.61 & 15.31 & 6.89 & 14.33 & 5.53 & 7.78 & 42.52 & 12.76 & 10.20 \\

\bottomrule
\end{tabular}
}
}

\caption{Model-independent title-style distributions of the interaction-mass and head-item popularity references across grouping granularities under the POS representation. Values are percentages.}
\label{tab:supp_pop_pos}
\end{table*}

\begin{table*}[p]
\centering
{\small
\renewcommand{\arraystretch}{1.10}
\setlength{\tabcolsep}{2.8pt}

\resizebox{\textwidth}{!}{
\begin{tabular}{
ll
rrr
@{\hspace{6pt}}
rrrrr
@{\hspace{6pt}}
rrrrrrr
}
\toprule
\textbf{Dataset}
&
\textbf{Quantity}
&
\multicolumn{3}{c}{$K=3$}
&
\multicolumn{5}{c}{$K=5$}
&
\multicolumn{7}{c}{$K=7$}
\\
\cmidrule(lr){3-5}
\cmidrule(lr){6-10}
\cmidrule(lr){11-17}
&
&
$C_1$ & $C_2$ & $C_3$
&
$C_1$ & $C_2$ & $C_3$ & $C_4$ & $C_5$
&
$C_1$ & $C_2$ & $C_3$ & $C_4$ & $C_5$ & $C_6$ & $C_7$
\\
\midrule

Book & $P_{\mathcal M}$ & 39.26 & 26.99 & 33.76 & 21.03 & 18.96 & 20.66 & 21.27 & 18.08 & 9.70 & 20.34 & 17.18 & 8.19 & 18.42 & 17.19 & 8.96 \\
 & $P_{\mathcal T}^{(0.1)}$ & 41.57 & 23.62 & 34.80 & 24.09 & 18.11 & 18.27 & 21.42 & 18.11 & 9.76 & 23.15 & 14.02 & 9.13 & 18.74 & 16.38 & 8.82 \\
 & $P_{\mathcal T}^{(0.2)}$ & 40.11 & 25.53 & 34.36 & 21.59 & 18.05 & 19.31 & 21.91 & 19.15 & 9.22 & 20.80 & 15.37 & 9.46 & 19.31 & 17.18 & 8.67 \\
\midrule

Clothing & $P_{\mathcal M}$ & 15.86 & 46.08 & 38.06 & 12.79 & 34.05 & 14.23 & 13.51 & 25.42 & 11.18 & 12.00 & 24.40 & 12.29 & 10.61 & 12.00 & 17.52 \\
 & $P_{\mathcal T}^{(0.1)}$ & 15.69 & 45.62 & 38.69 & 12.90 & 33.51 & 14.42 & 13.16 & 26.01 & 11.50 & 10.41 & 24.84 & 12.16 & 10.63 & 11.90 & 18.56 \\
 & $P_{\mathcal T}^{(0.2)}$ & 15.86 & 46.10 & 38.04 & 13.05 & 34.03 & 14.27 & 13.55 & 25.10 & 11.35 & 11.85 & 24.18 & 12.33 & 10.76 & 12.14 & 17.39 \\
\midrule

Toy & $P_{\mathcal M}$ & 46.69 & 26.46 & 26.85 & 21.47 & 28.74 & 21.34 & 17.01 & 11.43 & 21.44 & 7.74 & 16.82 & 15.01 & 16.59 & 11.41 & 10.97 \\
 & $P_{\mathcal T}^{(0.1)}$ & 47.53 & 26.62 & 25.85 & 21.51 & 28.23 & 20.41 & 19.05 & 10.80 & 20.83 & 9.61 & 17.09 & 16.92 & 15.90 & 9.35 & 10.29 \\
 & $P_{\mathcal T}^{(0.2)}$ & 47.15 & 26.83 & 26.02 & 21.85 & 28.40 & 21.13 & 18.32 & 10.29 & 20.45 & 9.01 & 17.09 & 16.11 & 16.16 & 11.52 & 9.65 \\

\bottomrule
\end{tabular}
}
}

\caption{Model-independent title-style distributions of the interaction-mass and head-item popularity references across grouping granularities under the Syntax representation. Values are percentages.}
\label{tab:supp_pop_syntax}
\end{table*}

\begin{table*}[p]
\centering
{\small
\renewcommand{\arraystretch}{1.10}
\setlength{\tabcolsep}{2.8pt}

\resizebox{\textwidth}{!}{
\begin{tabular}{
ll
rrr
@{\hspace{6pt}}
rrrrr
@{\hspace{6pt}}
rrrrrrr
}
\toprule
\textbf{Dataset}
&
\textbf{Quantity}
&
\multicolumn{3}{c}{$K=3$}
&
\multicolumn{5}{c}{$K=5$}
&
\multicolumn{7}{c}{$K=7$}
\\
\cmidrule(lr){3-5}
\cmidrule(lr){6-10}
\cmidrule(lr){11-17}
&
&
$C_1$ & $C_2$ & $C_3$
&
$C_1$ & $C_2$ & $C_3$ & $C_4$ & $C_5$
&
$C_1$ & $C_2$ & $C_3$ & $C_4$ & $C_5$ & $C_6$ & $C_7$
\\
\midrule

Book & $P_{\mathcal M}$ & 44.91 & 21.18 & 33.91 & 23.25 & 26.71 & 17.95 & 22.06 & 10.03 & 7.65 & 21.81 & 3.77 & 17.35 & 22.34 & 15.08 & 12.00 \\
 & $P_{\mathcal T}^{(0.1)}$ & 47.87 & 22.05 & 30.08 & 24.09 & 25.04 & 19.69 & 23.94 & 7.24 & 5.35 & 23.62 & 3.31 & 15.59 & 23.46 & 14.80 & 13.86 \\
 & $P_{\mathcal T}^{(0.2)}$ & 45.94 & 20.65 & 33.41 & 24.74 & 27.34 & 17.81 & 21.28 & 8.83 & 6.86 & 21.20 & 3.15 & 17.02 & 23.88 & 16.08 & 11.82 \\
\midrule

Clothing & $P_{\mathcal M}$ & 20.70 & 49.21 & 30.08 & 30.08 & 5.49 & 42.98 & 5.42 & 16.03 & 7.13 & 5.09 & 27.10 & 5.42 & 33.98 & 6.88 & 14.39 \\
 & $P_{\mathcal T}^{(0.1)}$ & 18.91 & 51.15 & 29.93 & 29.98 & 4.40 & 44.66 & 5.49 & 15.47 & 7.06 & 5.19 & 27.93 & 4.40 & 35.34 & 6.06 & 14.03 \\
 & $P_{\mathcal T}^{(0.2)}$ & 20.22 & 49.30 & 30.48 & 29.65 & 5.19 & 43.46 & 5.69 & 16.01 & 6.97 & 5.34 & 26.88 & 5.16 & 34.79 & 6.25 & 14.60 \\
\midrule

Toy & $P_{\mathcal M}$ & 62.54 & 8.74 & 28.72 & 11.26 & 26.28 & 14.10 & 39.93 & 8.43 & 8.25 & 33.25 & 4.37 & 14.26 & 8.89 & 26.65 & 4.34 \\
 & $P_{\mathcal T}^{(0.1)}$ & 64.46 & 8.16 & 27.38 & 9.10 & 27.98 & 14.54 & 40.56 & 7.82 & 7.57 & 33.08 & 3.83 & 15.90 & 6.89 & 29.17 & 3.57 \\
 & $P_{\mathcal T}^{(0.2)}$ & 61.61 & 8.50 & 29.89 & 11.35 & 26.83 & 14.84 & 38.82 & 8.16 & 8.04 & 32.48 & 4.76 & 15.56 & 8.97 & 26.40 & 3.78 \\

\bottomrule
\end{tabular}
}
}

\caption{Model-independent title-style distributions of the interaction-mass and head-item popularity references across grouping granularities under the StyleDistance representation. Values are percentages.}
\label{tab:supp_pop_styledistance}
\end{table*}

\begin{table*}[p]
\centering
{\small
\renewcommand{\arraystretch}{1.10}
\setlength{\tabcolsep}{5.0pt}

\resizebox{0.84\textwidth}{!}{%
\begin{tabular}{
ll
rrr
@{\hspace{10pt}}
rrr
@{\hspace{10pt}}
rrr
}
\toprule
\textbf{Dataset}
&
\textbf{Quantity}
&
\multicolumn{3}{c}{\textbf{POS}}
&
\multicolumn{3}{c}{\textbf{Syntax}}
&
\multicolumn{3}{c}{\textbf{StyleDistance}}
\\
\cmidrule(lr){3-5}
\cmidrule(lr){6-8}
\cmidrule(lr){9-11}
&
&
$K=3$ & $K=5$ & $K=7$
&
$K=3$ & $K=5$ & $K=7$
&
$K=3$ & $K=5$ & $K=7$
\\
\midrule

Book & $\mathrm{PPD}_{\mathcal M}$ & 1.65 & 1.10 & 0.91 & 3.31 & 1.55 & 1.52 & 4.15 & 2.75 & 1.91 \\
 & $\mathrm{PPD}_{\mathcal T^{(0.1)}}$ & 2.71 & 1.56 & 1.38 & 5.56 & 2.83 & 2.22 & 6.71 & 4.53 & 3.28 \\
 & $\mathrm{PPD}_{\mathcal T^{(0.2)}}$ & 1.95 & 1.21 & 1.05 & 4.28 & 2.44 & 1.96 & 4.48 & 2.97 & 2.12 \\
\midrule

Clothing & $\mathrm{PPD}_{\mathcal M}$ & 0.27 & 0.16 & 0.10 & 0.21 & 0.16 & 0.47 & 0.84 & 0.44 & 0.34 \\
 & $\mathrm{PPD}_{\mathcal T^{(0.1)}}$ & 0.33 & 0.46 & 0.28 & 0.46 & 0.46 & 0.96 & 2.11 & 1.10 & 0.95 \\
 & $\mathrm{PPD}_{\mathcal T^{(0.2)}}$ & 0.40 & 0.22 & 0.30 & 0.21 & 0.26 & 0.48 & 1.17 & 0.62 & 0.51 \\
\midrule

Toy & $\mathrm{PPD}_{\mathcal M}$ & 1.07 & 0.62 & 0.51 & 0.79 & 0.98 & 0.91 & 1.50 & 1.27 & 1.30 \\
 & $\mathrm{PPD}_{\mathcal T^{(0.1)}}$ & 2.33 & 1.33 & 1.17 & 1.35 & 1.59 & 1.99 & 2.78 & 2.29 & 2.44 \\
 & $\mathrm{PPD}_{\mathcal T^{(0.2)}}$ & 1.27 & 0.77 & 0.82 & 1.09 & 1.37 & 1.58 & 0.88 & 1.25 & 1.45 \\

\bottomrule
\end{tabular}%
}
}

\caption{Popularity--pool deviations across datasets, title-style representations, grouping granularities, and popularity references. Rows report the interaction-mass reference $P_{\mathcal M}$ and the top-$10\%$ and top-$20\%$ head-item references $P_{\mathcal T}^{(0.1)}$ and $P_{\mathcal T}^{(0.2)}$, respectively. Values are reported in percentage points; lower values indicate closer agreement between each popularity reference and the item-pool distribution.}
\label{tab:supp_ppd_all_settings}
\end{table*}

\begin{table*}[p]
\centering
{\small
\renewcommand{\arraystretch}{1.10}
\setlength{\tabcolsep}{5.0pt}

\par\noindent\makebox[\textwidth][c]{\textbf{(a) $r=1$}}\par
\vspace{0.25em}
\resizebox{0.84\textwidth}{!}{%
\begin{tabular}{
ll
rrr
@{\hspace{10pt}}
rrr
@{\hspace{10pt}}
rrr
}
\toprule
\textbf{Dataset}
&
\textbf{Quantity}
&
\multicolumn{3}{c}{\textbf{POS}}
&
\multicolumn{3}{c}{\textbf{Syntax}}
&
\multicolumn{3}{c}{\textbf{StyleDistance}}
\\
\cmidrule(lr){3-5}
\cmidrule(lr){6-8}
\cmidrule(lr){9-11}
&
&
$K=3$ & $K=5$ & $K=7$
&
$K=3$ & $K=5$ & $K=7$
&
$K=3$ & $K=5$ & $K=7$
\\
\midrule

Book & $\mathrm{DCR}_{\mathcal{M}}^{(1)}$ & 100.0 & 100.0 & 85.7 & 66.7 & 40.0 & 42.9 & 66.7 & 80.0 & 71.4 \\
 & $\mathrm{DCR}_{\mathcal{T}^{(0.1)}}^{(1)}$ & 100.0 & 80.0 & 71.4 & 66.7 & 20.0 & 42.9 & 66.7 & 80.0 & 71.4 \\
 & $\mathrm{DCR}_{\mathcal{T}^{(0.2)}}^{(1)}$ & 66.7 & 100.0 & 85.7 & 66.7 & 20.0 & 28.6 & 66.7 & 80.0 & 71.4 \\
\midrule

Clothing & $\mathrm{DCR}_{\mathcal{M}}^{(1)}$ & 33.3 & 40.0 & 42.9 & 100.0 & 80.0 & 42.9 & 0.0 & 0.0 & 14.3 \\
 & $\mathrm{DCR}_{\mathcal{T}^{(0.1)}}^{(1)}$ & 100.0 & 40.0 & 42.9 & 66.7 & 60.0 & 42.9 & 33.3 & 20.0 & 14.3 \\
 & $\mathrm{DCR}_{\mathcal{T}^{(0.2)}}^{(1)}$ & 66.7 & 60.0 & 57.1 & 100.0 & 60.0 & 57.1 & 0.0 & 20.0 & 28.6 \\
\midrule

Toy & $\mathrm{DCR}_{\mathcal{M}}^{(1)}$ & 66.7 & 60.0 & 57.1 & 33.3 & 20.0 & 57.1 & 0.0 & 0.0 & 28.6 \\
 & $\mathrm{DCR}_{\mathcal{T}^{(0.1)}}^{(1)}$ & 66.7 & 60.0 & 71.4 & 33.3 & 20.0 & 57.1 & 0.0 & 20.0 & 28.6 \\
 & $\mathrm{DCR}_{\mathcal{T}^{(0.2)}}^{(1)}$ & 100.0 & 60.0 & 71.4 & 33.3 & 20.0 & 57.1 & 0.0 & 20.0 & 14.3 \\

\bottomrule
\end{tabular}%
}

\vspace{1.15em}

\par\noindent\makebox[\textwidth][c]{\textbf{(b) $r=5$}}\par
\vspace{0.25em}
\resizebox{0.84\textwidth}{!}{%
\begin{tabular}{
ll
rrr
@{\hspace{10pt}}
rrr
@{\hspace{10pt}}
rrr
}
\toprule
\textbf{Dataset}
&
\textbf{Quantity}
&
\multicolumn{3}{c}{\textbf{POS}}
&
\multicolumn{3}{c}{\textbf{Syntax}}
&
\multicolumn{3}{c}{\textbf{StyleDistance}}
\\
\cmidrule(lr){3-5}
\cmidrule(lr){6-8}
\cmidrule(lr){9-11}
&
&
$K=3$ & $K=5$ & $K=7$
&
$K=3$ & $K=5$ & $K=7$
&
$K=3$ & $K=5$ & $K=7$
\\
\midrule

Book & $\mathrm{DCR}_{\mathcal{M}}^{(5)}$ & 66.7 & 80.0 & 71.4 & 66.7 & 40.0 & 71.4 & 66.7 & 80.0 & 71.4 \\
 & $\mathrm{DCR}_{\mathcal{T}^{(0.1)}}^{(5)}$ & 66.7 & 60.0 & 57.1 & 66.7 & 60.0 & 71.4 & 66.7 & 80.0 & 71.4 \\
 & $\mathrm{DCR}_{\mathcal{T}^{(0.2)}}^{(5)}$ & 33.3 & 80.0 & 71.4 & 66.7 & 60.0 & 57.1 & 66.7 & 80.0 & 71.4 \\
\midrule

Clothing & $\mathrm{DCR}_{\mathcal{M}}^{(5)}$ & 33.3 & 40.0 & 42.9 & 66.7 & 40.0 & 42.9 & 0.0 & 20.0 & 28.6 \\
 & $\mathrm{DCR}_{\mathcal{T}^{(0.1)}}^{(5)}$ & 100.0 & 40.0 & 42.9 & 33.3 & 20.0 & 42.9 & 33.3 & 40.0 & 28.6 \\
 & $\mathrm{DCR}_{\mathcal{T}^{(0.2)}}^{(5)}$ & 66.7 & 60.0 & 57.1 & 66.7 & 60.0 & 57.1 & 0.0 & 40.0 & 42.9 \\
\midrule

Toy & $\mathrm{DCR}_{\mathcal{M}}^{(5)}$ & 33.3 & 40.0 & 57.1 & 33.3 & 40.0 & 57.1 & 0.0 & 0.0 & 14.3 \\
 & $\mathrm{DCR}_{\mathcal{T}^{(0.1)}}^{(5)}$ & 33.3 & 40.0 & 42.9 & 33.3 & 40.0 & 57.1 & 0.0 & 20.0 & 14.3 \\
 & $\mathrm{DCR}_{\mathcal{T}^{(0.2)}}^{(5)}$ & 66.7 & 40.0 & 42.9 & 33.3 & 40.0 & 57.1 & 0.0 & 20.0 & 28.6 \\

\bottomrule
\end{tabular}%
}

\vspace{1.15em}

\par\noindent\makebox[\textwidth][c]{\textbf{(c) $r=10$}}\par
\vspace{0.25em}
\resizebox{0.84\textwidth}{!}{%
\begin{tabular}{
ll
rrr
@{\hspace{10pt}}
rrr
@{\hspace{10pt}}
rrr
}
\toprule
\textbf{Dataset}
&
\textbf{Quantity}
&
\multicolumn{3}{c}{\textbf{POS}}
&
\multicolumn{3}{c}{\textbf{Syntax}}
&
\multicolumn{3}{c}{\textbf{StyleDistance}}
\\
\cmidrule(lr){3-5}
\cmidrule(lr){6-8}
\cmidrule(lr){9-11}
&
&
$K=3$ & $K=5$ & $K=7$
&
$K=3$ & $K=5$ & $K=7$
&
$K=3$ & $K=5$ & $K=7$
\\
\midrule

Book & $\mathrm{DCR}_{\mathcal{M}}^{(10)}$ & 100.0 & 100.0 & 57.1 & 100.0 & 60.0 & 57.1 & 100.0 & 100.0 & 85.7 \\
 & $\mathrm{DCR}_{\mathcal{T}^{(0.1)}}^{(10)}$ & 100.0 & 80.0 & 71.4 & 100.0 & 40.0 & 57.1 & 100.0 & 100.0 & 85.7 \\
 & $\mathrm{DCR}_{\mathcal{T}^{(0.2)}}^{(10)}$ & 66.7 & 100.0 & 57.1 & 100.0 & 40.0 & 42.9 & 100.0 & 100.0 & 85.7 \\
\midrule

Clothing & $\mathrm{DCR}_{\mathcal{M}}^{(10)}$ & 33.3 & 40.0 & 28.6 & 66.7 & 60.0 & 42.9 & 66.7 & 80.0 & 71.4 \\
 & $\mathrm{DCR}_{\mathcal{T}^{(0.1)}}^{(10)}$ & 100.0 & 40.0 & 28.6 & 33.3 & 40.0 & 42.9 & 100.0 & 100.0 & 71.4 \\
 & $\mathrm{DCR}_{\mathcal{T}^{(0.2)}}^{(10)}$ & 66.7 & 60.0 & 71.4 & 66.7 & 80.0 & 57.1 & 66.7 & 100.0 & 57.1 \\
\midrule

Toy & $\mathrm{DCR}_{\mathcal{M}}^{(10)}$ & 66.7 & 80.0 & 57.1 & 33.3 & 60.0 & 71.4 & 33.3 & 40.0 & 42.9 \\
 & $\mathrm{DCR}_{\mathcal{T}^{(0.1)}}^{(10)}$ & 66.7 & 80.0 & 71.4 & 33.3 & 60.0 & 71.4 & 33.3 & 60.0 & 42.9 \\
 & $\mathrm{DCR}_{\mathcal{T}^{(0.2)}}^{(10)}$ & 100.0 & 80.0 & 71.4 & 33.3 & 60.0 & 71.4 & 33.3 & 60.0 & 57.1 \\

\bottomrule
\end{tabular}%
}

}

\caption{Directional consistency rates across popularity references, title-style representations, grouping granularities, and output cutoffs for Llama-3.2-1B. Panels (a), (b), and (c) report $r=1$, $r=5$, and $r=10$, respectively. Values are percentages; higher values indicate stronger directional agreement between the popularity-reference and model-output deviations from the item-pool distribution.}
\label{tab:supp_dcr_1b}
\end{table*}

\begin{table*}[p]
\centering
{\small
\renewcommand{\arraystretch}{1.10}
\setlength{\tabcolsep}{5.0pt}

\par\noindent\makebox[\textwidth][c]{\textbf{(a) $r=1$}}\par
\vspace{0.25em}
\resizebox{0.84\textwidth}{!}{%
\begin{tabular}{
ll
rrr
@{\hspace{10pt}}
rrr
@{\hspace{10pt}}
rrr
}
\toprule
\textbf{Dataset}
&
\textbf{Quantity}
&
\multicolumn{3}{c}{\textbf{POS}}
&
\multicolumn{3}{c}{\textbf{Syntax}}
&
\multicolumn{3}{c}{\textbf{StyleDistance}}
\\
\cmidrule(lr){3-5}
\cmidrule(lr){6-8}
\cmidrule(lr){9-11}
&
&
$K=3$ & $K=5$ & $K=7$
&
$K=3$ & $K=5$ & $K=7$
&
$K=3$ & $K=5$ & $K=7$
\\
\midrule

Book & $\mathrm{DCR}_{\mathcal{M}}^{(1)}$ & 66.7 & 80.0 & 42.9 & 66.7 & 40.0 & 57.1 & 66.7 & 80.0 & 71.4 \\
 & $\mathrm{DCR}_{\mathcal{T}^{(0.1)}}^{(1)}$ & 66.7 & 60.0 & 57.1 & 66.7 & 60.0 & 57.1 & 66.7 & 80.0 & 71.4 \\
 & $\mathrm{DCR}_{\mathcal{T}^{(0.2)}}^{(1)}$ & 33.3 & 80.0 & 42.9 & 66.7 & 60.0 & 42.9 & 66.7 & 80.0 & 71.4 \\
\midrule

Clothing & $\mathrm{DCR}_{\mathcal{M}}^{(1)}$ & 33.3 & 60.0 & 57.1 & 100.0 & 60.0 & 42.9 & 33.3 & 0.0 & 14.3 \\
 & $\mathrm{DCR}_{\mathcal{T}^{(0.1)}}^{(1)}$ & 100.0 & 20.0 & 28.6 & 66.7 & 40.0 & 42.9 & 0.0 & 20.0 & 14.3 \\
 & $\mathrm{DCR}_{\mathcal{T}^{(0.2)}}^{(1)}$ & 66.7 & 40.0 & 42.9 & 100.0 & 80.0 & 57.1 & 33.3 & 20.0 & 28.6 \\
\midrule

Toy & $\mathrm{DCR}_{\mathcal{M}}^{(1)}$ & 0.0 & 40.0 & 57.1 & 33.3 & 20.0 & 42.9 & 0.0 & 0.0 & 14.3 \\
 & $\mathrm{DCR}_{\mathcal{T}^{(0.1)}}^{(1)}$ & 0.0 & 40.0 & 42.9 & 33.3 & 20.0 & 42.9 & 0.0 & 20.0 & 14.3 \\
 & $\mathrm{DCR}_{\mathcal{T}^{(0.2)}}^{(1)}$ & 33.3 & 40.0 & 42.9 & 33.3 & 20.0 & 42.9 & 0.0 & 20.0 & 28.6 \\

\bottomrule
\end{tabular}%
}

\vspace{1.15em}

\par\noindent\makebox[\textwidth][c]{\textbf{(b) $r=5$}}\par
\vspace{0.25em}
\resizebox{0.84\textwidth}{!}{%
\begin{tabular}{
ll
rrr
@{\hspace{10pt}}
rrr
@{\hspace{10pt}}
rrr
}
\toprule
\textbf{Dataset}
&
\textbf{Quantity}
&
\multicolumn{3}{c}{\textbf{POS}}
&
\multicolumn{3}{c}{\textbf{Syntax}}
&
\multicolumn{3}{c}{\textbf{StyleDistance}}
\\
\cmidrule(lr){3-5}
\cmidrule(lr){6-8}
\cmidrule(lr){9-11}
&
&
$K=3$ & $K=5$ & $K=7$
&
$K=3$ & $K=5$ & $K=7$
&
$K=3$ & $K=5$ & $K=7$
\\
\midrule

Book & $\mathrm{DCR}_{\mathcal{M}}^{(5)}$ & 66.7 & 80.0 & 71.4 & 66.7 & 40.0 & 57.1 & 66.7 & 80.0 & 85.7 \\
 & $\mathrm{DCR}_{\mathcal{T}^{(0.1)}}^{(5)}$ & 66.7 & 60.0 & 57.1 & 66.7 & 60.0 & 57.1 & 66.7 & 80.0 & 85.7 \\
 & $\mathrm{DCR}_{\mathcal{T}^{(0.2)}}^{(5)}$ & 33.3 & 80.0 & 71.4 & 66.7 & 60.0 & 42.9 & 66.7 & 80.0 & 85.7 \\
\midrule

Clothing & $\mathrm{DCR}_{\mathcal{M}}^{(5)}$ & 33.3 & 40.0 & 57.1 & 66.7 & 60.0 & 57.1 & 33.3 & 40.0 & 28.6 \\
 & $\mathrm{DCR}_{\mathcal{T}^{(0.1)}}^{(5)}$ & 100.0 & 40.0 & 28.6 & 33.3 & 40.0 & 57.1 & 0.0 & 20.0 & 28.6 \\
 & $\mathrm{DCR}_{\mathcal{T}^{(0.2)}}^{(5)}$ & 66.7 & 60.0 & 42.9 & 66.7 & 80.0 & 71.4 & 33.3 & 20.0 & 42.9 \\
\midrule

Toy & $\mathrm{DCR}_{\mathcal{M}}^{(5)}$ & 33.3 & 40.0 & 71.4 & 33.3 & 40.0 & 57.1 & 0.0 & 0.0 & 14.3 \\
 & $\mathrm{DCR}_{\mathcal{T}^{(0.1)}}^{(5)}$ & 33.3 & 40.0 & 57.1 & 33.3 & 40.0 & 57.1 & 0.0 & 20.0 & 14.3 \\
 & $\mathrm{DCR}_{\mathcal{T}^{(0.2)}}^{(5)}$ & 66.7 & 40.0 & 57.1 & 33.3 & 40.0 & 57.1 & 0.0 & 20.0 & 28.6 \\

\bottomrule
\end{tabular}%
}

\vspace{1.15em}

\par\noindent\makebox[\textwidth][c]{\textbf{(c) $r=10$}}\par
\vspace{0.25em}
\resizebox{0.84\textwidth}{!}{%
\begin{tabular}{
ll
rrr
@{\hspace{10pt}}
rrr
@{\hspace{10pt}}
rrr
}
\toprule
\textbf{Dataset}
&
\textbf{Quantity}
&
\multicolumn{3}{c}{\textbf{POS}}
&
\multicolumn{3}{c}{\textbf{Syntax}}
&
\multicolumn{3}{c}{\textbf{StyleDistance}}
\\
\cmidrule(lr){3-5}
\cmidrule(lr){6-8}
\cmidrule(lr){9-11}
&
&
$K=3$ & $K=5$ & $K=7$
&
$K=3$ & $K=5$ & $K=7$
&
$K=3$ & $K=5$ & $K=7$
\\
\midrule

Book & $\mathrm{DCR}_{\mathcal{M}}^{(10)}$ & 100.0 & 100.0 & 57.1 & 100.0 & 60.0 & 57.1 & 66.7 & 100.0 & 100.0 \\
 & $\mathrm{DCR}_{\mathcal{T}^{(0.1)}}^{(10)}$ & 100.0 & 80.0 & 71.4 & 100.0 & 40.0 & 57.1 & 66.7 & 100.0 & 100.0 \\
 & $\mathrm{DCR}_{\mathcal{T}^{(0.2)}}^{(10)}$ & 66.7 & 100.0 & 57.1 & 100.0 & 40.0 & 42.9 & 66.7 & 100.0 & 100.0 \\
\midrule

Clothing & $\mathrm{DCR}_{\mathcal{M}}^{(10)}$ & 33.3 & 20.0 & 14.3 & 66.7 & 40.0 & 85.7 & 66.7 & 100.0 & 100.0 \\
 & $\mathrm{DCR}_{\mathcal{T}^{(0.1)}}^{(10)}$ & 100.0 & 60.0 & 42.9 & 33.3 & 20.0 & 85.7 & 100.0 & 80.0 & 100.0 \\
 & $\mathrm{DCR}_{\mathcal{T}^{(0.2)}}^{(10)}$ & 66.7 & 40.0 & 57.1 & 66.7 & 60.0 & 100.0 & 66.7 & 80.0 & 85.7 \\
\midrule

Toy & $\mathrm{DCR}_{\mathcal{M}}^{(10)}$ & 66.7 & 60.0 & 57.1 & 33.3 & 40.0 & 71.4 & 33.3 & 40.0 & 42.9 \\
 & $\mathrm{DCR}_{\mathcal{T}^{(0.1)}}^{(10)}$ & 66.7 & 60.0 & 71.4 & 33.3 & 40.0 & 71.4 & 33.3 & 60.0 & 42.9 \\
 & $\mathrm{DCR}_{\mathcal{T}^{(0.2)}}^{(10)}$ & 100.0 & 60.0 & 71.4 & 33.3 & 40.0 & 71.4 & 33.3 & 60.0 & 57.1 \\

\bottomrule
\end{tabular}%
}

}

\caption{Directional consistency rates across popularity references, title-style representations, grouping granularities, and output cutoffs for Llama-3.2-3B. Panels (a), (b), and (c) report $r=1$, $r=5$, and $r=10$, respectively. Values are percentages; higher values indicate stronger directional agreement between the popularity-reference and model-output deviations from the item-pool distribution.}
\label{tab:supp_dcr_3b}
\end{table*}


\end{document}